\documentclass[11pt,a4paper]{article}
\usepackage{layout-moment}
\begin{document}
\makeatletter
\csletcs{r@SUP-additional}{r@additional}
\csletcs{r@SUP-fig:subfigures CImodel5end}{r@fig:subfigures CImodel5end}
\csletcs{r@SUP-fig:subfigures endte}{r@fig:subfigures endte}
\csletcs{r@SUP-fig:subfigures model1}{r@fig:subfigures model1}
\csletcs{r@SUP-fig:subfigures model2CI}{r@fig:subfigures model2CI}
\csletcs{r@SUP-fig:subfigures model6}{r@fig:subfigures model6}
\csletcs{r@SUP-fig:subfigures n=1000gamma}{r@fig:subfigures n=1000gamma}
\csletcs{r@SUP-fig:subfigures n=600gamma}{r@fig:subfigures n=600gamma}
\csletcs{r@SUP-section S1}{r@section S1}
\csletcs{r@SUP-section S3}{r@section S3}
\csletcs{r@SUP-subsection S4.2}{r@subsection S4.2}
\csletcs{r@SUP-subsection S4.3}{r@subsection S4.3}
\csletcs{r@SUP-varestimate}{r@varestimate}
\csletcs{r@MAIN-assum:C1}{r@assum:C1}
\csletcs{r@MAIN-assum:C2}{r@assum:C2}
\csletcs{r@MAIN-assum:C3}{r@assum:C3}
\csletcs{r@MAIN-assum:C4}{r@assum:C4}
\csletcs{r@MAIN-assum:RA}{r@assum:RA}
\csletcs{r@MAIN-eq:firstorder}{r@eq:firstorder}
\csletcs{r@MAIN-section:4}{r@section:4}
\csletcs{r@MAIN-theorem:1}{r@theorem:1}
\csletcs{r@MAIN-theorem:2}{r@theorem:2}
\csletcs{r@MAIN-theorem:3}{r@theorem:3}
\csletcs{r@MAIN-theorem:4}{r@theorem:4}
\csletcs{r@MAIN-theorem:5}{r@theorem:5}
\csletcs{r@MAIN-theorem:6}{r@theorem:6}
\csletcs{r@MAIN-theorem:7}{r@theorem:7}
\makeatother

	\articletype{Research Article{\hfill}}
	
	\author[1]{Zi Miao}
	
	\author[2]{Liujun Chen}
	
	\author[3]{Linbo Wang}
	
	\author*[4]{Deyuan Li}
	\affil[1]{School of Management, Fudan University, Shanghai, China; E-mail: 24110690006@m.fudan.edu.cn}
	
	\affil[2]{Faculty of Business for Science and Technology, School of Management, University of Science and Technology of China, Hefei, China; E-mail: ljchen22@ustc.edu.cn}
	
	\affil[3]{Department of Statistical Sciences, University of Toronto, Toronto, Canada; E-mail: linbo.wang@utoronto.ca}
	
	\affil[4]{School of Management, Fudan University, Shanghai, China; E-mail: deyuanli@fudan.edu.cn}
	
	\title{\huge Estimation and Inference for Extremal Quantile Treatment Effects under General Tail Conditions}
	
	\runningtitle{Moment Estimation for Extremal QTE}
\runningauthor{Zi Miao et al.}

	\begin{abstract}
		{	Existing estimation methods for extremal quantile treatment effects (QTE) typically focus on heavy-tailed potential outcomes. In this paper, we develop a unified framework to estimate extremal QTE that accommodates heavy-tailed, light-tailed and short-tailed potential outcomes, so as to broaden the range of practical applications. We first construct the estimators of the real-valued extreme value indices (EVI) of the potential outcomes by combining the inverse probability weighting technique with moment-based estimation. We then obtain estimators of the extremal QTE using an extrapolation technique in extreme value theory (EVT). When both the potential outcomes are short-tailed, we apply the same methodology to obtain an estimator of the right endpoint treatment effect (EndTE). We establish the asymptotic normality of all the proposed estimators under regular conditions and construct feasible variance estimators. The finite-sample performance of the proposed estimators is illustrated in numerical simulations and we study the practical utility in a real data application.}
	\end{abstract}
	
	\journalname{}

	\startpage{1}

	\journalyear{} %

	\maketitle
	
	\section{Introduction}\label{section:1}
	Let $D\in\{0,1\}$ denote a binary treatment and let $Y(1)$ and $Y(0)$ be potential outcomes. Within a binary treatment framework, evaluating the causal effect of one treatment on the potential outcomes is an essential goal. %
	Recently, the quantile treatment effect, defined as $$\text{QTE}(1-p)=Q_{Y(1)}(1-p)-Q_{Y(0)}(1-p)$$ with $p\in(0,1)$, has attracted considerable attention, where $Q_{Y(j)}$ denotes the quantile function of $Y(j)$ $(j=0,1)$. In contrast to average treatment effect, the QTE can capture causal effect heterogeneity and provide a more detailed characterization of the distributional differences between $Y(1)$ and $Y(0)$ across quantile levels. The QTE has been extensively investigated in the literature \citep{1974QTE,lehmann1975nonparametrics,2007Firpo,Melly2016Local,2020multirobust,2021Sun}.

	In numerous fields like economics, social sciences and clinical research, there is growing interest in the tail causal effect, especially extremal QTE, where $p$ approaches 0 or 1. Examples include the extremal QTE of college education on wage \citep{Deuber}, the effect of smoking on extremely low birth weights \citep{Zhang2018}, and the extremal QTE of minority status on college preparation index \citep{Zhang2018}. Several efforts have been devoted to the estimation of extremal QTE. \citet{Zhang2018} constructed an estimator of QTE$(p)$ with $p$ close to 0 by the inverse propensity score weighted quantile regression. Unfortunately, although \citet{Zhang2018}'s estimation methodology is applicable to potential outcomes with general tail behaviors, this estimator does not perform satisfactorily and behaves unstably when $p$ approaches 0 rapidly, primarily due to data sparsity in the tail region. \citet{li2026tailcalibratedestimationextremequantile} proposed a TIEE methodology for extremal QTE estimation that accommodates different tail behaviors. In their asymptotic theory, they assumed that the quantile levels $p$ and related true parameters are fixed, whereas our analysis considers moving extremal levels $1-p_n$ with $p_n \to 0$. \citet{Deuber} and \citet{Sasaki23102025} applied tools from extreme value theory (EVT) to deal with this challenge. They constructed estimators of the extremal QTE$(1-p)$ using an extrapolation technique in EVT. However, both methods assume heavy-tailed potential outcomes. In empirical applications, the tail behavior of the potential outcomes can vary substantially across settings and may not be heavy-tailed. For example, engineering outcomes, such as survival times of machines or components are often modeled by normal, exponential or Weibull distributions, which belong to light-tailed distributions rather than heavy-tailed distributions. Moreover, variables such as proportional data or frequency data usually have obviously bounded endpoints, which can generally be modeled as short-tailed. To the best of our knowledge, there is limited research on extremal QTE estimation for outcomes under general tail behaviors. %
	
	Our empirical application illustrates why allowing general tail behavior is practically relevant. In the National Supported Work (NSW) dataset, the estimates of $\gamma_{1}$ are positive over a broad range of values of $k$, whereas the estimates of $\gamma_{0}$ are predominantly negative. Thus, these data do not provide unambiguous evidence for the assumption that both $Y(1)$ and $Y(0)$ are heavy-tailed. As a specification-sensitivity analysis, we also impose the conventional heavy-tailed restriction on $Y(1)$ and $Y(0)$ and apply the causal Hill estimators proposed in \citet{Deuber}. The resulting estimates of $\text{QTE}(1-p)$ by causal Hill methodology and our proposed methodology are comparatively similar over the extremal levels considered for smaller values of $k$, but tend to display pronounced differences for larger values of $k$ and smaller values of $p$. These findings suggest the sensitivity of the extremal QTE estimation to the extrapolation method and the choice of $k$, and provide evidence for the advantage of our proposed estimation framework that accommodates general tail behavior.%

	We aim at developing a causal moment estimation framework for extreme value indices (EVIs), together with an associated extrapolation procedure for estimating extremal $\text{QTE}(1-p)$. This framework accommodates heavy-, light-, and
	short-tailed potential outcomes, allowing general tail behavior. To facilitate the presentation, we introduce some notation. For a sample with size $n$, a sequence $p=p(n)\to0$ is called intermediate and extremal when $np\to\infty$ and $np\to c\geq 0$, respectively. In this paper, extremal QTE refers to $\text{QTE}(1-p)$ at extremal quantile levels. Let $\gamma_{1}$ and $\gamma_{0}$ represent EVIs of $Y(1)$ and $Y(0)$, respectively. The distribution of $Y(j)$ is said to be heavy-tailed if $\gamma_{j}>0$ (e.g. $t$-distribution and Pareto distribution). When $\gamma_{j}=0$, the distribution of $Y(j)$ is said to be light-tailed (e.g. exponential and normal distribution). If $\gamma_{j}<0$, the distribution of $Y(j)$ is short-tailed with a finite (right) endpoint $Q_{Y(j)}(1)$ (e.g. Beta and uniform distributions).  
	
	\citet{Zhang2018} provided causal Pickands estimators and a moment-based modification for outcomes with finite lower endpoints. Building on this line of work and classical moment estimation in EVT \citep{1989moment}, we combine inverse probability weighting (IPW) technique with moment estimation to construct the estimators of extremal QTE. We first construct causal moment estimators of real-valued $\gamma_{1}$ and $\gamma_{0}$. Then, we apply the extrapolation technique in EVT to construct the estimator of QTE$(1-p)$ at extremal levels. Under some regular conditions, we establish the joint asymptotic normality for the proposed estimators. In addition, we propose consistent variance estimators to ensure feasible inference for extremal QTE.  These results are pointwise in the data-generating distribution. They do not establish uniform
	coverage over distributions whose $\gamma_{1}$ and $\gamma_{0}$ approach zero. In the numerical simulation settings considered, the proposed estimators of extremal QTE often achieve lower mean squared error than the direct weighted quantile regression and Pickands-based estimators. %
	
	Besides extremal QTE$(1-p)$, we consider the estimation of endpoint treatment effect (EndTE, a special type of QTE) in the case of negative $\gamma_{1}$ and $\gamma_{0}$, which is defined as $$\text{EndTE}=\text{QTE}(1)=Q_{Y(1)}(1)-Q_{Y(0)}(1),$$ where $Q_{Y(1)}(1)$, $Q_{Y(0)}(1)$ are finite and also called endpoints of $Y(1)$ and $Y(0)$, respectively. \citet{Zhang2018} proposed a point estimator constructed as linear combinations of extremal QTE estimators, and explored its asymptotic properties and resampling-based inference. However, the limit distribution of this estimator is not normal. In this paper, we propose an estimator of the EndTE based on the estimators of $\gamma_{1}$, $\gamma_{0}$ and extrapolation technique. Then we establish the corresponding asymptotic normality.

	The remainder of the paper is organized as follows. In Section~\ref{section:2}, we present unconfoundedness and common support conditions in causal inference, and review some basic ideas of first order conditions and moment estimation in EVT. In Section~\ref{section:3}, we introduce the estimators of $\gamma_{1}$ and $\gamma_{0}$, and establish their asymptotic normality.  
	In Section~\ref{section:4}, we propose the estimators of extremal QTE$(1-p)$ and EndTE, and investigate their asymptotic properties. In addition, we construct the confidence intervals (CI) for extremal QTE$(1-p)$. In Section~\ref{section:5}, we carry out simulations to show the finite-sample performance of the proposed estimators.  Real data analysis is shown in Section~\ref{section:6}. Additional technical assumptions, detailed proofs, construction of variance estimators, and additional figures
	are shown in the Supplementary Material.
	
	\section{Background}\label{section:2}
	Let $\{Y_{i},D_{i},\boldsymbol{X}_{i}\}_{i=1}^{n}$ be an i.i.d. sample, where $Y_{i}=D_{i}Y_{i}(1)+(1-D_{i})Y_{i}(0)$ is the observed outcome, $D_{i}\in\{0,1\}$ is the treatment indicator, and $\boldsymbol{X}_{i}=(X_{i1},\dots,X_{ir})^{T}\in\mathbb{R}^{r}$ is an $r$-dimensional pre-treatment covariate vector.  
	
	We assume that the following unconfoundedness and common support conditions hold:
	\renewcommand{\theenumi}{\alph{enumi}}
	\begin{enumerate}
		\setcounter{enumi}{0}
		\item\label{assum:C1}  $(Y(1),Y(0))\perp\!\!\!\!\perp D|\boldsymbol{X}$.  The covariate vector $\boldsymbol{X}$ has a compact support $\mathcal{X}$, and there exists $c>0$ such that $c\le \min_{\boldsymbol{x} \in \mathcal{X} }\Pi(\boldsymbol{x})\le  \max_{\boldsymbol{x} \in \mathcal{X} }\Pi(\boldsymbol{x})\le 1-c$, where $\Pi(\boldsymbol{x}) =\Pr(D=1|\boldsymbol{X} = \boldsymbol{x})$. 
	\end{enumerate}
	The unconfoundedness condition states that there are no additional unobserved confounders affecting the treatment and potential outcomes conditional on the observed covariate $\boldsymbol{X}$  (e.g. \citet{causal1983}). The common support condition is frequently used in the causal inference literature, see e.g. \citet{2003ATE}, \citet{2007Firpo}, \citet{2021Sun}. Assumption \ref{assum:C1} identifies the marginal distributions of $Y(1)$ and $Y(0)$ through the IPW technique.

	Define $U_{j}(t)=F_{j}^{\leftarrow}(1-1/t)$ for $j=0,1$, $t>1$, where $F_{j}$ is the cumulative distribution function (cdf) of $Y(j)$ and $^\leftarrow$ represents the left continuous inverse function. Throughout the paper, we assume that for $j=0,1$, there exist $\gamma_{j}\in\mathbb{R}$ (i.e., EVI of $Y(j)$), and a positive function $a_{j}$ such that for any $x>0$,  
	\begin{equation}\label{eq:firstorder}
		\lim\limits_{t\to\infty}\frac{U_{j}(tx)-U_{j}(t)}{a_{j}(t)}=\left\{
		\begin{aligned}
			&\frac{x^{\gamma_{j}}-1}{\gamma_{j}},\quad &\text{if}\ \gamma_{j}\neq0,\\	
			&\log(x),\quad &\text{if}\  \gamma_{j}=0.\\				
		\end{aligned}
		\right.
	\end{equation}
	Condition \eqref{eq:firstorder} is also called the first-order condition of $Y(j)$ in EVT. It is a mild condition and is satisfied by most distributions, such as $t$-distribution, normal distribution, and Beta distribution.

	There are several types of estimators for EVI (denoted by $\gamma$), such as the Hill estimator \citep{Hill1975}, maximum likelihood estimator \citep{MLE1987,MLE2004}, moment estimator \citep{1989moment}, probability-weighted moment estimator \citep{Hosking1985} and so on. Hill estimator is designed for $\gamma>0$; maximum likelihood estimator is suitable for $\gamma>-1/2$;  probability-weighted moment estimator is applicable for $\gamma<1$. Moment estimator and Pickands estimator are feasible for $\gamma\in\mathbb{R}$, while the Pickands estimator generally exhibits inferior finite-sample performance relative to the moment estimator \citep{2006evt}.
	
	We review the moment estimator of EVI. Let $W_{1},W_{2},\dots,W_{n}$ be independent and identically distributed random variables with cdf $F_{W}$. Denote $U_{W}(t)=F_{W}^{\leftarrow}(1-1/t)$ for $t>1$. Suppose condition \eqref{eq:firstorder} holds for $U_{W}$ with suitable function $a_{W}(t)>0$, EVI $\gamma_{W}\in\mathbb{R}$, and $U_{W}(\infty)>0$. By Lemma 3.5.1 in \citet{2006evt}, we have that, as $n\to\infty$, \begin{equation*}
		\frac{M_{n,W}^{(j)}}{(a_{W}(n/k)/U_{W}(n/k))^{j}}\stackrel{P}\rightarrow\prod_{i=1}^{j}\frac{i}{1-i\gamma_{W-}},\quad j=1,2,
	\end{equation*} where $M_{n,W}^{(j)}=\frac{1}{k}\sum_{i=0}^{k-1}(\log W_{n-i,n}-\log W_{n-k,n})^{j}$, $\gamma_{W-}=\min\{0,\gamma_{W}\}$,  $W_{1,n}\leq W_{2,n}\leq\dots\leq W_{n,n}$ are order statistics, and $k$ is a pre-specified intermediate sequence satisfying $k=k(n)\to\infty$ and $k/n\to 0$ as $n\to\infty$. Then one can obtain the estimates of $\gamma_{W}$ by algebraic calculation as follows:
	$$\widehat{\gamma}_{W}=M_{n,W}^{(1)}+1-\frac{1}{2}\suit{1-\frac{(M_{n,W}^{(1)})^2}{M_{n,W}^{(2)}}}^{-1}.$$
	
	\section{Causal moment estimation of EVI}\label{section:3}

	In this section, we consider the causal moment estimation of $\gamma_{1}$ and $\gamma_{0}$. Within our unified framework, $\gamma_1$ and $\gamma_0$ are real-valued, implying that the distributions of $Y(1)$ and $Y(0)$ can be heavy-tailed, light-tailed or short-tailed. %

	Combining the IPW technique commonly applied in causal inference with moment estimation in EVT, we propose causal moment estimators of $\gamma_{1}$ and $\gamma_{0}$ as follows:
	$$\widehat{\gamma}_{1M}=M_{n1}^{(1)}+1-\frac{1}{2}\suit{1-\frac{(M_{n1}^{(1)})^2}{M_{n1}^{(2)}}}^{-1},\quad\widehat{\gamma}_{0M}=M_{n0}^{(1)}+1-\frac{1}{2}\suit{1-\frac{(M_{n0}^{(1)})^2}{M_{n0}^{(2)}}}^{-1},$$
	where \begin{equation}\label{causal tail moments}
		\begin{aligned}
			M_{n1}^{(1)}&=\frac{1}{k}\sum_{i=1}^{n}(\log(Y_{i})-\log(\widehat{Q}_{Y(1)}(1-k/n)))\frac{D_{i}}{\widehat{\Pi}(\boldsymbol{X}_{i})}\mathcal{I}\suit{Y_{i}>\widehat{Q}_{Y(1)}(1-k/n)},\\
			M_{n1}^{(2)}&=\frac{1}{k}\sum_{i=1}^{n}(\log(Y_{i})-\log(\widehat{Q}_{Y(1)}(1-k/n)))^2\frac{D_{i}}{\widehat{\Pi}(\boldsymbol{X}_{i})}\mathcal{I}\suit{Y_{i}>\widehat{Q}_{Y(1)}(1-k/n)},\\
			M_{n0}^{(1)}&=\frac{1}{k}\sum_{i=1}^{n}(\log(Y_{i})-\log(\widehat{Q}_{Y(0)}(1-k/n)))\frac{1-D_{i}}{1-\widehat{\Pi}(\boldsymbol{X}_{i})}\mathcal{I}\suit{Y_{i}>\widehat{Q}_{Y(0)}(1-k/n)},\\
			M_{n0}^{(2)}&=\frac{1}{k}\sum_{i=1}^{n}(\log(Y_{i})-\log(\widehat{Q}_{Y(0)}(1-k/n)))^2\frac{1-D_{i}}{1-\widehat{\Pi}(\boldsymbol{X}_{i})}\mathcal{I}\suit{Y_{i}>\widehat{Q}_{Y(0)}(1-k/n)}.
		\end{aligned}
	\end{equation} 
	The quantile estimators $\widehat{Q}_{Y(1)}(1-k/n)$ and $\widehat{Q}_{Y(0)}(1-k/n)$ above are obtained as follows \citep{Zhang2018}:
	\begin{equation}\label{Zhang2018quantile} 
		\begin{aligned}
			&\widehat{Q}_{Y(1)}(1-k/n)=\arg\min_{q}\sum_{i=1}^{n}\frac{D_{i}}{\widehat{\Pi}(\boldsymbol{X}_{i})}(Y_{i}-q)\suit{1-k/n-\mathcal{I}\suit{Y_{i}\leq q}},\\
			&\widehat{Q}_{Y(0)}(1-k/n)=\arg\min_{q}\sum_{i=1}^{n}\frac{1-D_{i}}{1-\widehat{\Pi}(\boldsymbol{X}_{i})}(Y_{i}-q)\suit{1-k/n-\mathcal{I}\suit{Y_{i}\leq q}},	
		\end{aligned}
	\end{equation} where $\widehat{\Pi}(\boldsymbol{x})$ is the sieve estimator of $\Pi(\boldsymbol{x})$ \citep{2003ATE,2007Firpo,Deuber}, see Section \ref{SUP-section S1} for more details.

	To establish the asymptotic normality of the proposed estimators $ \widehat{\gamma}_{1M}$ and $\widehat{\gamma}_{0M}$, we make the following assumptions. 
	
	\begin{enumerate}
		
		\setcounter{enumi}{1}
		\item\label{assum:C2} For $j=0,1$, assume that $Q_{Y(j)}(1)>0$ such that $\log U_{j}(t)$ is well defined for sufficiently large $t$. In addition, there exist constants $\rho_{j}$, $\rho'_{j}$, a positive function $a_{j}$ and functions $A_{j}$, $B_{j}$ not changing sign eventually with $A_{j}(t)\to0,B_{j}(t)\to 0$ as $t\to\infty$ such that 
		\begin{equation*}
			\begin{aligned}
				\lim\limits_{t\to\infty}\frac{\frac{U_{j}(tx)-U_{j}(t)}{a_{j}(t)}-\frac{x^{\gamma_{j}}-1}{\gamma_{j}}}{A_{j}(t)}&=\int_{1}^{x}s^{\gamma_{j}-1}\int_{1}^{s}u^{\rho_{j}-1} du ds,\\%
				\lim\limits_{t\to\infty}\frac{\frac{\log U_{j}(tx)-\log U_{j}(t)}{a_{j}(t)/U_{j}(t)}-\frac{x^{\gamma_{j-}}-1}{\gamma_{j-}}}{B_{j}(t)}&=\int_{1}^{x}s^{\gamma_{j-}-1}\int_{1}^{s}u^{\rho'_{j}-1} du ds,\\%
			\end{aligned}
		\end{equation*} for $x>0,\gamma_{j}\neq\rho_{j}$, where $\gamma_{j-}=\min\{\gamma_{j},0\}$. In addition, $\sqrt{k}(|B_{j}(n/k)|+|A_{j}(n/k)|)\to 0$ as $n\to\infty$, and $\rho_{j}<0$ or $\rho_{j}=0$, $\gamma_{j}<0$. Throughout the paper, we denote $(x^{\gamma}-1)/\gamma=\log x$ for $x>0,\gamma=0$. %
	
	\item\label{assum:C3}  For $j=0,1$, $Y(j)$ and $Y(j)|\boldsymbol{X}$ are continuously distributed with density functions $f_{j}$ and $f_{j|\boldsymbol{X}}$ $P_{\boldsymbol{X}}$ a.s., respectively. 
	Also,  $f_{1}$ and $f_{0}$ are monotone in their right tails. Moreover, $f'_{j}(t)$ exists, $f_{j}(t)$ is positive for all $t$ in some left neighborhood of $U_{j}(\infty)$, and $$\lim\limits_{t\uparrow U_{j}(\infty)}\frac{(1-F_{j}(t))f_{j}'(t)}{(f_{j}(t))^2}=-\gamma_{j}-1.$$
	\item\label{assum:C4} Assumptions (d1) and (d2) in the Supplementary Material hold. %
\end{enumerate}

In Assumption (\ref{assum:C2}), the condition that $Q_{Y(1)}(1)>0$ ,$Q_{Y(0)}(1)>0$ can be satisfied by applying a suitable location shift to the data. Assumption (\ref{assum:C2}) represents second-order conditions and characterizes the speed of convergence for \eqref{eq:firstorder} \citep{2006evt}. More details of $B_{j}$ and $\rho'_{j}$ are shown in Section \ref{SUP-section S3} of the Supplementary Material and \citet{2006evt}. The first two parts of Assumption (\ref{assum:C3}) are common regularity conditions on $Y(j)$ \citep{Zhang2018,Deuber}, and the last part represents von Mises' condition in \citet{2006evt}. %
Assumption (d1) provides the convergence rate for the estimator of $\Pi(\boldsymbol{x})$, which is also achievable for a correctly specified parametric model of $\Pi(\boldsymbol{x})$; (d2) represents some moment conditions that ensure the existence of asymptotic variances for $\widehat{\gamma}_{1M}$ and $\widehat{\gamma}_{0M}$.%

The following theorem establishes the asymptotic normality of $\widehat{\gamma}_{1M}$ and $\widehat{\gamma}_{0M}$.

\begin{theorem}\label{theorem:1}
	Suppose assumptions (\ref{assum:C1})-(\ref{assum:C4}) hold. Then, as $n\to\infty$,
	$$(\sqrt{k}(\widehat{\gamma}_{1M}-\gamma_{1}),\sqrt{k}(\widehat{\gamma}_{0M}-\gamma_{0}))\stackrel{d}\rightarrow (R_{1},R_{0}),$$ where $(R_{1},R_{0})$ is a 2-dimensional normal vector with zero mean, and covariance matrix $$(C_{2}C\widetilde{\Sigma}C^{T}C_{2}^{T})_{[3:4]\times[3:4]}.$$ Here, $A_{[3:4]\times[3:4]}$ represents the submatrix of $A$ formed by its third and fourth rows and third and fourth columns. The $\widetilde{\Sigma}, C, C_{2}$ are defined in Section~\ref{SUP-subsection S4.2} and Section \ref{SUP-varestimate} of the Supplementary Material.
\end{theorem} %

\section{Moment estimation of extremal QTE and EndTE}\label{section:4}
\subsection{Extremal QTE}\label{subsection:4.1}
In this subsection, we consider the estimation of extremal QTE$(1-p)$ with $p\to 0,np=O(1)$. 
Set $d_{n}=k/(np)$. We impose the following assumption.
\begin{enumerate}
	\setcounter{enumi}{4}
	\item\label{assum:RA}Ratio Assumption:$$\lim\limits_{n\to\infty}\frac{a_{1}(n/k)q_{\gamma_{1}}(d_{n})}{a_{0}(n/k)q_{\gamma_{0}}(d_{n})}=\kappa\in[0,\infty],$$
	where $q_{\gamma_{j}}(t)=\int_{1}^{t}s^{\gamma_{j}-1}\log s ds$ for $j=0,1$.
\end{enumerate}

By~\eqref{eq:firstorder} and setting $t=n/k,x=k/(np)$,  we construct the estimator of $Q_{Y(j)}(1-p)$ by the following three steps.

\noindent First, for $j=0,1$, we estimate the scale function $a_{j}(n/k)$ by $$\widehat{a}_{j}(n/k)=\widehat{Q}_{Y(j)}(1-k/n)M_{nj}^{(1)}(1-\widehat{\gamma}_{j-}),$$where $$\widehat{\gamma}_{j-}=1-\frac{1}{2}\suit{1-\frac{(M_{nj}^{(1)})^2}{M_{nj}^{(2)}}}^{-1}.$$
Second, for $j=0,1$, we estimate $Q_{Y(j)}(1-p)$ by  $$\widehat{Q}_{Y(j)}(1-p)=\widehat{Q}_{Y(j)}(1-k/n)+\widehat{a}_{j}(n/k)\frac{\suit{\frac{k}{np}}^{\widehat{\gamma}_{jM}}-1}{\widehat{\gamma}_{jM}}.$$
Finally, we estimate $\text{QTE}(1-p)$ by $$\widehat{\text{QTE}}(1-p)=\widehat{Q}_{Y(1)}(1-p)-\widehat{Q}_{Y(0)}(1-p).$$

The following Theorems~\ref{theorem:2}-\ref{theorem:3} show the asymptotic properties of $\widehat{Q}_{Y(j)}(1-p)$ and $\widehat{\text{QTE}}(1-p)$.

\begin{theorem}\label{theorem:2} Under the conditions of Theorem~\ref{theorem:1} with $\log(d_{n})=o(\sqrt{k})$, we have that, as $n\to\infty$,
	\begin{equation*}
		\begin{aligned}
			&\sqrt{k}\suit{\frac{\widehat{Q}_{Y(1)}(1-p)-Q_{Y(1)}(1-p)}{a_{1}(n/k)q_{\gamma_{1}}(d_{n})},\,\frac{\widehat{Q}_{Y(0)}(1-p)-Q_{Y(0)}(1-p)}{a_{0}(n/k)q_{\gamma_{0}}(d_{n})}}\stackrel{d}\rightarrow (\Gamma_{1},\,\Gamma_{0}),
		\end{aligned}
	\end{equation*}
	where $\Gamma_{j}=\gamma_{j-}^2B_{j}+R_{j}-\gamma_{j-}S_{j}$ ($j=0,1$), and $R_{1}$ and $R_{0}$ are the same as in Theorem \ref{theorem:1} and $B_{j}, S_{j}$ are defined in Section \ref{SUP-subsection S4.3} of the Supplementary Material. In addition,  $(\gamma_{1-}^2B_{1}+R_{1}-\gamma_{1-}S_{1},\,\gamma_{0-}^2B_{0}+R_{0}-\gamma_{0-}S_{0})$ is a normal random vector with mean zero and covariance matrix $\Sigma_{\Gamma}$, which is defined in Section \ref{SUP-varestimate} of the Supplementary Material. 
\end{theorem}

\begin{theorem}\label{theorem:3}	Under all the assumptions in Theorem~\ref{theorem:2} and Assumption \eqref{assum:RA}, we have that, as $n\to\infty$,
	\begin{equation*}
		\begin{aligned}
			&\dfrac{\sqrt{k}}{\max\{a_{1}(n/k)q_{\gamma_{1}}(d_{n}),a_{0}(n/k)q_{\gamma_{0}}(d_{n})\}}(\widehat{\mathrm{QTE}}(1-p)-\mathrm{QTE}(1-p))\\
			&\stackrel{d}\rightarrow\min\{1,\kappa\}\Gamma_{1}-\min\{1,1/\kappa\}\Gamma_{0}\sim N(0,\sigma^2),
		\end{aligned}
	\end{equation*}
	where \begin{equation*}
		\sigma^2:=v_{\kappa}^{T}\Sigma_{\Gamma}v_{\kappa},
	\end{equation*}
	and $$ v_{\kappa}:=\begin{pmatrix}
		\min\{1,\kappa\}\\
		-\min\{1,1/\kappa\}\\
	\end{pmatrix}.$$Throughout the paper, we denote $1/0=\infty,1/\infty=0$.
\end{theorem}

\subsection{Moment estimation of EndTE}\label{subsection:4.2}
In this subsection, we consider the moment estimation of EndTE in the case of $\gamma_{1}<0, \gamma_{0}<0$, which ensures that $Q_{Y(1)}(1)$ and $Q_{Y(0)}(1)$ are finite. 

Similar to constructing the estimators of $Q_{Y(1)}(1-p)$ and $Q_{Y(0)}(1-p)$, we estimate $Q_{Y(j)}(1)$ for $j=0,1$ by $$\widehat{Q}_{Y(j)}(1)=\widehat{Q}_{Y(j)}(1-k/n)-\frac{\widehat{a}_{j}(n/k)}{\widehat{\gamma}_{jM}}.$$%
We estimate $\text{EndTE}$ by $\widehat{\text{EndTE}}=\widehat{Q}_{Y(1)}(1)-\widehat{Q}_{Y(0)}(1)$. 

In Assumption~\eqref{assum:RA}, $\kappa$ can be represented by $\kappa=\lim\limits_{n\to\infty}\frac{a_{1}(n/k)\gamma^2_{0}}{a_{0}(n/k)\gamma^2_{1}}$.

The following Theorems~\ref{theorem:4} and \ref{theorem:5} show the asymptotic normality of $\widehat{Q}_{Y(j)}(1)$ ($j=0,1$) and $\widehat{\text{EndTE}}$. %

\begin{theorem}\label{theorem:4} Under all the assumptions in Theorem~\ref{theorem:2} with $\gamma_{1}<0, \gamma_{0}<0$, we have that, as $n\to\infty$, $$\sqrt{k}\suit{\gamma_{1}^2\frac{\widehat{Q}_{Y(1)}(1)-Q_{Y(1)}(1)}{a_{1}(n/k)},\,\gamma_{0}^2\frac{\widehat{Q}_{Y(0)}(1)-Q_{Y(0)}(1)}{a_{0}(n/k)}}\stackrel{d}\rightarrow (\Gamma_{1},\,\Gamma_{0}).$$
\end{theorem}

\begin{theorem}\label{theorem:5}
	Under all the assumptions in Theorem~\ref{theorem:4}, together with Assumption~\eqref{assum:RA}, we have that, as $n\to\infty$,
	\begin{align*}
		&\dfrac{\sqrt{k}}{\max\{a_{1}(n/k)/\gamma_{1}^2,a_{0}(n/k)/\gamma_{0}^2\}}(\widehat{\mathrm{EndTE}}-\mathrm{EndTE})\stackrel{d}\rightarrow\min\{1,\kappa\}\Gamma_{1}-\min\{1,1/\kappa\}\Gamma_{0}.
	\end{align*}

\end{theorem}
\subsection{Construction of CI for \texorpdfstring{$\text{QTE}(1-p)$ and $\text{EndTE}$}{QTE(1-p) and EndTE}}\label{secCIconstruction}

Now, we construct the CI of $\text{QTE}(1-p)$. Theorem \ref{theorem:3} implies that the asymptotic variance of $\widehat{\textnormal{QTE}}(1-p)$ is $\sigma^2=v_{\kappa}^{T}\Sigma_{\Gamma}v_{\kappa}$. 	Therefore, we estimate $\sigma^2$ as follows:
$$
\widehat{\sigma}^2:=\widehat{v}_{\kappa}^{T}\widehat{\Sigma}_{\Gamma}\widehat{v}_{\kappa},
$$
where $$ \widehat{v}_{\kappa}:=\begin{pmatrix}
	\min\{1,\widehat{\kappa}\}\\
	-\min\{1,1/\widehat{\kappa}\}\\
\end{pmatrix}$$ with $\widehat{\kappa}=\frac{\widehat{a}_{1}(n/k)q_{\widehat{\gamma}_{1M}}(d_{n})}{\widehat{a}_{0}(n/k)q_{\widehat{\gamma}_{0M}}(d_{n})}$, and $\widehat{\Sigma}_{\Gamma}$ is defined in Section \ref{SUP-varestimate} of the Supplementary Material. 

The following Theorem \ref{theorem:6} establishes the consistency of $\widehat{\sigma}^2$.
\begin{theorem}\label{theorem:6}
	Under the conditions of Theorem~\ref{theorem:3}, we have that, 
	as $n\to\infty$,			
	$$\widehat{\sigma}^2\stackrel{P}\rightarrow\sigma^2.$$
\end{theorem}	

Hence, we construct the following approximated $(1-\alpha)-$CI for $\text{QTE}(1-p)$:
$$
\Bigg[\widehat{\textnormal{QTE}}(1-p)\pm z_{\alpha/2}\frac{\widehat{\sigma}}{\widehat{\beta_{n}}}\Bigg],
$$
where $\widehat{\beta}_{n}=\dfrac{\sqrt{k}}{\max\{\widehat{a}_{1}(n/k)q_{\widehat{\gamma}_{1M}}(d_{n}),\widehat{a}_{0}(n/k)q_{\widehat{\gamma}_{0M}}(d_{n})\}}$, and $z_{\alpha/2}$ is the $(1-\alpha/2)-$quantile of the standard normal distribution.

By Theorem \ref{theorem:5}, the asymptotic variance of $\widehat{\text{EndTE}}$ is $$\sigma^2_{\text{End}}=v_{\kappa}^{T}\Sigma_{\Gamma}v_{\kappa}.$$ Then, the corresponding approximated $(1-\alpha)-$CI for $\text{EndTE}$ can be obtained as follows:
$$
\Bigg[\widehat{\textnormal{EndTE}}\pm z_{\alpha/2}\frac{\widehat{\sigma}_{\text{End}}}{\widehat{\zeta}_{n}}\Bigg],
$$
where  $\widehat{\zeta}_{n}=\dfrac{\sqrt{k}}{\max\{\widehat{a}_{1}(n/k)/\widehat{\gamma}^2_{1M},\widehat{a}_{0}(n/k)/\widehat{\gamma}^2_{0M}\}}$ and $$
\widehat{\sigma}_{\text{End}}^2:=\widehat{v}_{\kappa}^{T}\widehat{\Sigma}_{\Gamma}\widehat{v}_{\kappa},
$$
with $\widehat{\kappa}=\frac{\widehat{a}_{1}(n/k)\widehat{\gamma}^2_{0M}}{\widehat{a}_{0}(n/k)\widehat{\gamma}^2_{1M}}$.  Then, we obtain the following Theorem \ref{theorem:7}, establishing the consistency of $\widehat{\sigma}^2_{\text{End}}$ to $\sigma^2_{\text{End}}$.
\begin{theorem}\label{theorem:7}
	Under the conditions of Theorem~\ref{theorem:5}, we have that, 
	as $n\to\infty$,			
	$$\widehat{\sigma}_{\textnormal{End}}^2\stackrel{P}\rightarrow\sigma_{\textnormal{End}}^2.$$
\end{theorem}	

\section{Simulation}\label{section:5}
In this section, we carry out simulations to explore the finite-sample performance of the proposed estimators. In all simulations, we set $n=600,1000,2000$, and the number of repetitions for all numerical experiments is $M=1000$.

Let $X\sim \text{Unif}[0,1]$ be a uniformly distributed random variable, and $U\sim \text{Unif}[0,1]$ independent of  $(X,Y(1),Y(0))$. The treatment is assigned according to 
$D=\mathcal{I}\suit{U\leq \Pi(X)}$, where the propensity score  is specified by
$\Pi(x)=\frac{e^{x}}{1+e^{x}}-0.1$.  Such specification ensures that the probabilities of $D=1$ and $D=0$ are reasonably balanced. Consider the following six models for the potential outcomes:
\begin{itemize}
	\item[(1)]$Y(1)=10|S_{1}|(X+1),Y(0)= 5|S_{0}|(X+1),S_{1}\sim t_{8},S_{0}\sim t_{8}$, $S_{1}\perp\!\!\!\!\perp  S_{0}$ and $(S_{1},S_{0})\perp\!\!\!\!\perp X$.%
	\item[(2)]$Y(1)=10|S_{1}|(X+1),Y(0)= 5|S_{0}|(X+1),S_{1}\sim t_{5},S_{0}\sim t_{8}$, $S_{1}\perp\!\!\!\!\perp  S_{0}$ and $(S_{1},S_{0})\perp\!\!\!\!\perp X$. %

	\item[(3)]$Y(1)=5S_{1},Y(0)=5S_{0},S_{1}|X=x\sim N(x,1),S_{0}|X=x\sim N(x+1,4)$, $S_{1}\perp\!\!\!\!\perp S_{0}|X$. %
	\item[(4)]$Y(1)=S_{1}+3X,Y(0)=S_{0}+X,S_{1}\sim 
	\text{Unif}(2,5),S_{0}\sim 	\text{EXP}(1)$, $S_{1}\perp\!\!\!\!\perp  S_{0}$ and $(S_{1},S_{0})\perp\!\!\!\!\perp X$.%
	
	\item[(5)]$Y(1)=5S_{1}+5+3X,Y(0)= 4S_{0}+2+2X,S_{1}\sim 	\text{Beta}(2,3),S_{0}\sim 	\text{Beta}(1.5,4)$, $S_{1}\perp\!\!\!\!\perp S_{0}$ and $(S_{1},S_{0})\perp\!\!\!\!\perp X$. %
	
	\item[(6)]$Y(1)=5|S_{1}|(X+1),Y(0)=S_{0}+3X,S_{1}\sim t_{8},S_{0}\sim\text{Unif}(2,5)$. We set $S_{1}\perp\!\!\!\!\perp  S_{0}$ and $(S_{1},S_{0})\perp\!\!\!\!\perp  X$. %
\end{itemize}
Here, $\text{EXP}(1)$ denotes the standard exponential distribution, and  $\text{Beta}(\alpha,\beta)(\alpha,\beta>0)$ denotes the Beta distribution with density function $$f(x)=\frac{\Gamma(\alpha+\beta)}{\Gamma(\alpha)\Gamma(\beta)}x^{\alpha-1}(1-x)^{\beta-1},\quad 0<x<1.$$

Our goals are to estimate $\gamma_{j}$ $(j=0,1)$, $\text{QTE}(1-p)$ in Models (1)-(6) with $p\in\{0.01,0.005,0.001\}$, and $\text{EndTE}=Q_{Y(1)}(1)-Q_{Y(0)}(1)$ in Model (5). Table \ref{tab1} shows some properties of Models (1)-(6). For $\text{QTE}(1-p)$, we generate 20 independent samples of size  $N=10^{8}$, and then we take the median of the 20 resulting estimates as the approximated true value of $\text{QTE}(1-p)$.%
\begin{table}[!htbp] %
	\caption{$\gamma_{j}$ $(j=0,1)$ and $\text{QTE}(1-p)$ $(p\in\{0.01,0.005,0.001\})$ for Models (1-6). }\label{tab1}
	\centering
	\begin{tabular}{|cccccc|} \hline %
		Model&$\gamma_{1}$ &$\gamma_{0}$& $\text{QTE}(0.99)$ &$\text{QTE}(0.995)$ & $\text{QTE}(0.999)$\\
		\hline
		(1)&1/8&1/8&26.59935& 30.62322& 40.82808\\
		(2)&1/5&1/8&36.65002& 44.62402& 68.28951\\
		(3)&0&0&-16.40417& -17.63113& -20.16217\\
		(4)&-1/2&0&  2.4295807& 1.8606396& 0.4167179\\
		(5)&-1/4&-1/5&5.189919& 5.212189& 5.224420\\
		(6)&1/8&-1/2&19.02321& 22.91806& 32.93324\\
		\hline
	\end{tabular}
\end{table}

\subsection{Estimation of \texorpdfstring{$\gamma_{1}$ and $\gamma_{0}$}{gamma1 and gamma0}}
We compare our proposed causal moment estimators with the following causal Pickands estimators \citep{Zhang2018}: $$\widehat{\gamma}_{jP}=\frac{1}{\log2}\log\suit{\frac{\widehat{Q}_{Y(j)}(1-k/n)-\widehat{Q}_{Y(j)}(1-2k/n)}{\widehat{Q}_{Y(j)}(1-2k/n)-\widehat{Q}_{Y(j)}(1-4k/n)}},\quad j=0,1,$$where $\widehat{Q}_{Y(j)}$ is defined in \eqref{Zhang2018quantile} in Section~\ref{section:3}. %
To evaluate the performance of these estimators, we calculate mean squared error (MSE) by $$\text{MSE}_{j}=\frac{1}{M}\sum_{m=1}^{M}(\widehat{\gamma}^{(m)}_{j}-\gamma_{j})^2,\quad j=0,1,$$
where $\widehat{\gamma}^{(m)}_{j}$ is the estimate of $\gamma_{j}$ in the $m$-th repetition.

\begin{figure}
	
	\centering{
		
		\includegraphics[width=1\textwidth,height=3in]{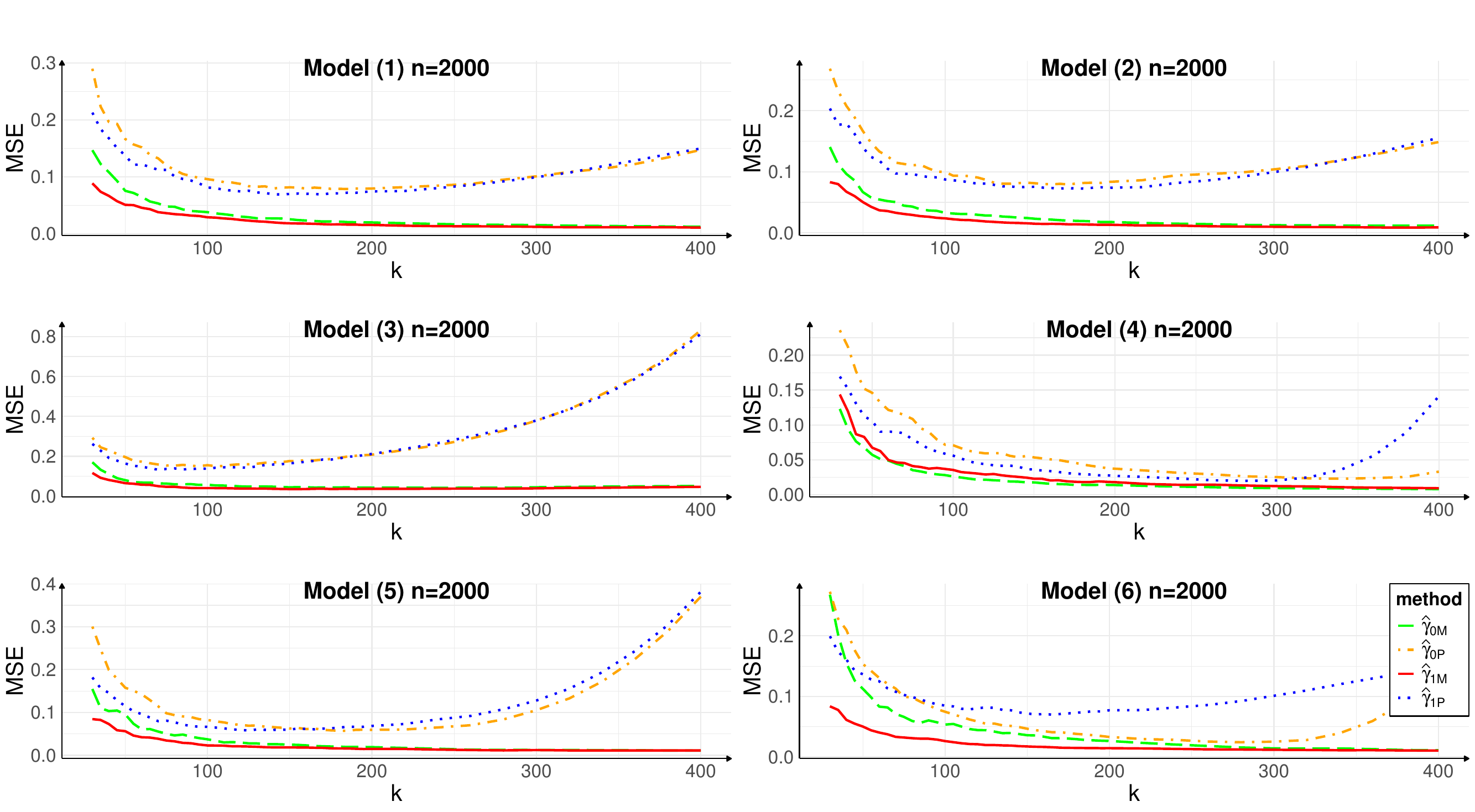}\\
		
	}
	
	\caption{The plots of MSEs of different estimators of $\gamma_{1}$ and $\gamma_{0}$ with $n=2000$ in Models (1)-(6). The red solid, blue dotted, green longdash and orange dotdash lines represent the MSEs of $\widehat{\gamma}_{1M}$, $\widehat{\gamma}_{1P}$, $\widehat{\gamma}_{0M}$ and $\widehat{\gamma}_{0P}$, respectively.}
	\label{fig:subfigures n=2000gamma}
\end{figure}

Figure~\ref{fig:subfigures n=2000gamma} shows MSEs of the proposed estimators and the causal Pickands estimators for $\gamma_{1}$ and $\gamma_{0}$ with sample size $n=2000$ across a range of $k$ in Models (1)-(6). The corresponding results for $n=600$ and $n=1000$ are reported in Figures~\ref{SUP-fig:subfigures n=600gamma}-\ref{SUP-fig:subfigures n=1000gamma} in Section \ref{SUP-additional} in Supplementary Material. Overall, our proposed estimators of $\gamma_{1}$ and $\gamma_{0}$ show superior performance compared with the causal Pickands estimators in all models except in Model (4) for $\gamma_{1}$, while $\widehat{\gamma}_{1M}$ still performs satisfactorily. In addition, the MSEs remain relatively low over a broad range of $k$ and decrease as the sample size $n$ increases, which demonstrates the stability of our proposed estimators of $\gamma_{j}$ across different values of $k$. In comparison, the MSE curves for causal Pickands estimators tend to display a U-shaped pattern in a narrower range of $k$, which indicates that sufficiently large $k$ can substantially deteriorate their performance.

\subsection{Extremal QTE and EndTE}
For the estimation of $\text{QTE}(1-p)$, we compare our proposed estimators with the following estimators: $$\widehat{\text{QTE}}_{P}(1-p)=\widehat{Q}_{Y(1),P}(1-p)-\widehat{Q}_{Y(0),P}(1-p),$$
$$\widehat{\text{QTE}}_{\text{naive}}(1-p)=\widehat{Q}_{Y(1),\text{naive}}(1-p)-\widehat{Q}_{Y(0),\text{naive}}(1-p),$$where
$$\widehat{Q}_{Y(j),P}(1-p)=\widehat{Q}_{Y(j)}(1-k/n)+\widehat{a}_{j}(n/k)\frac{\suit{\frac{k}{np}}^{\widehat{\gamma}_{jP}}-1}{\widehat{\gamma}_{jP}},$$
$$\widehat{Q}_{Y(1),\text{naive}}(1-p)=\arg\min_{q}\sum_{i=1}^{n}\frac{D_{i}}{\widehat{\Pi}(\boldsymbol{X}_{i})}(Y_{i}-q)\suit{1-p-\mathcal{I}\suit{Y_{i}\leq q}},$$
$$\widehat{Q}_{Y(0),\text{naive}}(1-p)=\arg\min_{q}\sum_{i=1}^{n}\frac{1-D_{i}}{1-\widehat{\Pi}(\boldsymbol{X}_{i})}(Y_{i}-q)\suit{1-p-\mathcal{I}\suit{Y_{i}\leq q}}.$$

	For the estimation of EndTE, we compare our proposed estimators (set as $\widehat{\text{EndTE}}=\widehat{Q}_{Y(1)}(1)-\widehat{Q}_{Y(0)}(1)$) with the following estimators: 
	$$\widehat{\text{EndTE}}_{P}=\widehat{Q}_{Y(1),P}(1)-\widehat{Q}_{Y(0),P}(1),$$
	and
	$$\widehat{\text{EndTE}}_{\text{Zhang}}=\widehat{Q}_{Y(1),\text{Zhang}}(1)-\widehat{Q}_{Y(0),\text{Zhang}}(1),$$where for $j=0,1$, $$\widehat{Q}_{Y(j),P}(1)=\widehat{Q}_{Y(j)}(1-k/n)-\frac{\widehat{a}_{j}(n/k)}{\widehat{\gamma}_{jP}},$$ $$\widehat{Q}_{Y(j),\text{Zhang}}(1)=\sum_{l=1}^{3}\widehat{r}_{n,l}\widehat{Q}_{Y(j)}(1-\tau_{n,l}),\quad (\tau_{n,1},\tau_{n,2},\tau_{n,3})=(5/n,17.5/n,30/n).$$ The weights $\{\widehat{r}_{n,l}\}_{l=1}^{3}$ satisfy $$\sum_{l=1}^{3}\widehat{r}_{n,l}=1,\quad \sum_{l=1}^{3}\widehat{r}_{n,l}k_{l}^{-\widehat{\gamma}_{1}}=0,\quad \sum_{l=1}^{3}\widehat{r}_{n,l}k_{l}^{-\widehat{\gamma}_{0}}=0,$$where $\widehat{\gamma}_{1}$ and $\widehat{\gamma}_{0}$ are some estimators of $\gamma_{1}$ and $\gamma_{0}$ \citep{Zhang2018}, and $k_{l}=n\tau_{n,l},l=1,2,3$. We apply the symbols $\widehat{\text{EndTE}}_{\text{Zhang},P}$, $\widehat{\text{EndTE}}_{\text{Zhang},M}$ to denote $\widehat{\text{EndTE}}_{\text{Zhang}}$ with $\widehat{\gamma}_{j}=\widehat{\gamma}_{jP}$, $\widehat{\gamma}_{j}=\widehat{\gamma}_{jM}$, respectively.

To evaluate the performance of different estimators, we calculate the $\text{MSE-qte}$ as follows:
$$ \text{MSE-qte}=\frac{1}{M}\sum_{m=1}^{M}\suit{\frac{\widehat{\text{QTE}}^{(m)}(1-p)}{\text{QTE}(1-p)}-1}^2$$ for Models (1)-(3) and (6) (as the simulated true QTE for Models (1)-(3) and (6) are relatively large in absolute value). And we calculate $$ \text{MSE-qte}=\frac{1}{M}\sum_{m=1}^{M}(\widehat{\text{QTE}}^{(m)}(1-p)-\text{QTE}(1-p))^2$$ for Models (4)-(5) (as the simulated true QTE for Models (4)-(5) are relatively small),  where $\widehat{\text{QTE}}^{(m)}(1-p)$ is the estimate for $\text{QTE}(1-p)$ in $m$-th repetition.
And we define 	$$\text{MSE-ete}=\frac{1}{M}\sum_{m=1}^{M}(\widehat{\text{EndTE}}^{(m)}-\text{EndTE})^2,$$ where $\widehat{\text{EndTE}}^{(m)}$ is the estimate for $\text{EndTE}$ in $m$-th repetition.

\begin{figure}
	\centering{
		
		\includegraphics[width=1\textwidth]{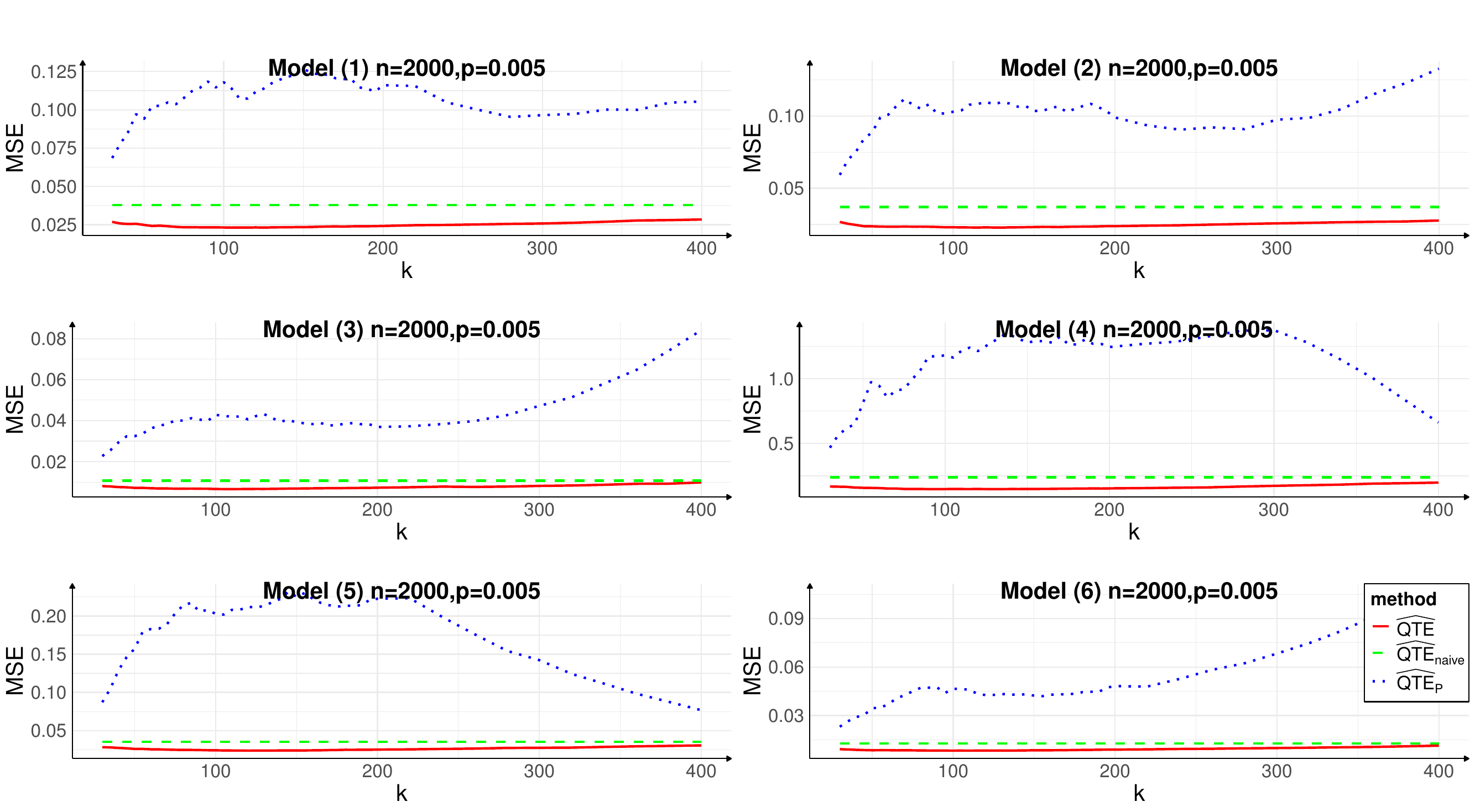}\\
		
	}	
	\caption{The plots of MSEs of three estimators of $\text{QTE}(1-p)$ in Models (1)-(6) for $n=2000,p=0.005$. The red solid, blue dotted, green dashed lines represent $\text{MSE-qte}$ for $\widehat{\text{QTE}}(1-p)$, $\widehat{\text{QTE}}_{P}(1-p)$ and $\widehat{\text{QTE}}_{\text{naive}}(1-p)$, respectively.}
	\label{fig:subfigures model1-6}
	
\end{figure}%

Figure \ref{fig:subfigures model1-6} shows the MSEs of different methods for estimating $\text{QTE}(1-p)$ across different values of $k$ in Models (1)-(6) with $(n,p)=(2000,0.005)$, while results of other settings are shown in Figures~\ref{SUP-fig:subfigures model1}-\ref{SUP-fig:subfigures model6} in Section \ref{SUP-additional} of Supplementary Material. Our proposed estimators outperform other methods over a wide range of $k$ and many settings, which highlights the favorable performance in the considered settings for the proposed estimators for extremal QTE estimation. 

\begin{figure}[htbp]
	\centering
	\includegraphics[height=3in]{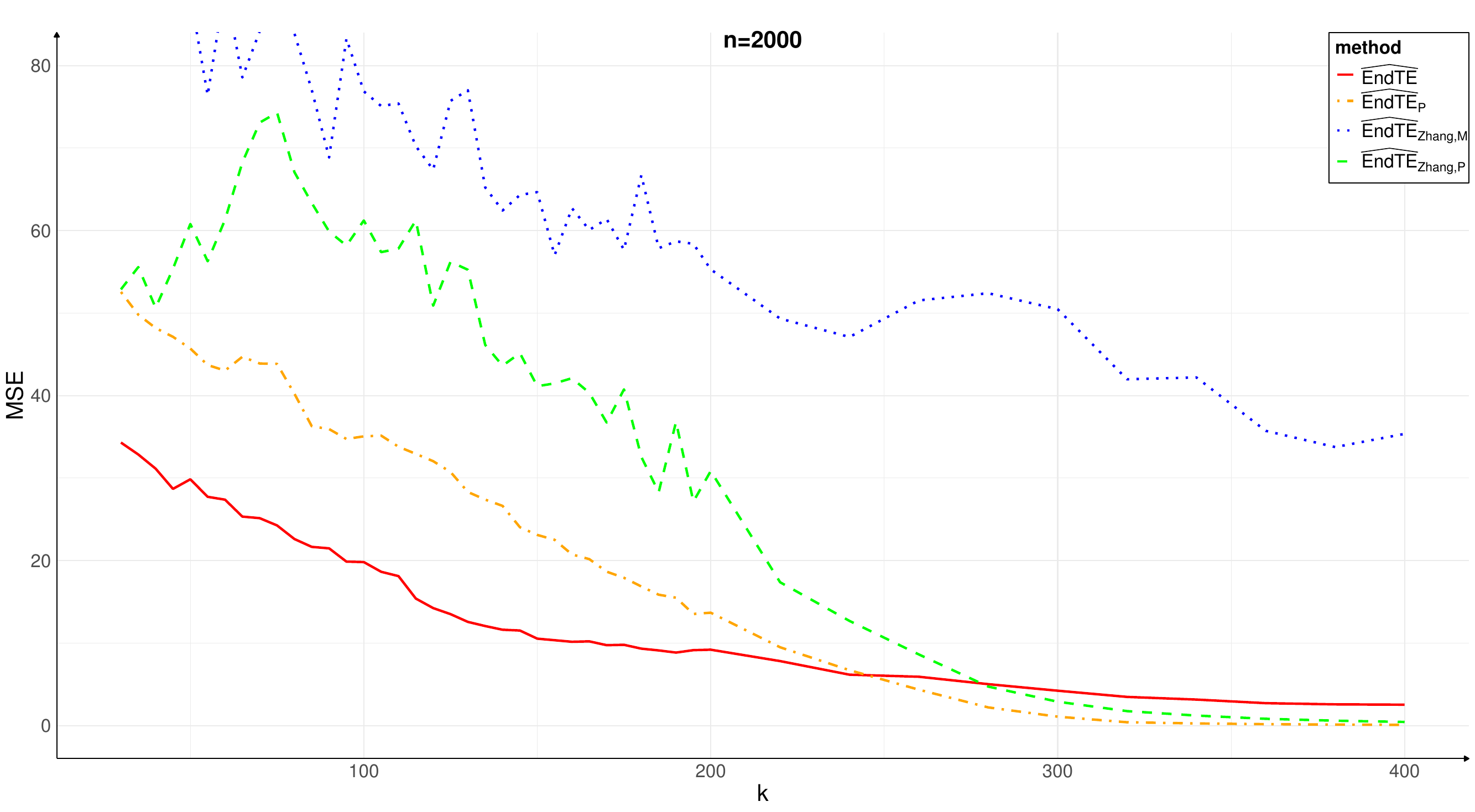}\\
	\caption{The plots of MSEs of four estimators of EndTE in Model (5) with $n=2000$. The red solid, orange dotdashed, blue dotted, green dashed lines represent MSEs of $\widehat{\text{EndTE}}$, $\widehat{\text{EndTE}}_{P}$, $\widehat{\text{EndTE}}_{\text{Zhang},M}$, $\widehat{\text{EndTE}}_{\text{Zhang},P}$, respectively.}
	\label{fig:subfigures endte2000}
\end{figure}

Figure~\ref{fig:subfigures endte2000} presents the MSEs of $\widehat{\text{EndTE}}$ for $n=2000$; the corresponding results for $n=600$ and $n=1000$ are reported in Figure~\ref{SUP-fig:subfigures endte} in Section \ref{SUP-additional} in Supplementary Material. In addition, Figure~\ref{fig:subfigures endte2000} displays the MSEs of $\widehat{\text{EndTE}}_{P}$, $\widehat{\text{EndTE}}_{\text{Zhang,P}}$ and $\widehat{\text{EndTE}}_{\text{Zhang,M}}$ across different choices of $k$ in Model (5). %
For a wide range of $k$, especially for relatively small $k$, our proposed estimator $\widehat{\text{EndTE}}$ has satisfactory performance. %

\begin{figure}[!htbp]
\includegraphics[width=1\textwidth,height=8cm]{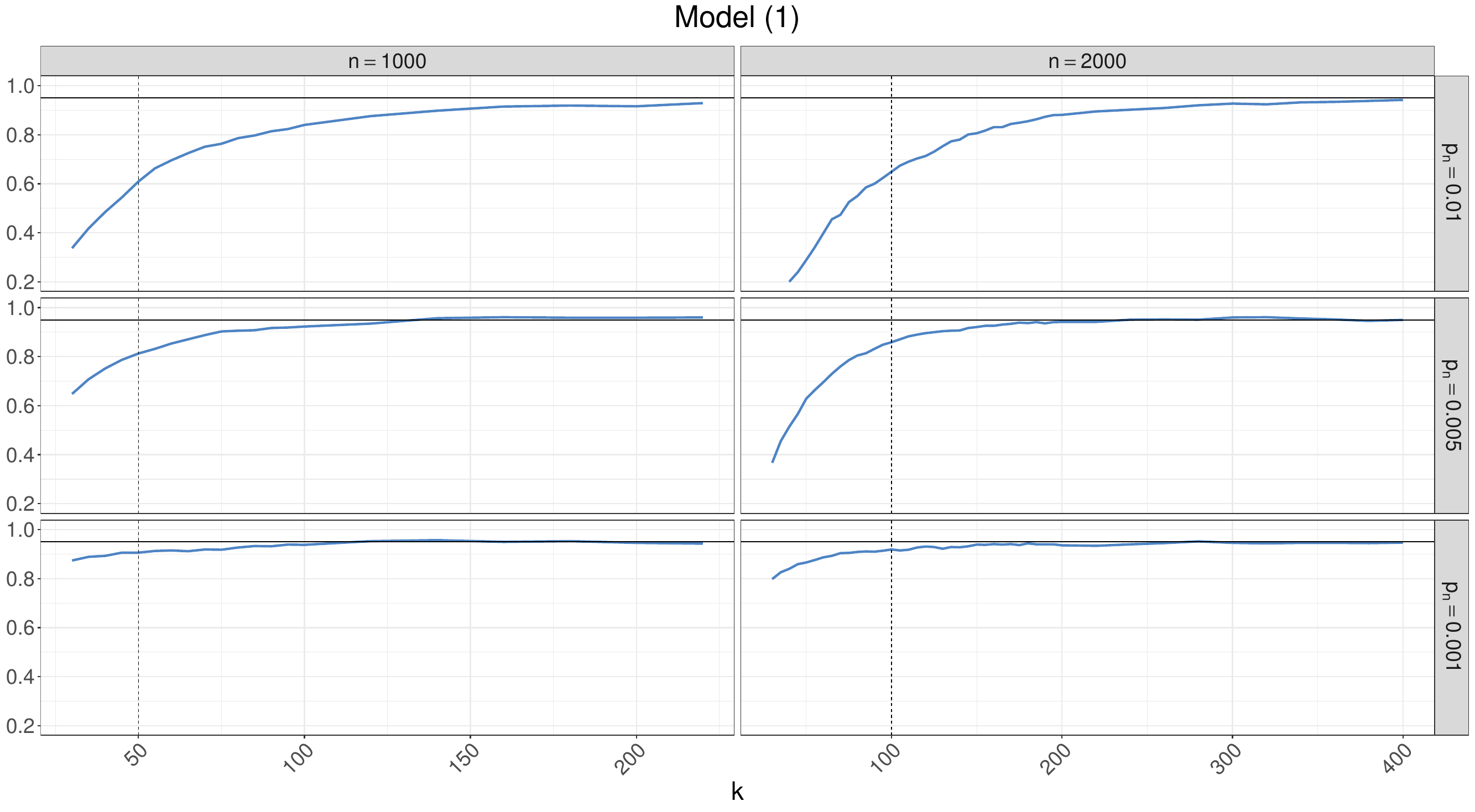}
\caption{Plots of empirical coverage of CIs for extremal QTE$(1-p)$ under Model (1). The vertical dashed line indicates that $k=0.05n$.} 
\label{fig:subfigures model1CI}
\end{figure}

Figures~\ref{fig:subfigures model1CI} in the main paper and Figures \ref{SUP-fig:subfigures model2CI}-\ref{SUP-fig:subfigures CImodel5end} in the Supplementary Material show the empirical coverage probabilities of CIs for extremal QTE$(1-p)$ across different values of $k$ under Models (1)-(6), and EndTE under Model (5) with $n=1000,2000$. The presented empirical coverage results indicate that the proposed estimator performs satisfactorily over larger values of $k$, and the empirical probabilities are close to the nominal 95\% level for $p=0.001$. However, for moderate values of $p$ and smaller values of $k$, the CIs tend to exhibit undercoverage in Models (1)-(6). For smaller values of $p$, the CIs tend to exhibit overcoverage in Model (5).%

\section{Application}\label{section:6}

In this section, we apply our proposed estimators to evaluate the tail treatment effects of NSW Demonstration, a labor training program, on the right tail of income in 1978. NSW was a US federally-funded program whose target was providing work experience for individuals faced with economic and social problems \citep{manpower1980summary,LaLonde,dehejia1999causal,dehejia2002propensity}. %

We use a Lalonde dataset of NSW from R package `MatchIt' \citep{matchit}, which contains 614 observations with 429 control samples and 185 treated samples. The treated group comes from NSW and the comparison group comes from the Current Population Survey (CPS), specifically the CPS3 subsample. The dataset can also be downloaded from http://users.nber.org/$\sim$rdehejia/nswdata2.html. We set $D$ as a treatment indicator which equals 1 if receiving treatment. The covariates $\boldsymbol{X}$ contain age (in years), race, education in number of years of schooling, married (1 if married, 0 otherwise), an indicator for having no degree, RE74 (RE74 denotes income in 1974, measured in thousands of U.S. dollars), and RE75 (RE75 denotes income in 1975, measured in thousands of U.S. dollars). The outcome $Y$ is the income in 1978 (measured in thousands of U.S. dollars). Our goals are to estimate $\gamma_{j}$ $(j=0,1)$, $\text{QTE}(1-p)$ for $p\in \set{0.005,0.002,0.001}$. For the estimation of the propensity score, we directly apply logistic regression with linear form of all covariates. %
\begin{figure}[htbp]
\centering
\includegraphics[width=1\textwidth,height=4in]{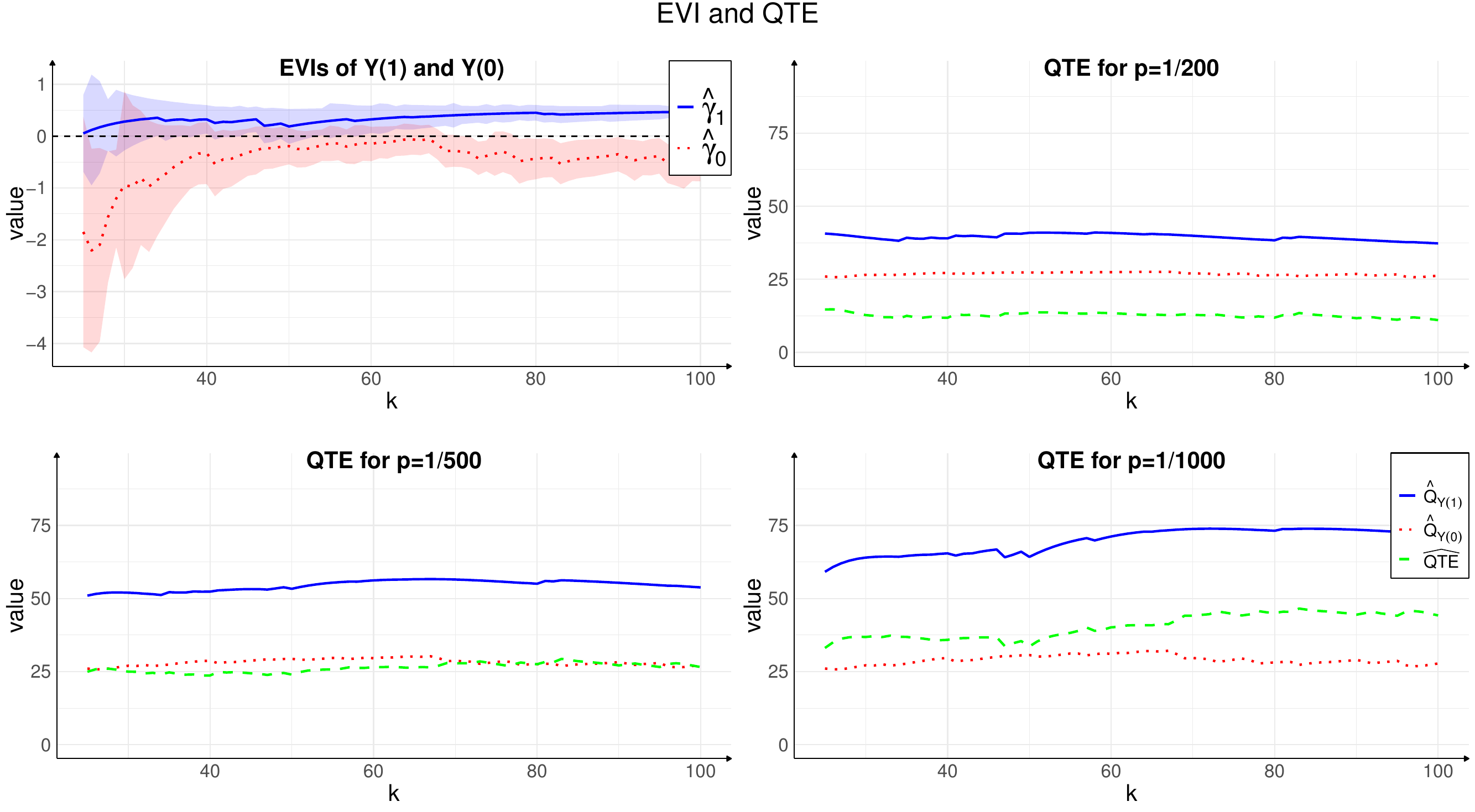}\\
\caption{The upper-left panel show the estimates of $\widehat{\gamma}_{j}$ $(j=0,1)$ over different levels of $k$ and the corresponding 95\% CIs. The blue solid and the red dotted line represent $\widehat{\gamma}_{1}$ and $\widehat{\gamma}_{0}$, respectively. The other three plots show the estimates of $\widehat{Q}_{Y(j)}(1-p)$ and $\widehat{\text{QTE}}(1-p)$ over different levels of $k$.  The blue solid, red dotted, green dashed lines represent $\widehat{Q}_{Y(1)}(1-p)$, $\widehat{Q}_{Y(0)}(1-p)$ and $\widehat{\text{QTE}}(1-p)$, respectively.}
\label{fig:subfigures 4}
\end{figure}

\begin{figure}[htbp]
\centering
\includegraphics[width=1\textwidth]{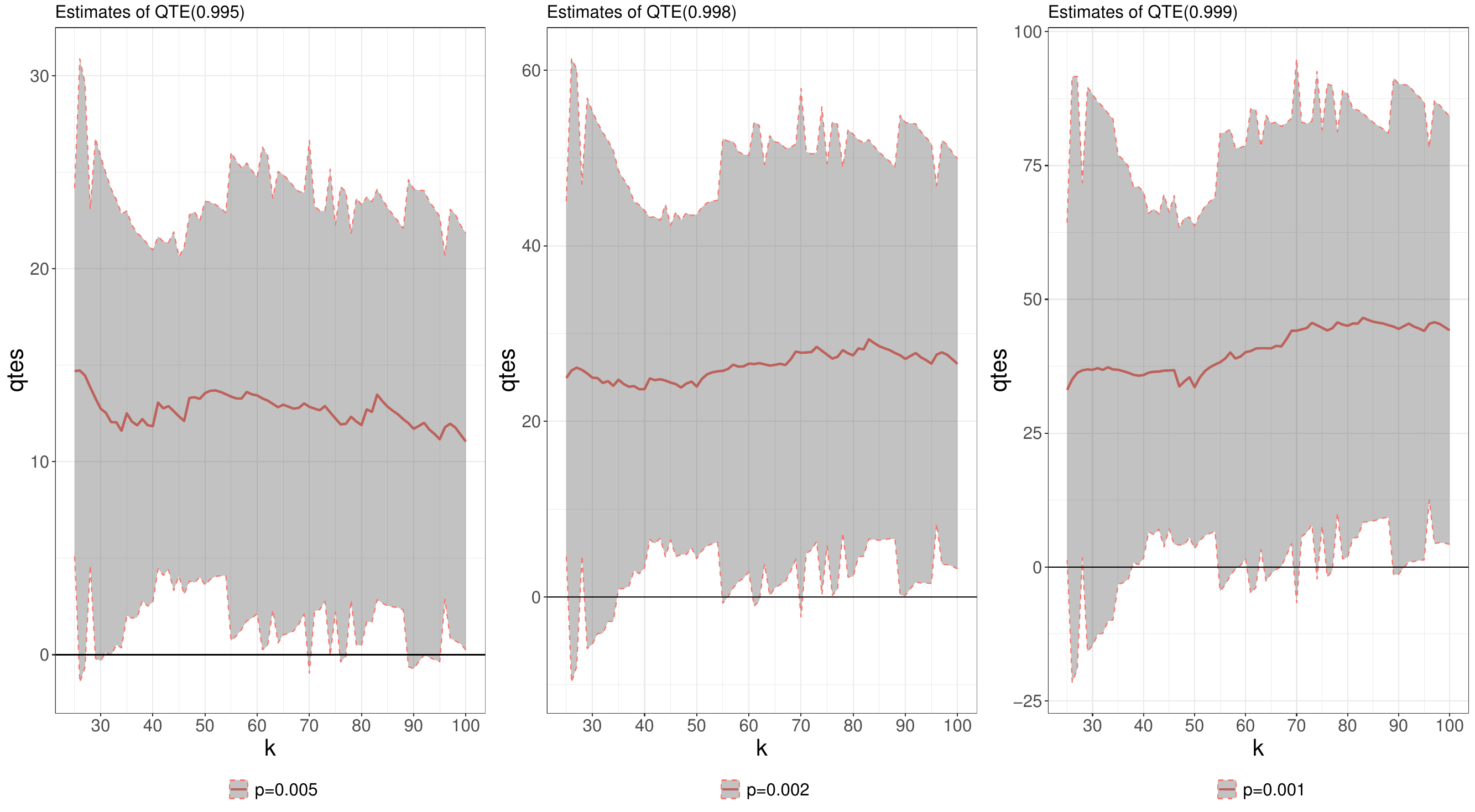}\\
\caption{Point estimates and shaded 95\% CIs for extremal QTE$(1-p)$. }
\label{CI614}
\end{figure}

We first examine the estimated $\widehat{\gamma}_{j}$ across different values of $k$. The upper left of Figure~\ref{fig:subfigures 4} shows the curve of the estimates as well as the corresponding 95\% CIs. It illustrates that the estimates of $\gamma_{1}$ fluctuate and are positive over all the pre-specified $k$, but the CIs contain 0 for relatively small values of $k$, which indicates that $Y(1)$ can be heavy-tailed or light-tailed. In addition, the CIs for $\gamma_{0}$ across different values of $k$ contain 0 for a wide range of $k$, so it is hard to clearly justify whether $Y(0)$ is heavy-tailed, short-tailed or light-tailed at these values of $k$. These findings and uncertainty provide empirical support for the application of the proposed estimator for extremal QTE based on moment estimation, which indicates that our proposed estimation is both reasonable and practically applicable.

The other three plots of Figure \ref{fig:subfigures 4} show that the estimates of $\widehat{\text{QTE}}(1-p)$ fluctuate but remain positive over a wide range of $k$ pointwise. However, the CIs for extremal QTE$(1-p)$ are wide due to the small sample size (shown in Figure \ref{CI614}), indicating substantial uncertainty, which is one limitation of our paper. Hence, the result should be interpreted as an illustration of the proposed method rather than definitive evidence of a positive effect, and more accurate statistical inference is left as a potential direction for future research.

\begin{figure}[htbp]
\centering
\includegraphics[height=3in]{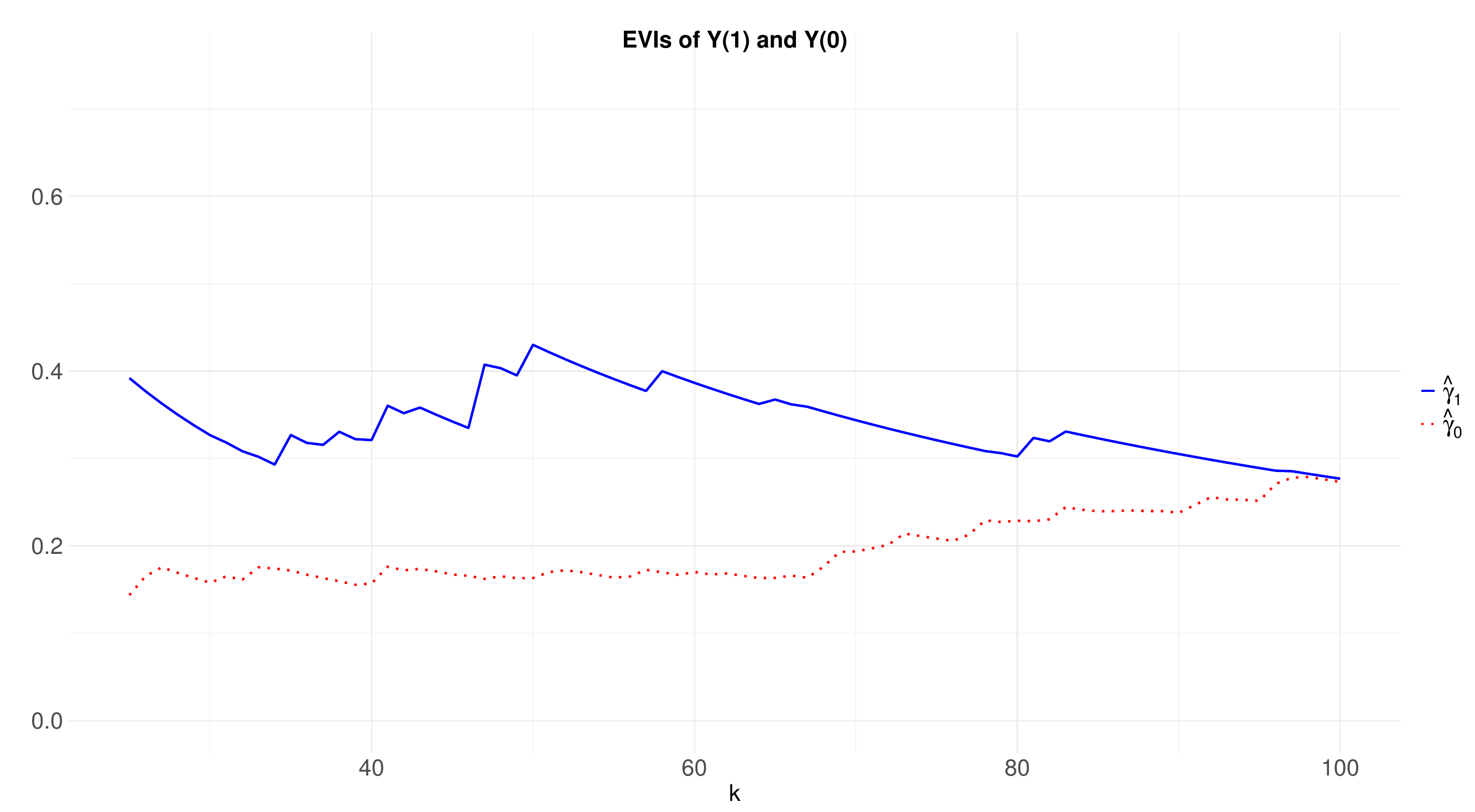}\\
\caption{The plots of $\widehat{\gamma}_{j}$ $(j=0,1)$ over different levels of $k$ under the heavy-tailed assumption. The blue solid and the red dotted lines represent $\widehat{\gamma}_{1}$ and $\widehat{\gamma}_{0}$, respectively.}
\label{fig:subfigures 5}
\end{figure}

\begin{figure}[htbp]
\centering
\includegraphics[width=5in,height=3in]{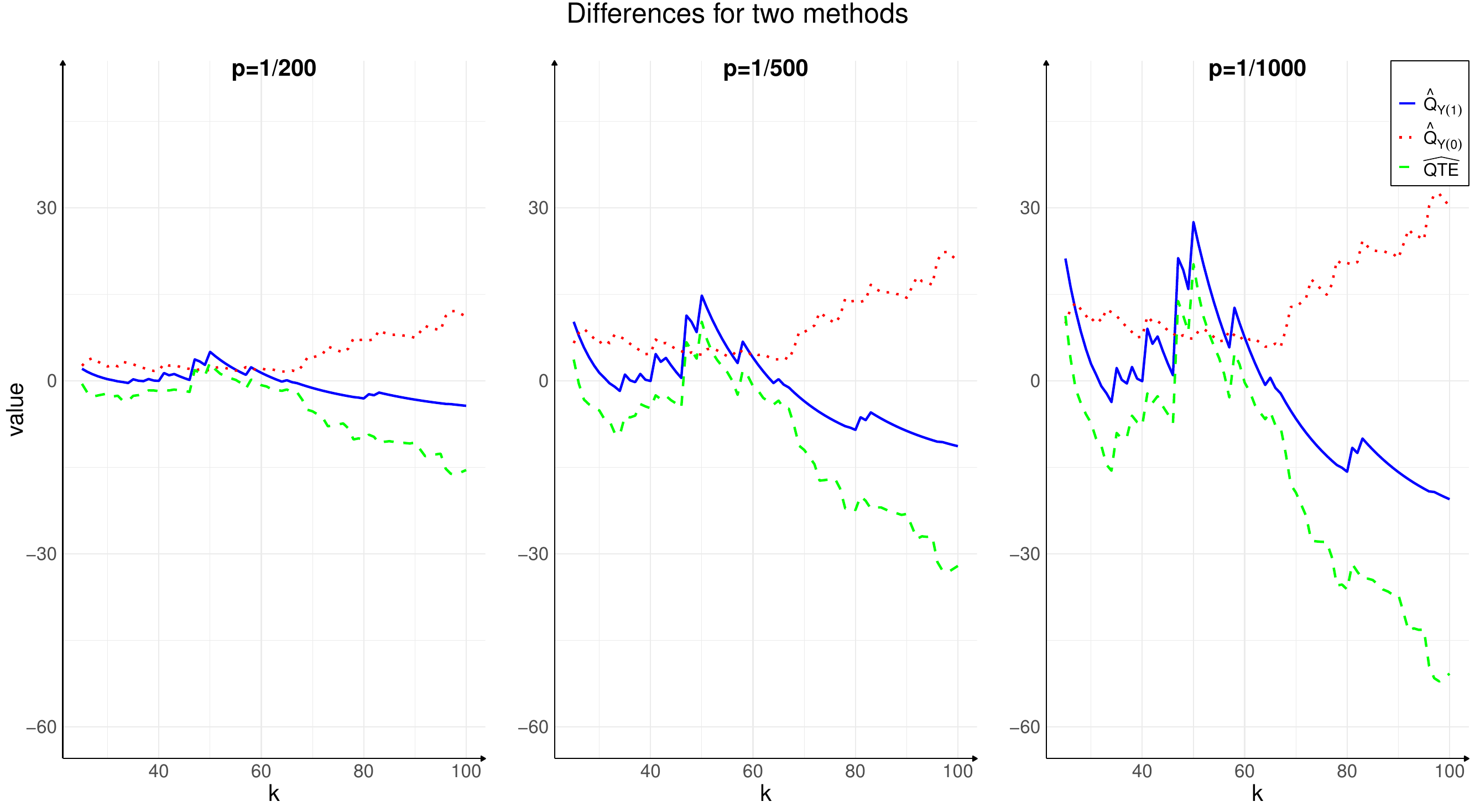}\\
\caption{The plots of the differences between \citet{Deuber}'s estimates and our proposed estimates. The blue solid, red dotted, green dashed lines represent $\widehat{Q}_{Y(1),\text{Deuber}}(1-p)-\widehat{Q}_{Y(1)}(1-p)$, $\widehat{Q}_{Y(0),\text{Deuber}}(1-p)-\widehat{Q}_{Y(0)}(1-p)$ and $\widehat{\text{QTE}}_{\text{Deuber}}(1-p)-\widehat{\text{QTE}}(1-p)$, respectively, where $\widehat{Q}_{Y(j),\text{Deuber}}(1-p)$ denotes \citet{Deuber}'s estimates for $Q_{Y(j)}(1-p)$, $j=0,1$, and $\widehat{\text{QTE}}_{\text{Deuber}}(1-p)=\widehat{Q}_{Y(1),\text{Deuber}}(1-p)-\widehat{Q}_{Y(0),\text{Deuber}}(1-p)$. }
\label{fig:subfigures 6}
\end{figure}

In addition, we also apply the causal Hill 
estimators proposed in \citet{Deuber}, which require both $Y(1)$ and $Y(0)$ to be heavy-tailed. Figure \ref{fig:subfigures 5} reports the resulting 
estimates of $\gamma_{1}$ and $\gamma_{0}$ across different values of $k$ with values below 0.2 for $\widehat{\gamma}_{0}$ and below 0.45 for $\widehat{\gamma}_{1}$. Although these estimates differ from our proposed moment-based 
methodology, Figure \ref{fig:subfigures 6} shows the differences of $\widehat{Q}_{Y(j)}(1-p)$ and $\widehat{\text{QTE}}(1-p)$ over different levels of $k$  between \citet{Deuber}'s estimates and our proposed estimates. It indicates that the corresponding 
estimates of $\text{QTE}(1-p)$ remain broadly comparable in magnitude 
over different extremal quantile levels of $p$ for smaller values of $k$, while for larger values of $k$, the QTE estimates for \cite{Deuber} tend to be much smaller than the proposed estimators, especially for smaller values of $p$. These findings suggest that the extremal QTE estimation may be sensitive to the extrapolation method and the choice of $k$ and motivate our proposed estimation framework that accommodates general tail behavior without imposing heavy-tailed assumption for the potential outcomes. %

\clearpage
\section*{Supplementary Materials}

The supplementary material presents the estimation of propensity score, additional assumptions, detailed proofs of the theorems and additional figures from the main paper.

\clearpage

\setcounter{section}{0}
\setcounter{equation}{0}
\setcounter{figure}{0}
\setcounter{table}{0}
\renewcommand{\theequation}{S\arabic{section}.\arabic{equation}}
\renewcommand{\thesection}{S\arabic{section}}
\renewcommand{\theHsection}{S.\arabic{section}}
\renewcommand{\theHequation}{S.\arabic{equation}}
\renewcommand{\theHfigure}{S.\arabic{figure}}

	\articletype{Supplementary Material{\hfill}}
	
	\author[1]{Zi Miao}
	
	\author[2]{Liujun Chen}
	
	\author[3]{Linbo Wang}
	
	\author*[4]{Deyuan Li}
	\affil[1]{School of Management, Fudan University, Shanghai, China; E-mail: 24110690006@m.fudan.edu.cn}
	
	\affil[2]{Faculty of Business for Science and Technology, School of Management, University of Science and Technology of China, Hefei, China; E-mail: ljchen22@ustc.edu.cn}
	
	\affil[3]{Department of Statistical Sciences, University of Toronto, Toronto, Canada; E-mail: linbo.wang@utoronto.ca}
	
	\affil[4]{School of Management, Fudan University, Shanghai, China; E-mail: deyuanli@fudan.edu.cn}
	
	\title{\huge Supplementary Material for ``Estimation and Inference for Extremal Quantile Treatment Effects under General Tail Conditions''}
	
	\runningtitle{Supplementary Material}
\runningauthor{Zi Miao et al.}

	\begin{abstract}
		{		The supplementary material presents the estimation of propensity score, additional assumptions, detailed proofs of the theorems and additional figures from the main paper.}
	\end{abstract}
	
	\journalname{}

	\startpage{1}

	\journalyear{} %

	\maketitle
	
	\section{Estimation of \texorpdfstring{$\Pi(\boldsymbol{x})$}{Pi(x)}}\label{section S1}
For the estimation of the propensity score $\Pi(\boldsymbol{x})=\Pr(D=1|\boldsymbol{X}=\boldsymbol{x})$, we apply the following approach \citep{2003ATE,Deuber}. Specifically, we set $$\widehat{\pi}_{n}:=\arg\max_{\pi\in \mathbb{R}^{h_{n}}}\sum_{i=1}^{n}(D_{i}\log L(H_{h_{n}}(\boldsymbol{X}_{i})^{T}\pi)+(1-D_{i})\log(1- L(H_{h_{n}}(\boldsymbol{X}_{i})^{T}\pi))),$$ where $L(u)=1/(1+e^{-u})$. 
Then we construct the following estimator: $$\widehat{\Pi}(\boldsymbol{x}):=\frac{1}{1+\exp\{-H_{h_{n}}(\boldsymbol{x})^{T}\widehat{\pi}_{n}\}},$$ where $H_{h_{n}}=(H_{h_{n},j})_{j=1,2,\dots,h_{n}}:\mathbb{R}^{r}\to \mathbb{R}^{h_{n}}$ is a vector of sieve basis functions. For $H_{h_{n}}$, the linear span of these basis functions contains all polynomials up to order $m$ when $h_{n}>(m+1)^{r}$. Let $\zeta(h_{n})=\sup_{\boldsymbol{x}\in \mathcal{X}}\|H_{h_{n}}(\boldsymbol{x})\|$. We have that $\zeta(h_{n})=O(h_{n})$ if $H_{h_{n}}$ consists of orthonormal polynomials, (e.g. \citet{1994Newey} and \citet{Deuber}). %

For the estimation of $\Pi(\boldsymbol{x})$ in simulations, we set $h_{n}=\lfloor5\times n^{1/11}\rfloor$ in Models (1)-(6), which can ensure Assumption (d1) in Section \ref{section S2} and moderate degrees of complexity, where $\lfloor u \rfloor$ denotes the largest integer smaller than or equal to $u$.
\section{Assumption (\ref{MAIN-assum:C4})}\label{section S2}

Assumption (\ref{MAIN-assum:C4}) consists of two parts. 

\textbf{Assumption (d1)}. As $n\to\infty$, $k=O(n^{1/2})$, and the following uniform convergence in probability holds: $$\sup_{\boldsymbol{x}\in \mathcal{X}}|\widehat{\Pi}(\boldsymbol{x})-\Pi(\boldsymbol{x})|=o_{p}(n^{-1/4}).$$

\textbf{Assumption (d2)}. For $j=0,1$, $i=1,2,\dots,n$, define 
\begin{equation*}
	\begin{aligned}
		Z_{i}(j)&=\frac{1}{1-F_{j}(Y_{i}(j))},\\
		S_{i,j,n}&=\frac{\suit{{\frac{k}{n}Z_{i}(j)}}^{\gamma_{j-}}-1}{\gamma_{j-}}\mathcal{I}\suit{Z_{i}(j)>\frac{n}{k}}.\\
	\end{aligned}
\end{equation*}  The following limits exist:
\begin{equation*}
	\begin{aligned}
		\centering
		\widetilde{G}_{j}&:=\lim\limits_{n\to\infty}\frac{n}{k}\mathbb{E}\suit{\frac{\Pr(Y(j)>U_{j}(n/k)|\boldsymbol{X})}{\Pr(D=j|\boldsymbol{X})}},\\
		\widetilde{H}_{j}&:=\lim\limits_{n\to\infty}\frac{n}{k}\mathbb{E}\suit{\frac{\mathbb{E}[S_{i,j,n}|\boldsymbol{X}]}{\Pr(D=j|\boldsymbol{X})}},\\
		\widetilde{I}_{j}&:=\lim\limits_{n\to\infty}\frac{n}{k}\mathbb{E}\suit{\frac{\mathbb{E}[(S_{i,j,n})^2|\boldsymbol{X}]}{\Pr(D=j|\boldsymbol{X})}},\\
		\widetilde{J}_{j}&:=\lim\limits_{n\to\infty}\frac{n}{k}\mathbb{E}\suit{\frac{\mathbb{E}[(S_{i,j,n})^{3}|\boldsymbol{X}]}{\Pr(D=j|\boldsymbol{X})}},\\
		\widetilde{K}_{j}&:=\lim\limits_{n\to\infty}\frac{n}{k}\mathbb{E}\suit{\frac{\mathbb{E}[(S_{i,j,n})^{4}|\boldsymbol{X}]}{\Pr(D=j|\boldsymbol{X})}}.\\
	\end{aligned}
\end{equation*}

\begin{remark}\label{remark:1}
	By Assumptions (\ref{MAIN-assum:C1}) and Lemma G.3 in \citet{Deuber}, Assumption (d1) holds by the following sufficient conditions:
	\begin{itemize}
		\item[(1)] 				
		$\boldsymbol{X}$ is continuous and there exists $c'>0$ such that $c'\leq f_{\boldsymbol{X}}(\boldsymbol{x})\leq 1/c'$ holds uniformly on $\boldsymbol{x}\in\mathcal{X}$. 
		\item[(2)] $\Pi(\boldsymbol{x})$ is $s$-order continuously differentiable with $s\geq 4r$ and all derivatives are bounded. Furthermore, $0\leq h_{n}=O(n^{h})$, $\frac{\zeta(h_{n})^2h_{n}}{\sqrt{n}}\to 0$, and $\zeta(h_{n})h_{n}^{-s/2r}=o(n^{-1/4})$.
	\end{itemize}
	
	Assumption (d2) represents the moment conditions for the asymptotic distributions of $\widehat{\gamma}_{j}$, which are regular but weak. Assumption (d2) plays a significant role in the representation of the asymptotic variances.
	
\end{remark}
\section{Second-order conditions}\label{section S3}
In this section, we review some key concepts and illustrations about second-order conditions in extreme value theory. Define
\begin{equation*}	
	\Psi_{\gamma,\rho}(x)=\left\{
	\begin{aligned}
		\frac{x^{\gamma+\rho}-1}{\gamma+\rho},\quad & \gamma+\rho\neq0,\,\rho<0,\\	
		\log x,\quad &  \gamma+\rho=0,\,\rho<0,\\				
		\frac{1}{\gamma}x^{\gamma}\log x,\quad & \rho=0\neq \gamma,\\
		\frac{1}{2}(\log x)^2,\quad & \rho=0=\gamma,\\
	\end{aligned}
	\right.
\end{equation*} 
and $q_{j}(t)=a_{j}(t)/U_{j}(t)$ for $j=0,1$.

By Lemma 3.5.1 in \citet{2006evt}, if \eqref{MAIN-eq:firstorder} holds, we have that for $j=0,1$ and $x>0$, \begin{equation*}\label{eq:logfirstorder}
	\lim\limits_{t\to\infty}\frac{\log U_{j}(tx)-\log U_{j}(t)}{q_{j}(t)}=\left\{
	\begin{aligned}
		&\frac{x^{\gamma_{j-}}-1}{\gamma_{j-}},\quad &\text{if}\ \gamma_{j-}\neq0,\\	
		&\log(x),\quad &\text{if}\  \gamma_{j-}=0,\\				
	\end{aligned}
	\right.
\end{equation*}where $\gamma_{j-}=\min\{0,\gamma_{j}\},q_{j}(t)=a_{j}(t)/U_{j}(t)$.

For $j=0,1$, define \begin{equation*}	%
	B_{j}(t)=\left\{
	\begin{aligned}
		A_{j}(t),\quad & \gamma_{j}<\rho_{j}\leq0,\\	
		\gamma_{j+}-\frac{a_{j}(t)}{U_{j}(t)},\quad &  \rho_{j}<\gamma_{j}\leq0\,\,\text{or}\,\,(0<\gamma_{j}<-\rho_{j},l\neq0)\,\,\text{or}\,\,\gamma_{j}=-\rho_{j},\\				
		\frac{\rho_{j}}{\gamma_{j}+\rho_{j}}A_{j}(t),\quad & (0<\gamma_{j}<-\rho_{j},l=0)\,\,\text{or}\,\,\gamma_{j}>-\rho_{j}>0,\\
	\end{aligned}
	\right.
\end{equation*}
and
\begin{equation*}	%
	\rho'_{j}=\left\{
	\begin{aligned}
		\rho_{j},\quad & \gamma_{j}<\rho_{j}\leq0,\\	
		\gamma_{j},\quad & \rho_{j}<\gamma_{j}\leq0, \\	
		-\gamma_{j},\quad & (0<\gamma_{j}<-\rho_{j},l\neq0),\\
		\rho_{j},\quad & (0<\gamma_{j}<-\rho_{j},l=0)\,\,\text{or}\,\,\gamma_{j}\geq-\rho_{j}>0,\\
	\end{aligned}
	\right.
\end{equation*}
and $\gamma_{j+}=\max\{\gamma_{j},0\}$, $l=\lim\limits_{t\to\infty}(U_{j}(t)-a_{j}(t)/\gamma_{j})$. For $\gamma_{j}>0,\rho_{j}=0$, we obtain that $$\lim\limits_{t\to\infty}\frac{\frac{\log U_{j}(tx)-\log U_{j}(t)}{a_{j}(t)/U_{j}(t)}-\frac{x^{\gamma_{j-}}-1}{\gamma_{j-}}}{B_{j}(t)}=0$$ for any $B_{j}$ satisfying $A_{j}(t)=O(B_{j}(t))$ or equivalently $a_{j}(t)/U_{j}(t)-\gamma_{j}=O(B_{j}(t))$.

By Assumption (\ref{MAIN-assum:C2}), Corollary 2.3.5 and Theorem 2.3.6 in \citet{2006evt}, for $j=0,1$, there exist suitable regularly varying functions $A_{0j}$ and $B_{0j}$ satisfying $$A_{0j}(t)\asymp A_{j}(t),\quad B_{0j}(t)\asymp B_{j}(t),$$ and suitable function $q_{0j}$ satisfying \begin{equation}\label{eq:q and a}q_{0j}(t)\sim q_{j}(t),\quad q_{0j}(t)/q_{j}(t)-1=O(B_{0j}(t)),\end{equation} and suitable function $a_{0j}$ satisfying \begin{equation}\label{eq:a0 and a}a_{0j}(t)/a_{j}(t)-1=O(A_{0j}(t)),\end{equation} such that, for $x>0$, as $t\to\infty$, $$\frac{\frac{U_{j}(tx)- U_{j}(t)}{a_{0j}(t)}-\frac{x^{\gamma_{j}}-1}{\gamma_{j}}}{A_{0j}(t)}\to \Psi_{\gamma_{j},\rho_{j}}(x),\quad \frac{\frac{\log U_{j}(tx)-\log U_{j}(t)}{q_{0j}(t)}-\frac{x^{\gamma_{j-}}-1}{\gamma_{j-}}}{B_{0j}(t)}\to\Psi_{\gamma_{j-},\rho'_{j}}(x).$$ 
Moreover, by Theorem 2.3.6 in \citet{2006evt}, we can select functions $B_{0j},A_{0j}$ and $q_{0j}$ as introduced above, such that for each $\epsilon>0,\delta>0$, there exists $t_{0}=t_{0}(\epsilon,\delta)$, such that for all $t,tx>t_{0}$,
\begin{equation}\label{secondorderinequality}
	\Biggl|\frac{\frac{\log U_{j}(tx)-\log U_{j}(t)}{q_{0j}(t)}-\frac{x^{\gamma_{j-}}-1}{\gamma_{j-}}}{B_{0j}(t)}-\Psi_{\gamma_{j-},\rho'_{j}}(x)\Biggr|\leq\epsilon x^{\gamma_{j-}+\rho_{j}'}\max(x^{\delta},x^{-\delta}).
\end{equation} 

It follows that $\sqrt{k}B_{0j}(n/k)\to 0$ by the assumption $\sqrt{k}B_{j}(n/k)\to 0$ as $n\to\infty$. By Lemma B.3.16 in \citet{2006evt}, we can obtain that $\sqrt{k}A_{0j}(n/k)\to 0$ and $\sqrt{k}A_{j}(n/k)\to 0$ as $n\to\infty$. Further, we obtain that for sufficiently large $t$, $a_{0j}$ and $q_{0j}$ are positive and not changing signs.%

	\section{Proofs of all theorems}\label{section S4}
	
	Under Assumption (\ref{MAIN-assum:C1}), we obtain the following lemma by law of iterated expectations, which is a classical result in causal inference and is also exactly Lemma G.2 in  \citet{Deuber}. This lemma illustrates that QTE is identifiable.
	\begin{lemma}\label{lemma:identifiable}
		Let $g$ be a measurable function such that $\mathbb{E}[|g(Y(1))|]<\infty$, and $\mathbb{E}[|g(Y(0))|]<\infty$. We have that $$\mathbb{E}[g(Y)\frac{D}{\Pi(\boldsymbol{X})}]=\mathbb{E}[g(Y(1))],\quad \mathbb{E}[g(Y)\frac{1-D}{1-\Pi(\boldsymbol{X})}]=\mathbb{E}[g(Y(0))].$$
		
	\end{lemma}
	
	\subsection{Asymptotic properties of \texorpdfstring{$(M_{n1}^{(1)},M_{n1}^{(2)},M_{n0}^{(1)},M_{n0}^{(2)})$}{the four causal tail moments}}\label{subsection S4.1}
	
	Define $\lambda_{nj}=\frac{n}{\sqrt{k}}f_{j}(U_{j}(n/k))$ for $j=0,1$. 	By Assumption (\ref{MAIN-assum:C3}) and Corollary 1.1.10 in \citet{2006evt}, we obtain that $$a_{0j}(n/k)\sim nU'_{j}(n/k)/k=\frac{k}{nf_{j}(U_{j}(n/k))}.$$ Then $$\frac{\lambda_{nj}U_{j}(n/k)q_{0j}(n/k)}{\sqrt{k}}\to 1.$$ 
	
	The following lemma shows the asymptotic normality of $\widehat{Q}_{Y(j)}$, which can be obtained by Theorem 3.1 in \citet{Zhang2018}. 
	
	\begin{lemma}\label{lemma:zhang}
		Under Assumptions (\ref{MAIN-assum:C1})-(\ref{MAIN-assum:C3}) and (d1), we have that,  $$\lambda_{n1}(\widehat{Q}_{Y(1)}(1-k/n)-Q_{Y(1)}(1-k/n))=\frac{1}{\sqrt{k}}\sum_{i=1}^{n}\frac{D_{i}}{\Pi(\boldsymbol{X}_{i})}T_{i,1,n}+o_{p}(1),$$
		$$\lambda_{n0}(\widehat{Q}_{Y(0)}(1-k/n)-Q_{Y(0)}(1-k/n))=\frac{1}{\sqrt{k}}\sum_{i=1}^{n}\frac{1-D_{i}}{1-\Pi(\boldsymbol{X}_{i})}T_{i,0,n}+o_{p}(1),$$
		\begin{equation}\label{eq:asym}
			\begin{aligned}
				\frac{\sqrt{k}}{q_{01}(n/k)}\suit{\frac{\widehat{Q}_{Y(1)}(1-k/n)}{U_{1}(n/k)}-1}&=\frac{1}{\sqrt{k}}\sum_{i=1}^{n}\frac{D_{i}}{\Pi(\boldsymbol{X}_{i})}T_{i,1,n}+o_{p}(1),\\
				\frac{\sqrt{k}}{q_{00}(n/k)}\suit{\frac{\widehat{Q}_{Y(0)}(1-k/n)}{U_{0}(n/k)}-1}&=\frac{1}{\sqrt{k}}\sum_{i=1}^{n}\frac{1-D_{i}}{1-\Pi(\boldsymbol{X}_{i})}T_{i,0,n}+o_{p}(1),
			\end{aligned}
		\end{equation}
		where $T_{i,j,n}=\mathcal{I}\suit{Y_{i}(j)>U_{j}(n/k)}-\frac{k}{n}$. 
	\end{lemma}
	
	\begin{remark}
		Following the proof of Theorem 3.1 in \citet{Zhang2018}, we can obtain that  $$\sqrt{k}\sup_{k'\in[\kappa_{1}k,\kappa_{2}k]}|J_{n,2}(k'/k)|=o_{p}(1)$$ under the condition $k=O(n^{1/2})$, where $\kappa_{1},\kappa_{2}$ are some fixed and known constants. This condition simplifies the asymptotic analysis, which aids in the potential variance estimation. In addition, the condition $k=O(n^{1/2})$ removes the need for Assumption 3 (3) and the last three limit conditions in Assumption 3 (4) of \citet{Zhang2018}.
	\end{remark}

	The following lemma shows the asymptotic properties of $M_{nj}^{(r)}$ $(j=0,1,r=1,2)$.

	\begin{lemma}\label{lemma:asym_M}
		Under Assumptions (\ref{MAIN-assum:C1})-(\ref{MAIN-assum:C3}) and (d1), we have that, for $j=0,1$,
		\begin{equation*}
			\begin{aligned}
				\sqrt{k}\suit{\frac{M_{nj}^{(1)}}{q_{0j}(n/k)}-\frac{1}{1-\gamma_{j-}}}&=\frac{1}{\sqrt{n}}\sum_{i=1}^{n}(\widetilde{\psi}_{i,j,n}^{(1)}-\widetilde{\phi}_{i,j,n})+o_{p}(1),\\
				\sqrt{k}\suit{\frac{M_{nj}^{(2)}}{q_{0j}^2(n/k)}-\frac{2}{(1-\gamma_{j-})(1-2\gamma_{j-})}}&=\frac{1}{\sqrt{n}}\sum_{i=1}^{n}(\widetilde{\psi}_{i,j,n}^{(2)}-\frac{2}{1-\gamma_{j-}}\widetilde{\phi}_{i,j,n})+o_{p}(1),\\
			\end{aligned}
		\end{equation*}
		where \begin{equation*}
			\begin{aligned}
				&\widetilde{\phi}_{i,1,n}=\sqrt{\frac{n}{k}}\frac{D_{i}}{\Pi(\boldsymbol{X}_{i})}T_{i,1,n},\\		&\widetilde{\phi}_{i,0,n}=\sqrt{\frac{n}{k}}\frac{1-D_{i}}{1-\Pi(\boldsymbol{X}_{i})}T_{i,0,n},\\
				&\widetilde{\psi}^{(1)}_{i,1,n}=\sqrt{\frac{n}{k}}\suit{\frac{D_{i}}{\Pi(\boldsymbol{X}_{i})}S_{i,1,n}-\frac{k}{n(1-\gamma_{1-})}},\\		&\widetilde{\psi}^{(1)}_{i,0,n}=\sqrt{\frac{n}{k}}\suit{\frac{1-D_{i}}{1-\Pi(\boldsymbol{X}_{i})}S_{i,0,n}-\frac{k}{n(1-\gamma_{0-})}},\\
				&\widetilde{\psi}^{(2)}_{i,1,n}=\sqrt{\frac{n}{k}}\suit{\frac{D_{i}}{\Pi(\boldsymbol{X}_{i})}(S_{i,1,n})^2-\frac{2k}{n(1-\gamma_{1-})(1-2\gamma_{1-})}},\\	&\widetilde{\psi}^{(2)}_{i,0,n}=\sqrt{\frac{n}{k}}\suit{\frac{1-D_{i}}{1-\Pi(\boldsymbol{X}_{i})}(S_{i,0,n})^{2}-\frac{2k}{n(1-\gamma_{0-})(1-2\gamma_{0-})}},\\
			\end{aligned}
		\end{equation*}
		and $S_{i,j,n}$ is defined in Section \ref{section S2}.
	\end{lemma}
	\bigskip
	\begin{proof}[\normalfont\textbf{Proof of Lemma \ref{lemma:asym_M}}]

		We only show the proofs for the case $j=1$, as the proofs for the case $j=0$ is similar and thus omitted.
		
		In the following, we derive the asymptotic expansions of $M_{n1}^{(1)}$ and $M_{n1}^{(2)}$.
		
		\bigskip\noindent\textbf{Asymptotic expansion of $M_{n1}^{(1)}$}. Write\begin{equation*}
			\begin{aligned}
				\frac{\sqrt{k}M_{n1}^{(1)}}{q_{01}(n/k)}&=\frac{\sqrt{k}}{kq_{01}(n/k)}\sum_{i=1}^{n}(\log(Y_{i})-\log(Q_{Y(1)}(1-k/n)))\frac{D_{i}}{\Pi(\boldsymbol{X}_{i})}\mathcal{I}\suit{Y_{i}>Q_{Y(1)}(1-k/n)}\\
				&\quad+\frac{\sqrt{k}(\log(Q_{Y(1)}(1-k/n))-\log(\widehat{Q}_{Y(1)}(1-k/n)))}{q_{01}(n/k)}\\
				&\quad\times\frac{1}{k}\sum_{i=1}^{n}\frac{D_{i}}{\Pi(\boldsymbol{X}_{i})}\mathcal{I}\suit{Y_{i}>Q_{Y(1)}(1-k/n)}\\
				&\quad+\frac{\sqrt{k}}{kq_{01}(n/k)}\sum_{i=1}^{n}(\log(Y_{i})-\log(\widehat{Q}_{Y(1)}(1-k/n)))\\
				&\quad\quad\times\frac{D_{i}}{\widehat{\Pi}(\boldsymbol{X}_{i})}\suit{\mathcal{I}\suit{Y_{i}>\widehat{Q}_{Y(1)}(1-k/n)}-\mathcal{I}\suit{Y_{i}>Q_{Y(1)}(1-k/n)}}\\
				&\quad+\frac{\sqrt{k}}{kq_{01}(n/k)}\sum_{i=1}^{n}(\log(Y_{i})-\log(\widehat{Q}_{Y(1)}(1-k/n)))\\
				&\quad\quad\times\frac{D_{i}}{\Pi(\boldsymbol{X}_{i})}\suit{\frac{\Pi(\boldsymbol{X}_{i})}{\widehat{\Pi}(\boldsymbol{X}_{i})}-1}\mathcal{I}\suit{Y_{i}>Q_{Y(1)}(1-k/n)}\\
				&=:\frac{\sqrt{k}}{q_{01}(n/k)}(G_{n1}^{(1)}+G_{n2}^{(1)}+G_{n3}^{(1)}+G_{n4}^{(1)}).
			\end{aligned}
		\end{equation*}

		For $G_{n1}^{(1)}$, by \eqref{secondorderinequality}, it follows that for sufficiently small $\epsilon>0$, we have that for sufficiently large $n$,
		\begin{equation*}
			\begin{aligned}
				\frac{\sqrt{k}G_{n1}^{(1)}}{q_{01}(n/k)}&=\frac{1}{\sqrt{k}}\sum_{i=1}^{n}\frac{\log U_{1}(Z_{i}(1))-\log U_{1}(n/k)}{q_{01}(n/k)}\frac{D_{i}}{\Pi(\boldsymbol{X}_{i})}\mathcal{I}\suit{Z_{i}(1)>\frac{n}{k}}\\
				&\leq \frac{1}{\sqrt{k}}\sum_{i=1}^{n}\frac{\suit{{\frac{k}{n}Z_{i}(1)}}^{\gamma_{1-}}-1}{\gamma_{1-}}\frac{D_{i}}{\Pi(\boldsymbol{X}_{i})}\mathcal{I}\suit{Z_{i}(1)>\frac{n}{k}}\\
				&\quad+\sqrt{k}B_{01}\suit{\frac{n}{k}}\frac{1}{k}\sum_{i=1}^{n}\Psi_{\gamma_{1-},\rho'_{1}}\suit{\frac{k}{n}Z_{i}(1)}\frac{D_{i}}{\Pi(\boldsymbol{X}_{i})}\mathcal{I}\suit{Z_{i}(1)>n/k}\\
				&\quad+\epsilon\sqrt{k}\Biggl|B_{01}\suit{\frac{n}{k}}\Biggr|\frac{1}{k}\sum_{i=1}^{n}\frac{D_{i}}{\Pi(\boldsymbol{X}_{i})}\suit{\frac{k}{n}Z_{i}(1)}^{\gamma_{1-}+\rho'_{1}+\epsilon}\mathcal{I}\suit{Z_{i}(1)>n/k},
			\end{aligned}
		\end{equation*}
		and
		\begin{equation*}
			\begin{aligned}
				\frac{\sqrt{k}G_{n1}^{(1)}}{q_{01}(n/k)}&=\frac{1}{\sqrt{k}}\sum_{i=1}^{n}\frac{\log U_{1}(Z_{i}(1))-\log U_{1}(n/k)}{q_{01}(n/k)}\frac{D_{i}}{\Pi(\boldsymbol{X}_{i})}\mathcal{I}\suit{Z_{i}(1)>\frac{n}{k}}\\
				&\geq \frac{1}{\sqrt{k}}\sum_{i=1}^{n}\frac{\suit{{\frac{k}{n}Z_{i}(1)}}^{\gamma_{1-}}-1}{\gamma_{1-}}\frac{D_{i}}{\Pi(\boldsymbol{X}_{i})}\mathcal{I}\suit{Z_{i}(1)>\frac{n}{k}}\\
				&\quad+\sqrt{k}B_{01}\suit{\frac{n}{k}}\frac{1}{k}\sum_{i=1}^{n}\Psi_{\gamma_{1-},\rho'_{1}}\suit{\frac{k}{n}Z_{i}(1)}\frac{D_{i}}{\Pi(\boldsymbol{X}_{i})}\mathcal{I}\suit{Z_{i}(1)>n/k}\\
				&\quad-\epsilon\sqrt{k}\Biggl|B_{01}\suit{\frac{n}{k}}\Biggr|\frac{1}{k}\sum_{i=1}^{n}\frac{D_{i}}{\Pi(\boldsymbol{X}_{i})}\suit{\frac{k}{n}Z_{i}(1)}^{\gamma_{1-}+\rho'_{1}+\epsilon}\mathcal{I}\suit{Z_{i}(1)>n/k}.
			\end{aligned}
		\end{equation*}
		
		We intend to prove that
		\begin{equation}\label{eq:LLN1}
			\frac{1}{k}\sum_{i=1}^{n}\frac{D_{i}}{\Pi(\boldsymbol{X}_{i})}\mathcal{I}\suit{Z_{i}(1)>n/k}\stackrel{P}\rightarrow 1,
		\end{equation}
		\begin{equation}\label{eq:LLN2}
			\frac{1}{k}\sum_{i=1}^{n}\frac{D_{i}}{\Pi(\boldsymbol{X}_{i})}\suit{\frac{k}{n}Z_{i}(1)}^{\gamma_{1-}+\rho'_{1}+\epsilon}\mathcal{I}\suit{Z_{i}(1)>n/k}\stackrel{P}\rightarrow \frac{1}{1-\gamma_{1-}-\rho'_{1}-\epsilon}.
		\end{equation}

		Note that
		\begin{equation*}
			\begin{aligned}
				&\mathbb{E}\Biggl[\frac{1}{k}\sum_{i=1}^{n}\frac{D_{i}}{\Pi(\boldsymbol{X}_{i})}\mathcal{I}\suit{Z_{i}(1)>n/k}\Biggr]=1,\\
				&\mathbb{E}\Biggl[\frac{1}{k}\sum_{i=1}^{n}\frac{D_{i}}{\Pi(\boldsymbol{X}_{i})}\suit{\frac{k}{n}Z_{i}(1)}^{\gamma_{1-}+\rho'_{1}+\epsilon}\mathcal{I}\suit{Z_{i}(1)>n/k}\Biggr]=\frac{1}{1-\gamma_{1-}-\rho'_{1}-\epsilon},\\
			\end{aligned}
		\end{equation*}
		and
		\begin{equation*}
			\begin{aligned}
				&\mathrm{Var}\Biggl[\frac{1}{k}\sum_{i=1}^{n}\frac{D_{i}}{\Pi(\boldsymbol{X}_{i})}\mathcal{I}\suit{Z_{i}(1)>n/k}\Biggr]\leq\frac{n}{k^2}\suit{\frac{k}{cn}-\suit{\frac{k}{n}}^2}\to 0,\\
				&\mathrm{Var}\Biggl[\frac{1}{k}\sum_{i=1}^{n}\frac{D_{i}}{\Pi(\boldsymbol{X}_{i})}\suit{\frac{k}{n}Z_{i}(1)}^{\gamma_{1-}+\rho'_{1}+\epsilon}\mathcal{I}\suit{Z_{i}(1)>n/k}\Biggr]\\
				&\leq\frac{n}{k^2}\suit{\frac{k}{cn(1-2\gamma_{1-}-2\rho'_{1}-2\epsilon)}-\suit{\frac{k}{n(1-\gamma_{1-}-\rho'_{1}-\epsilon)}}^2}\to 0.\\
			\end{aligned}
		\end{equation*}
		Hence, \eqref{eq:LLN1} and \eqref{eq:LLN2} hold. 
		
		Similarly, we can obtain that
		\begin{equation}\label{eq:LLN2.2}
			\frac{1}{k}\sum_{i=1}^{n}\Psi_{\gamma_{1-},\rho'_{1}}\suit{\frac{k}{n}Z_{i}(1)}\frac{D_{i}}{\Pi(\boldsymbol{X}_{i})}\mathcal{I}\suit{Z_{i}(1)>n/k}\stackrel{P}\rightarrow \frac{1}{1-\gamma_{1-}-\rho'_{1}},
		\end{equation} 
		or $\gamma_{1-}^{-1}(1-\gamma_{1-})^{-2}$ for $\gamma_{1-}<0,\rho'_{1}=0$.  
		
		By \eqref{eq:LLN1}, \eqref{eq:LLN2}, \eqref{eq:LLN2.2} and the assumption that $\sqrt{k}B_{01}(n/k)\to 0$, and choosing sufficiently small $\epsilon>0$, we have that
		\begin{equation}\label{eq:Gn11}
			\frac{\sqrt{k}G_{n1}^{(1)}}{q_{01}(n/k)}= \frac{1}{\sqrt{k}}\sum_{i=1}^{n}\frac{D_{i}}{\Pi(\boldsymbol{X}_{i})}S_{i,1,n}+o_{p}(1).
		\end{equation}

		For $G_{n2}^{(1)}$, by \eqref{eq:asym} and \eqref{eq:LLN1}, we have that
		\begin{equation}\label{eq:Gn21}
			\frac{\sqrt{k}G_{n2}^{(1)}}{q_{01}(n/k)}=-\frac{1}{\sqrt{k}}\sum_{i=1}^{n}\frac{D_{i}}{\Pi(\boldsymbol{X}_{i})}T_{i,1,n}+o_{p}(1).
		\end{equation} 
		
		For $G_{n3}^{(1)}$, note that
		\begin{equation*}
			\begin{aligned}
				0&\leq (\log(Y_{i})-\log(\widehat{Q}_{Y(1)}(1-k/n)))\\
				&\quad\times\frac{D_{i}}{
					\widehat{\Pi}(\boldsymbol{X}_{i})}\suit{\mathcal{I}\suit{Y_{i}>\widehat{Q}_{Y(1)}(1-k/n)}-\mathcal{I}\suit{Y_{i}>Q_{Y(1)}(1-k/n)}}\\
				&\leq (\log(Q_{Y(1)}(1-k/n))-\log(\widehat{Q}_{Y(1)}(1-k/n)))\\
				&\quad\times\frac{D_{i}}{\widehat{\Pi}(\boldsymbol{X}_{i})}\suit{\mathcal{I}\suit{Y_{i}>\widehat{Q}_{Y(1)}(1-k/n)}-\mathcal{I}\suit{Y_{i}>Q_{Y(1)}(1-k/n)}}
			\end{aligned}
		\end{equation*} and $$\frac{1}{k}\sum_{i=1}^{n}\frac{D_{i}}{\widehat{\Pi}(\boldsymbol{X}_{i})}\suit{\mathcal{I}\suit{Y_{i}>\widehat{Q}_{Y(1)}(1-k/n)}-\mathcal{I}\suit{Y_{i}>Q_{Y(1)}(1-k/n)}}=o_{p}(1)$$ by Lemma G.4 in \citet{Deuber}. 
		
		It follows immediately that  $\suit{\mathcal{I}\suit{Y_{i}>\widehat{Q}_{Y(1)}(1-k/n)}-\mathcal{I}\suit{Y_{i}>Q_{Y(1)}(1-k/n)}}$ have the same signs for all $i=1,\dots,n$. Then \begin{equation*}
			\begin{aligned}
				&\frac{1}{k}\sum_{i=1}^{n}\frac{D_{i}}{\widehat{\Pi}(\boldsymbol{X}_{i})}\Biggl|\suit{\mathcal{I}\suit{Y_{i}>\widehat{Q}_{Y(1)}(1-k/n)}-\mathcal{I}\suit{Y_{i}>Q_{Y(1)}(1-k/n)}}\Biggr|\\
				=&\frac{1}{k}\Biggl|\sum_{i=1}^{n}\frac{D_{i}}{\widehat{\Pi}(\boldsymbol{X}_{i})}\suit{\mathcal{I}\suit{Y_{i}>\widehat{Q}_{Y(1)}(1-k/n)}-\mathcal{I}\suit{Y_{i}>Q_{Y(1)}(1-k/n)}}\Biggr|=o_{p}(1).
			\end{aligned}
		\end{equation*}
		
		Hence, combining \eqref{eq:asym} and the preceding arguments, we have that \begin{equation*}
			\begin{aligned}
				\Biggl|\frac{\sqrt{k}G_{n3}^{(1)}}{q_{01}(n/k)}\Biggr|&\leq\Biggl|\frac{\sqrt{k}(\log(Q_{Y(1)}(1-k/n))-\log(\widehat{Q}_{Y(1)}(1-k/n)))}{q_{01}(n/k)}\Biggr|\\
				&\quad\times\frac{1}{k}\sum_{i=1}^{n}\frac{D_{i}}{\widehat{\Pi}(\boldsymbol{X}_{i})}\Biggl|\suit{\mathcal{I}\suit{Y_{i}>\widehat{Q}_{Y(1)}(1-k/n)}-\mathcal{I}\suit{Y_{i}>Q_{Y(1)}(1-k/n)}}\Biggr|\\
				&=o_{p}(1).
			\end{aligned}
		\end{equation*}
		
		For $G_{n4}^{(1)}$, by Remark \ref{remark:1} and \eqref{eq:Gn11}-\eqref{eq:Gn21}, we have that\begin{equation*}
			\begin{aligned}
				&\Biggl|\frac{\sqrt{k}G_{n4}^{(1)}}{q_{01}(n/k)}\Biggr|\\
				\leq& \sup_{\boldsymbol{x}\in\mathcal{X}}\Biggl|\frac{\Pi(\boldsymbol{x})}{\widehat{\Pi}(\boldsymbol{x})}-1\Biggr|\frac{\sqrt{k}}{k|q_{01}(n/k)|}\sum_{i=1}^{n}\Biggl\{\Bigg(\Biggl|\log(Y_{i})-\log(Q_{Y(1)}(1-k/n)\Biggr|\\
				&\quad+\Biggl|\log(Q_{Y(1)}(1-k/n))-\log(\widehat{Q}_{Y(1)}(1-k/n)))\Biggr|\Bigg)\times\frac{D_{i}}{\Pi(\boldsymbol{X}_{i})}\mathcal{I}\suit{Y_{i}>Q_{Y(1)}(1-k/n)}\Biggr\}\\
				=&\sup_{\boldsymbol{x}\in\mathcal{X}}\Biggl|\frac{\Pi(\boldsymbol{x})}{\widehat{\Pi}(\boldsymbol{x})}-1\Biggr|\left[\Biggl|\frac{\sqrt{k}G_{n1}^{(1)}}{q_{01}(n/k)}\Biggr|+\Biggl|\frac{\sqrt{k}G_{n2}^{(1)}}{q_{01}(n/k)}\Biggr|\right]=o_{p}(n^{-1/4})(O_{p}(\sqrt{k})+O_{p}(1))=o_{p}(1).
			\end{aligned}
		\end{equation*}
		
		Combining with the limits of $G_{n1}^{(1)},G_{n2}^{(1)},G_{n3}^{(1)},G_{n4}^{(1)}$, we obtain that $$\sqrt{k}\suit{\frac{M_{n1}^{(1)}}{q_{01}(n/k)}-\frac{1}{1-\gamma_{1-}}}=\frac{1}{\sqrt{k}}\sum_{i=1}^{n}\suit{\frac{D_{i}}{\Pi(\boldsymbol{X}_{i})}(S_{i,1,n}-T_{i,1,n})-\frac{k}{n}\frac{1}{1-\gamma_{1-}}}+o_{p}(1).$$
		
		\bigskip\noindent\textbf{Asymptotic expansion of $M_{n1}^{(2)}$}. Write 
		\begin{equation*}
			\begin{aligned}
				\frac{\sqrt{k}M_{n1}^{(2)}}{q^2_{01}(n/k)}&=\frac{\sqrt{k}}{kq^2_{01}(n/k)}\sum_{i=1}^{n}(\log(Y_{i})-\log(\widehat{Q}_{Y(1)}(1-k/n)))^2\\
				&\quad\quad\times\frac{D_{i}}{\widehat{\Pi}(\boldsymbol{X}_{i})}\suit{\mathcal{I}\suit{Y_{i}>\widehat{Q}_{Y(1)}(1-k/n)}-\mathcal{I}\suit{Y_{i}>Q_{Y(1)}(1-k/n)}}\\
				&\quad+\frac{\sqrt{k}}{kq^2_{01}(n/k)}\sum_{i=1}^{n}(\log(Y_{i})-\log(\widehat{Q}_{Y(1)}(1-k/n)))^2\frac{D_{i}}{\Pi(\boldsymbol{X}_{i})}\mathcal{I}\suit{Y_{i}>Q_{Y(1)}(1-k/n)}\\
				&\quad+\frac{\sqrt{k}}{kq^2_{01}(n/k)}\sum_{i=1}^{n}(\log(Y_{i})-\log(\widehat{Q}_{Y(1)}(1-k/n)))^2\\
				&\quad\quad\times\frac{D_{i}}{\Pi(\boldsymbol{X}_{i})}\suit{\frac{\Pi(\boldsymbol{X}_{i})}{\widehat{\Pi}(\boldsymbol{X}_{i})}-1}\mathcal{I}\suit{Y_{i}>Q_{Y(1)}(1-k/n)}\\
				&=:\frac{\sqrt{k}}{q^2_{01}(n/k)}(G_{n1}^{(2)}+G_{n2}^{(2)}+G_{n3}^{(2)}).
			\end{aligned}
		\end{equation*}
		
		We first consider $G_{n1}^{(2)}$. Note that \begin{equation*}
			\begin{aligned}
				0&\leq\Bigg|(\log(Y_{i})-\log(\widehat{Q}_{Y(1)}(1-k/n)))^2\\
				&\quad\times\frac{D_{i}}{\widehat{\Pi}(\boldsymbol{X}_{i})}\suit{\mathcal{I}\suit{Y_{i}>\widehat{Q}_{Y(1)}(1-k/n)}-\mathcal{I}\suit{Y_{i}>Q_{Y(1)}(1-k/n)}}\Bigg|\\
				&\leq (\log(Q_{Y(1)}(1-k/n))-\log(\widehat{Q}_{Y(1)}(1-k/n)))^2\\
				&\quad\times\frac{D_{i}}{\widehat{\Pi}(\boldsymbol{X}_{i})}\left|\suit{\mathcal{I}\suit{Y_{i}>\widehat{Q}_{Y(1)}(1-k/n)}-\mathcal{I}\suit{Y_{i}>Q_{Y(1)}(1-k/n)}}\right|,
			\end{aligned}
		\end{equation*}
		and that\begin{equation*}
			\begin{aligned}
				&\frac{1}{k}\left|\sum_{i=1}^{n}\frac{D_{i}}{\widehat{\Pi}(\boldsymbol{X}_{i})}\suit{\mathcal{I}\suit{Y_{i}>\widehat{Q}_{Y(1)}(1-k/n)}-\mathcal{I}\suit{Y_{i}>Q_{Y(1)}(1-k/n)}}\right|\\
				=&\frac{1}{k}\sum_{i=1}^{n}\frac{D_{i}}{\widehat{\Pi}(\boldsymbol{X}_{i})}\left|\suit{\mathcal{I}\suit{Y_{i}>\widehat{Q}_{Y(1)}(1-k/n)}-\mathcal{I}\suit{Y_{i}>Q_{Y(1)}(1-k/n)}}\right|.
			\end{aligned}
		\end{equation*}Then, by \eqref{eq:asym} and Lemma G.4 in \citet{Deuber}, we have that \begin{equation*}
			\begin{aligned}
				0&\leq\Biggl|\frac{\sqrt{k}G_{n1}^{(2)}}{q^2_{01}(n/k)}\Biggr|\\
				&\leq \frac{\sqrt{k}(\log(Q_{Y(1)}(1-k/n))-\log(\widehat{Q}_{Y(1)}(1-k/n)))^2}{q^2_{01}(n/k)}\\
				&\quad\times\frac{1}{k}\sum_{i=1}^{n}\frac{D_{i}}{\widehat{\Pi}(\boldsymbol{X}_{i})}\left|\suit{\mathcal{I}\suit{Y_{i}>\widehat{Q}_{Y(1)}(1-k/n)}-\mathcal{I}\suit{Y_{i}>Q_{Y(1)}(1-k/n)}}\right|\\
				&=O_{p}(1/\sqrt{k})o_{p}(1)=o_{p}(1).
			\end{aligned}
		\end{equation*}

		For $G_{n2}^{(2)}$, we have that 
		\begin{equation*}
			\begin{aligned}
				\frac{\sqrt{k}G_{n2}^{(2)}}{q^2_{01}(n/k)}&=\frac{\sqrt{k}}{kq^2_{01}(n/k)}\sum_{i=1}^{n}(\log(Y_{i})-\log(Q_{Y(1)}(1-k/n))+\log(Q_{Y(1)}(1-k/n))\\
				&\quad-\log(\widehat{Q}_{Y(1)}(1-k/n)))^2\times \frac{D_{i}}{\Pi(\boldsymbol{X}_{i})}\mathcal{I}\suit{Y_{i}>Q_{Y(1)}(1-k/n)}\\
				&=\frac{\sqrt{k}}{kq^2_{01}(n/k)}\sum_{i=1}^{n}(\log(Y_{i})-\log(Q_{Y(1)}(1-k/n)))^2\frac{D_{i}}{\Pi(\boldsymbol{X}_{i})}\mathcal{I}\suit{Y_{i}>Q_{Y(1)}(1-k/n)}\\
				&\quad+\frac{\sqrt{k}(\log(\widehat{Q}_{Y(1)}(1-k/n))-\log(Q_{Y(1)}(1-k/n)))^2}{q^2_{01}(n/k)}\\
				&\quad\times\frac{1}{k}\sum_{i=1}^{n}\frac{D_{i}}{\Pi(\boldsymbol{X}_{i})}\mathcal{I}\suit{Y_{i}>Q_{Y(1)}(1-k/n)}\\
				&\quad+\frac{2\sqrt{k}}{kq^2_{01}(n/k)}\sum_{i=1}^{n}(\log(Y_{i})-\log(Q_{Y(1)}(1-k/n)))\\
				&\quad\quad\times(\log(Q_{Y(1)}(1-k/n))-\log(\widehat{Q}_{Y(1)}(1-k/n)))\\
				&\quad\quad\quad\times\frac{D_{i}}{\Pi(\boldsymbol{X}_{i})}\mathcal{I}\suit{Y_{i}>Q_{Y(1)}(1-k/n)}\\
				&=:\frac{\sqrt{k}}{q^2_{01}(n/k)}(\widetilde{G}_{n2,1}+\widetilde{G}_{n2,2}+\widetilde{G}_{n2,3}).
			\end{aligned}
		\end{equation*}

		For $\widetilde{G}_{n2,1}$, by \eqref{secondorderinequality}, it follows that for sufficiently small $\epsilon>0$ and sufficiently large $n$, \begin{equation*}
			\begin{aligned}
				\frac{\sqrt{k}\widetilde{G}_{n2,1}}{q^2_{01}(n/k)}&=\frac{1}{\sqrt{k}}\sum_{i=1}^{n}\frac{(\log U_{1}(Z_{i}(1))-\log U_{1}(n/k))^2}{q^2_{01}(n/k)}\frac{D_{i}}{\Pi(\boldsymbol{X}_{i})}\mathcal{I}\suit{Z_{i}(1)>\frac{n}{k}}\\
				&\leq \frac{1}{\sqrt{k}}\sum_{i=1}^{n}\Biggl(\frac{\suit{{\frac{k}{n}Z_{i}(1)}}^{\gamma_{1-}}-1}{\gamma_{1-}}+\Biggl|B_{01}\suit{\frac{n}{k}}\Biggr|\Biggl|\Psi_{\gamma_{1-},\rho'_{1}}\suit{\frac{k}{n}Z_{i}(1)}\Biggr|\\
				&\quad+\epsilon\Biggl|B_{01}\suit{\frac{n}{k}}\Biggr|\suit{\frac{k}{n}Z_{i}(1)}^{\gamma_{1-}+\rho'_{1}+\epsilon}\Biggr)^2\times\frac{D_{i}}{\Pi(\boldsymbol{X}_{i})}\mathcal{I}\suit{Z_{i}(1)>n/k}.
			\end{aligned}
		\end{equation*}
		A lower bound can be obtained similarly by \eqref{secondorderinequality}.

		Analogous to the proof of \eqref{eq:LLN1} and \eqref{eq:LLN2}, by $$\mathbb{E}\Biggl[\frac{1}{k}\sum_{i=1}^{n}\suit{\frac{\suit{\frac{k}{n}Z_{i}(1)}^{\gamma_{1-}}-1}{\gamma_{1-}}}^2\frac{D_{i}}{\Pi(\boldsymbol{X}_{i})}\mathcal{I}(Z_{i}(1)>n/k)\Biggr]=\frac{2}{(1-\gamma_{1-})(1-2\gamma_{1-})},$$and
		\begin{equation*}
			\begin{aligned}
				&\mathrm{Var}\Biggl[\frac{1}{k}\sum_{i=1}^{n}\suit{\frac{\suit{\frac{k}{n}Z_{i}(1)}^{\gamma_{1-}}-1}{\gamma_{1-}}}^2\frac{D_{i}}{\Pi(\boldsymbol{X}_{i})}\mathcal{I}(Z_{i}(1)>n/k)\Biggr]\\
				\leq&\frac{24}{ck(1-\gamma_{1-})(1-2\gamma_{1-})(1-3\gamma_{1-})(1-4\gamma_{1-})}\rightarrow0,
			\end{aligned}
		\end{equation*}	we obtain that
		\begin{equation}\label{eq:LLN3}
			\frac{1}{k}\sum_{i=1}^{n}\suit{\frac{({\frac{k}{n}Z_{i}(1)})^{\gamma_{1-}}-1}{\gamma_{1-}}}^2\frac{D_{i}}{\Pi(\boldsymbol{X}_{i})}\mathcal{I}\suit{Z_{i}(1)>n/k}\stackrel{P}\rightarrow\frac{2}{(1-\gamma_{1-})(1-2\gamma_{1-})}.
		\end{equation}  Then, by the assumption that $\sqrt{k}B_{01}(n/k)\to 0$, \eqref{eq:LLN2}, \eqref{eq:LLN2.2} and choosing sufficiently small $\epsilon>0$, we have that $$\frac{\sqrt{k}\widetilde{G}_{n2,1}}{q^2_{01}(n/k)}=\frac{1}{\sqrt{k}}\sum_{i=1}^{n}\frac{D_{i}}{\Pi(\boldsymbol{X}_{i})}(S_{i,1,n})^{2}+o_{p}(1).$$
		
		\noindent For $\widetilde{G}_{n2,2}$, by \eqref{eq:asym} and \eqref{eq:LLN1}, we have that $$\frac{\sqrt{k}\widetilde{G}_{n2,2}}{q^2_{01}(n/k)}=O_{p}\suit{\frac{1}{\sqrt{k}}}O_{p}(1)=o_{p}(1).$$ 
		
		\noindent For $\widetilde{G}_{n2,3}$, by the expansion in $G_{n1}^{(1)}$,	\eqref{eq:LLN2}, \eqref{eq:LLN2.2} and that $B_{01}(n/k)\to 0$, we obtain that
		\begin{equation}\label{eq:LLN4}
			\frac{1}{kq_{01}(n/k)}\sum_{i=1}^{n}(\log(Y_{i})-\log(Q_{Y(1)}(1-k/n)))\frac{D_{i}}{\Pi(\boldsymbol{X}_{i})}\mathcal{I}\suit{Y_{i}>Q_{Y(1)}(1-k/n)}\stackrel{P}\rightarrow\frac{1}{1-\gamma_{1-}}.
		\end{equation}Hence, we have that \begin{equation*}
			\begin{aligned}
				\frac{\sqrt{k}\widetilde{G}_{n2,3}}{q^2_{01}(n/k)}&=\frac{2\sqrt{k}(\log(Q_{Y(1)}(1-k/n))-\log(\widehat{Q}_{Y(1)}(1-k/n)))}{q_{01}(n/k)}\\
				&\quad\times\frac{1}{kq_{01}(n/k)}\sum_{i=1}^{n}(\log(Y_{i})-\log(Q_{Y(1)}(1-k/n)))\\
				&\quad\quad\times\frac{D_{i}}{\Pi(\boldsymbol{X}_{i})}\mathcal{I}\suit{Y_{i}>Q_{Y(1)}(1-k/n)}\\
				&=-\frac{1}{\sqrt{k}}\frac{2}{1-\gamma_{1-}}\sum_{i=1}^{n}\frac{D_{i}}{\Pi(\boldsymbol{X}_{i})}T_{i,1,n}+o_{p}(1).
			\end{aligned}
		\end{equation*}
		The last equality holds by \eqref{eq:asym} and \eqref{eq:LLN4}.

		Finally, for $G_{n3}^{(2)}$, by Remark \ref{remark:1} and the limit of $G_{n2}^{(2)}$, we obtain that \begin{equation*}
			\begin{aligned}
				&\Biggl|\frac{\sqrt{k}G_{n3}^{(2)}}{q^2_{01}(n/k)}\Biggr|\\
				\leq& \sup_{\boldsymbol{x}\in\mathcal{X}}\Biggl|\frac{\Pi(\boldsymbol{x})}{\widehat{\Pi}(\boldsymbol{x})}-1\Biggr|\frac{\sqrt{k}}{kq^2_{01}(n/k)}\sum_{i=1}^{n}(\log(Y_{i})-\log(\widehat{Q}_{Y(1)}(1-k/n)))^2\\
				&\quad\times\frac{D_{i}}{\Pi(\boldsymbol{X}_{i})}\mathcal{I}\suit{Y_{i}>Q_{Y(1)}(1-k/n)}\\
				=&\sup_{\boldsymbol{x}\in\mathcal{X}}\Biggl|\frac{\Pi(\boldsymbol{x})}{\widehat{\Pi}(\boldsymbol{x})}-1\Biggr|\frac{\sqrt{k}G_{n2}^{(2)}}{q^2_{01}(n/k)}\\
				=&o_{p}(n^{-1/4})(O_{p}(\sqrt{k})+O_{p}(1))=o_{p}(1).
			\end{aligned}
		\end{equation*}

		Therefore, combining the limits of $G_{n1}^{(2)},G_{n2}^{(2)},G_{n3}^{(2)}$, we obtain that \begin{equation*}
			\begin{aligned}
				&\sqrt{k}\suit{\frac{M_{n1}^{(2)}}{q^2_{01}(n/k)}-\frac{2}{(1-\gamma_{1-})(1-2\gamma_{1-})}}\\
				=&\frac{1}{\sqrt{k}}\sum_{i=1}^{n}\Biggl[\frac{D_{i}}{\Pi(\boldsymbol{X}_{i})}\suit{(S_{i,1,n})^{2}-\frac{2}{1-\gamma_{1-}}T_{i,1,n}}-\frac{2k}{n(1-\gamma_{1-})(1-2\gamma_{1-})}\Biggr]+o_{p}(1).
			\end{aligned}
		\end{equation*}
		
		Thus, Lemma \ref{lemma:asym_M} holds. 
	\end{proof}
	
	\subsection{Proof of Theorem \ref{MAIN-theorem:1}}\label{subsection S4.2}
	\begin{proof}[\normalfont\textbf{Proof of Theorem \ref{MAIN-theorem:1}}]
		In the following, we first show the asymptotic normality of 	\begin{equation*}
			\begin{aligned}
				\sqrt{k}\Biggl(&\frac{M_{n1}^{(1)}}{q_{01}(n/k)}-\frac{1}{1-\gamma_{1-}},\,\frac{M_{n1}^{(2)}}{q^2_{01}(n/k)}-\frac{2}{(1-\gamma_{1-})(1-2\gamma_{1-})},\\
				&\frac{M_{n0}^{(1)}}{q_{00}(n/k)}-\frac{1}{1-\gamma_{0-}},\,\frac{M_{n0}^{(2)}}{q^2_{00}(n/k)}-\frac{2}{(1-\gamma_{0-})(1-2\gamma_{0-})}\Biggr),
			\end{aligned}
		\end{equation*}  
		and then derive the asymptotic properties of $(\sqrt{k}(\widehat{\gamma}_{1M}-\gamma_{1}),\sqrt{k}(\widehat{\gamma}_{0M}-\gamma_{0}))$.
		
		Let $\widetilde{V}_{i,n}=(\widetilde{\phi}_{i,1,n},\widetilde{\phi}_{i,0,n},\widetilde{\psi}^{(1)}_{i,1,n},\widetilde{\psi}^{(1)}_{i,0,n},\widetilde{\psi}^{(2)}_{i,1,n},\widetilde{\psi}^{(2)}_{i,0,n})$. By Assumption (\ref{MAIN-assum:C4}) and simple calculations, we can obtain that $$\mathbb{E}[\widetilde{V}_{i,n}]=\boldsymbol{0},$$ and $$ \lim\limits_{n\to\infty}\sum_{i=1}^{n}\mathrm{Cov}(\frac{\widetilde{V}_{i,n}}{\sqrt{n}})=\widetilde{\Sigma},$$ where $$\quad\widetilde{\Sigma}:=\begin{pmatrix}
			\widetilde{G}_{1}&0&\widetilde{H}_{1}&0&\widetilde{I}_{1}&0\\
			0&\widetilde{G}_{0}&0&\widetilde{H}_{0}&0&\widetilde{I}_{0}\\
			\widetilde{H}_{1}&0&\widetilde{I}_{1}&0&\widetilde{J}_{1}&0\\
			0&\widetilde{H}_{0}&0&\widetilde{I}_{0}&0&\widetilde{J}_{0}\\
			\widetilde{I}_{1}&0&\widetilde{J}_{1}&0&\widetilde{K}_{1}&0\\
			0&\widetilde{I}_{0}&0&\widetilde{J}_{0}&0&\widetilde{K}_{0}\\
		\end{pmatrix}.$$Similarly, we can obtain that
		\begin{equation*}
			\begin{aligned}
				\mathbb{E}[(S_{i,j,n})^{p}]&=O\suit{\frac{k}{n}},\\
				\mathbb{E}[(S_{i,j,n})^{p}|\boldsymbol{X}_{i}]&=O_{p}\suit{\frac{k}{n}},\\
				\mathbb{E}[T_{i,j,n}^{p}]&=O\suit{\frac{k}{n}},\\
				\mathbb{E}[T_{i,j,n}^{p}|\boldsymbol{X}_{i}]&=O_{p}\suit{\frac{k}{n}},
			\end{aligned}
		\end{equation*} 
		for any $p\geq 1,p\in\mathbb{N}$, and $$\lim\limits_{n\to\infty}\frac{1}{n}\mathbb{E}\|\widetilde{V}_{i,n}\|^4=0.$$ Then for any $\epsilon>0$, we have $$\sum_{i=1}^{n}\mathbb{E}\Biggl[\Biggl\|\frac{\widetilde{V}_{i,n}}{\sqrt{n}}\Biggr\|^2\mathcal{I}\suit{\|\widetilde{V}_{i,n}\|>\sqrt{n}\epsilon}\Biggr]\leq\frac{1}{n\epsilon^2}\mathbb{E}[\|\widetilde{V}_{i,n}\|^4]\to 0.$$
		
		Therefore, we apply Lemma \ref{lemma:asym_M} and multivariate central limit theorem (MCLT) to obtain that
		\begin{equation*}
			\begin{aligned}
				\sqrt{k}\Biggl(&\frac{M_{n1}^{(1)}}{q_{01}(n/k)}-\frac{1}{1-\gamma_{1-}},\,\frac{M_{n1}^{(2)}}{q^2_{01}(n/k)}-\frac{2}{(1-\gamma_{1-})(1-2\gamma_{1-})},\\
				&\frac{M_{n0}^{(1)}}{q_{00}(n/k)}-\frac{1}{1-\gamma_{0-}},\,\frac{M_{n0}^{(2)}}{q^2_{00}(n/k)}-\frac{2}{(1-\gamma_{0-})(1-2\gamma_{0-})}\Biggr)\stackrel{d}\rightarrow (P_{1},W_{1},P_{0},W_{0}).
			\end{aligned}
		\end{equation*}  
		Hence, $(P_{1},W_{1},P_{0},W_{0})\sim N(\boldsymbol{0},B\widetilde{\Sigma} B^{T})$, 
		where $$B=\begin{pmatrix}
			-1&0&1&0&0&0\\
			-\frac{2}{1-\gamma_{1-}}&0&0&0&1&0\\
			0&-1&0&1&0&0\\
			0&-\frac{2}{1-\gamma_{0-}}&0&0&0&1\\
		\end{pmatrix},$$

		By Theorem 3.5.4 in \citet{2006evt}, the following limits
		\begin{equation}\label{eq:q_limits}
			q^{0}_{\gamma_{1},\rho_{1}}:=\lim\limits_{t\to\infty}\frac{q_{01}(t)-\gamma_{1+}}{B_{1}(t)},\quad q^{0}_{\gamma_{0},\rho_{0}}:=\lim\limits_{t\to\infty}\frac{q_{00}(t)-\gamma_{0+}}{B_{0}(t)}
		\end{equation}  exist and are finite. Hence, 
		\begin{equation*}
			\begin{aligned}
				&(\sqrt{k}(M_{n1}^{(1)}-\gamma_{1+}),\sqrt{k}(M_{n0}^{(1)}-\gamma_{0+}))\\
				&=\Biggl(\frac{\sqrt{k}}{1-\gamma_{1-}}(q_{01}(n/k)-\gamma_{1+})+\sqrt{k}q_{01}(n/k)\suit{\frac{M_{n1}^{(1)}}{q_{01}(n/k)}-\frac{1}{1-\gamma_{1-}}},\\
				&\quad\quad\frac{\sqrt{k}}{1-\gamma_{0-}}(q_{00}(n/k)-\gamma_{0+})+\sqrt{k}q_{00}(n/k)\suit{\frac{M_{n0}^{(1)}}{q_{00}(n/k)}-\frac{1}{1-\gamma_{0-}}}\Biggr)\\
				&=\suit{\sqrt{k}q_{01}(n/k)\suit{\frac{M_{n1}^{(1)}}{q_{01}(n/k)}-\frac{1}{1-\gamma_{1-}}},\sqrt{k}q_{00}(n/k)\suit{\frac{M_{n0}^{(1)}}{q_{00}(n/k)}-\frac{1}{1-\gamma_{0-}}}}\\
				&\quad+(o_{p}(1),o_{p}(1)).
			\end{aligned}
		\end{equation*}
		Then, by Lemma \ref{lemma:asym_M}, \eqref{eq:q_limits} and the assumption that $\sqrt{k}B_{01}(n/k)\to 0$ and $\sqrt{k}B_{00}(n/k)\to 0$, we obtain that $$(\sqrt{k}(M_{n1}^{(1)}-\gamma_{1+}),\sqrt{k}(M_{n0}^{(1)}-\gamma_{0+}))\stackrel{d}\rightarrow(\gamma_{1+}P_{1},\gamma_{0+}P_{0}).$$
		
		By the Delta method, we obtain that
		\begin{equation*}
			\begin{aligned}
				&\suit{\sqrt{k}(\widehat{\gamma}_{1-}-\gamma_{1-}),\sqrt{k}(\widehat{\gamma}_{0-}-\gamma_{0-})}\stackrel{d}\rightarrow\\
				& ((1-2\gamma_{1-})(1-\gamma_{1-})^2\{(1/2-\gamma_{1-})W_{1}-2P_{1}\},(1-2\gamma_{0-})(1-\gamma_{0-})^2\{(1/2-\gamma_{0-})W_{0}-2P_{0}\}).\\
			\end{aligned}
		\end{equation*}

		Now, define \begin{equation*}
			\begin{aligned}
				M_{n}=&\suit{\sqrt{k}(\widehat{\gamma}_{1-}-\gamma_{1-}),\sqrt{k}(\widehat{\gamma}_{0-}-\gamma_{0-})}\\
				\quad&+\suit{\sqrt{k}\gamma_{1+}\suit{\frac{M_{n1}^{(1)}}{q_{01}(n/k)}-\frac{1}{1-\gamma_{1-}}},\sqrt{k}\gamma_{0+}\suit{\frac{M_{n0}^{(1)}}{q_{00}(n/k)}-\frac{1}{1-\gamma_{0-}}}}.
			\end{aligned}
		\end{equation*}  %
		
		Note that by \eqref{eq:q_limits}, we have that
		\begin{equation*}
			\begin{aligned}
				&(\sqrt{k}(\widehat{\gamma}_{1M}-\gamma_{1}),\sqrt{k}(\widehat{\gamma}_{0M}-\gamma_{0}))\\
				=&\suit{\sqrt{k}(\widehat{\gamma}_{1-}-\gamma_{1-}),\sqrt{k}(\widehat{\gamma}_{0-}-\gamma_{0-})}+(\sqrt{k}(M_{n1}^{(1)}-\gamma_{1+}),\sqrt{k}(M_{n0}^{(1)}-\gamma_{0+}))\\
				=&\suit{\sqrt{k}(\widehat{\gamma}_{1-}-\gamma_{1-}),\sqrt{k}(\widehat{\gamma}_{0-}-\gamma_{0-})}\\
				\quad&+\suit{\sqrt{k}q_{01}(n/k)\suit{\frac{M_{n1}^{(1)}}{q_{01}(n/k)}-\frac{1}{1-\gamma_{1-}}},\sqrt{k}q_{00}(n/k)\suit{\frac{M_{n0}^{(1)}}{q_{00}(n/k)}-\frac{1}{1-\gamma_{0-}}}}\\
				\quad&+(o_{p}(1),o_{p}(1))\\
				=&\suit{\sqrt{k}(\widehat{\gamma}_{1-}-\gamma_{1-}),\sqrt{k}(\widehat{\gamma}_{0-}-\gamma_{0-})}\\
				\quad&+\suit{\sqrt{k}\gamma_{1+}\suit{\frac{M_{n1}^{(1)}}{q_{01}(n/k)}-\frac{1}{1-\gamma_{1-}}},\sqrt{k}\gamma_{0+}\suit{\frac{M_{n0}^{(1)}}{q_{00}(n/k)}-\frac{1}{1-\gamma_{0-}}}}\\
				\quad&+(o_{p}(1),o_{p}(1))\\
				=&M_{n}+(o_{p}(1),o_{p}(1)).\\
			\end{aligned}
		\end{equation*} 
		
		Then, by the Delta method , we obtain that \begin{equation*}
			\begin{aligned}
				M_{n}\stackrel{d}\rightarrow &(\gamma_{1+}P_{1}+(1-2\gamma_{1-})(1-\gamma_{1-})^2\{(1/2-\gamma_{1-})W_{1}-2P_{1}\},\\
				&\quad\gamma_{0+}P_{0}+(1-2\gamma_{0-})(1-\gamma_{0-})^2\{(1/2-\gamma_{0-})W_{0}-2P_{0}\})\\
				=:&(R_{1},R_{0}).
			\end{aligned}
		\end{equation*}
		Finally, by Slutsky's lemma, we obtain that $$(\sqrt{k}(\widehat{\gamma}_{1M}-\gamma_{1}),\sqrt{k}(\widehat{\gamma}_{0M}-\gamma_{0}))\stackrel{d}\rightarrow(R_{1},R_{0}).$$%
		
		Thus, Theorem \ref{MAIN-theorem:1} holds.\end{proof}
	
	\subsection{Proof of Section \ref{MAIN-section:4}}\label{subsection S4.3}
	Note that $q_{\gamma_{j}}(t)=\int_{1}^{t}s^{\gamma_{j}-1}\log s ds$, for $j=0,1$. Then it follows that \begin{equation}\label{eq:def_of_q}
		q_{\gamma_{j}}(t)=\left\{
		\begin{aligned}
			&\frac{t^{\gamma_{j}}(\gamma_{j}\log t-1)+1}{\gamma_{j}^2},\quad &\text{if}\ \gamma_{j}\neq0,\\	
			&\frac{(\log t)^2}{2},\quad &\text{if}\  \gamma_{j}=0,\\			
		\end{aligned}
		\right.
	\end{equation}
	and that as $t\to\infty$
	\begin{equation}\label{eq:q_gamma_t}
		q_{\gamma_{j}}(t)\sim\left\{
		\begin{aligned}
			&\frac{t^{\gamma_{j}}\log t}{\gamma_{j}},\quad &\text{if}\ \gamma_{j}>0,\\	
			&\frac{(\log t)^2}{2},\quad &\text{if}\  \gamma_{j}=0,\\	
			&\frac{1}{\gamma_{j}^2},\quad &\text{if}\  \gamma_{j}<0.\\			
		\end{aligned}
		\right.
	\end{equation}
	
	\begin{proof}[\normalfont\textbf{Proof of Theorem \ref{MAIN-theorem:2}}]
		We first derive the asymptotic properties of \begin{equation*}
			\begin{aligned}
				\sqrt{k}\Biggl(&\frac{1}{q_{1}(n/k)}\suit{\frac{\widehat{Q}_{Y(1)}(1-k/n)}{Q_{Y(1)}(1-k/n)}-1},\,\frac{1}{q_{0}(n/k)}\suit{\frac{\widehat{Q}_{Y(0)}(1-k/n)}{Q_{Y(0)}(1-k/n)}-1},\\
				&\frac{M_{n1}^{(1)}}{q_{1}(n/k)}-\frac{1}{1-\gamma_{1-}},\,\frac{M_{n1}^{(2)}}{q^2_{1}(n/k)}-\frac{2}{(1-\gamma_{1-})(1-2\gamma_{1-})},\\
				&\frac{M_{n0}^{(1)}}{q_{0}(n/k)}-\frac{1}{1-\gamma_{0-}},\,\frac{M_{n0}^{(2)}}{q^2_{0}(n/k)}-\frac{2}{(1-\gamma_{0-})(1-2\gamma_{0-})}\Biggr),
			\end{aligned}
		\end{equation*}
		and then we establish the asymptotic normality of 
		\begin{equation*}
			\begin{aligned}
				&\sqrt{k}\Biggl(\widehat{\gamma}_{1M}-\gamma_{1},\,\widehat{\gamma}_{0M}-\gamma_{0},\,\frac{\widehat{a}_{1}(n/k)}{a_{1}(n/k)}-1,\,\frac{\widehat{a}_{0}(n/k)}{a_{0}(n/k)}-1,\\
				&\quad\quad\frac{\widehat{Q}_{Y(1)}(1-k/n)-Q_{Y(1)}(1-k/n)}{a_{1}(n/k)},\,\frac{\widehat{Q}_{Y(0)}(1-k/n)-Q_{Y(0)}(1-k/n)}{a_{0}(n/k)}\Biggr),
			\end{aligned}
		\end{equation*} 
		and finally we derive the asymptotic normality of	\begin{equation*}
			\begin{aligned}
				&\sqrt{k}\suit{\frac{\widehat{Q}_{Y(1)}(1-p)-Q_{Y(1)}(1-p)}{a_{1}(n/k)q_{\gamma_{1}}(d_{n})},\,\frac{\widehat{Q}_{Y(0)}(1-p)-Q_{Y(0)}(1-p)}{a_{0}(n/k)q_{\gamma_{0}}(d_{n})}}.\\
			\end{aligned}
		\end{equation*}
		
		By \eqref{eq:q and a}, \eqref{eq:a0 and a} and the assumption that $\sqrt{k}A_{0j}(n/k)\to 0,\sqrt{k}B_{0j}(n/k)\to 0$, we have that 
		\begin{equation}\label{eq:speed}
			\begin{aligned}
				&\frac{U_{j}(n/k)q_{0j}(n/k)}{a_{0j}(n/k)}\\
				=&\frac{U_{j}(n/k)q_{0j}(n/k)}{a_{j}(n/k)}\frac{a_{j}(n/k)}{a_{0j}(n/k)}\\
				=&(1+O(B_{0j}(n/k)))(1+O(A_{0j}(n/k)))=1+o(1/\sqrt{k}).
			\end{aligned}
		\end{equation}
		
		By \eqref{eq:speed}, we have that $$\sqrt{k}\suit{\frac{q_{0j}(n/k)}{q_{j}(n/k)}-1}\to 0.$$ Hence, Lemma \ref{lemma:asym_M} holds replacing $q_{0j}(t)$ by $q_{j}(t)$.
		
		By the asymptotic expansions in Lemma \ref{lemma:asym_M}, we have that 	\begin{equation*}
			\begin{aligned}
				\sqrt{k}\Biggl(&\frac{1}{q_{1}(n/k)}\suit{\frac{\widehat{Q}_{Y(1)}(1-k/n)}{Q_{Y(1)}(1-k/n)}-1},\,\frac{1}{q_{0}(n/k)}\suit{\frac{\widehat{Q}_{Y(0)}(1-k/n)}{Q_{Y(0)}(1-k/n)}-1},\\
				&\frac{M_{n1}^{(1)}}{q_{1}(n/k)}-\frac{1}{1-\gamma_{1-}},\,\frac{M_{n1}^{(2)}}{q^2_{1}(n/k)}-\frac{2}{(1-\gamma_{1-})(1-2\gamma_{1-})},\\
				&\frac{M_{n0}^{(1)}}{q_{0}(n/k)}-\frac{1}{1-\gamma_{0-}},\,\frac{M_{n0}^{(2)}}{q^2_{0}(n/k)}-\frac{2}{(1-\gamma_{0-})(1-2\gamma_{0-})}\Biggr)\\
				\stackrel{d}\rightarrow& (B_{1},B_{0},P_{1},W_{1},P_{0},W_{0}).
			\end{aligned}
		\end{equation*} Here, $(B_{1},B_{0},P_{1},W_{1},P_{0},W_{0})$ is a six-dimensional normal vector with covariance matrix $C\widetilde{\Sigma}C^{T}$, where 				
		$$C=\begin{pmatrix}
			1&0&0&0&0&0\\
			0&1&0&0&0&0\\
			-1&0&1&0&0&0\\
			-\frac{2}{1-\gamma_{1-}}&0&0&0&1&0\\
			0&-1&0&1&0&0\\
			0&-\frac{2}{1-\gamma_{0-}}&0&0&0&1\\
		\end{pmatrix}.$$ 
		
		By Lemma \ref{lemma:asym_M}, we have that $$\sqrt{k}\suit{\frac{(1-\gamma_{j-})M_{nj}^{(1)}}{q_{j}(n/k)}-1}\stackrel{d}\rightarrow (1-\gamma_{j-})P_{j},$$and $$\sqrt{k}\suit{\frac{1-\widehat{\gamma}_{j-}}{1-\gamma_{j-}}-1}\stackrel{d}\rightarrow 2(1-2\gamma_{j-})(1-\gamma_{j-})P_{j}-\frac{1}{2}(1-2\gamma_{j-})^2(1-\gamma_{j-})W_{j}.$$
		
		Write
		\begin{equation*}
			\begin{aligned}
				&\sqrt{k}\suit{\frac{\widehat{a}_{j}(n/k)}{a_{j}(n/k)}-1}=\sqrt{k}\suit{(1-\widehat{\gamma}_{j-})\frac{M_{nj}^{(1)}}{q_{j}(n/k)}\frac{\widehat{Q}_{Y(j)}(1-k/n)}{U_{j}(n/k)}-1}\\
				&=\sqrt{k}\suit{\frac{1-\widehat{\gamma}_{j-}}{1-\gamma_{j-}}\frac{(1-\gamma_{j-})M_{nj}^{(1)}}{q_{j}(n/k)}\frac{\widehat{Q}_{Y(j)}(1-k/n)}{U_{j}(n/k)}-1}.\\
			\end{aligned}
		\end{equation*}Thus, we obtain that \begin{equation*}
			\begin{aligned}
				&\sqrt{k}\suit{\frac{\widehat{a}_{j}(n/k)}{a_{j}(n/k)}-1}\stackrel{d}\rightarrow (1-\gamma_{j-})(3-4\gamma_{j-})P_{j}-\frac{1}{2}(1-2\gamma_{j-})^2(1-\gamma_{j-})W_{j}+\gamma_{j+}B_{j}=:S_{j}.
			\end{aligned}
		\end{equation*}
		
		Hence, we have
		\begin{equation}\label{eq:asym_six}
			\begin{aligned}
				&\sqrt{k}\Biggl(\widehat{\gamma}_{1M}-\gamma_{1},\,\widehat{\gamma}_{0M}-\gamma_{0},\,\frac{\widehat{a}_{1}(n/k)}{a_{1}(n/k)}-1,\,\frac{\widehat{a}_{0}(n/k)}{a_{0}(n/k)}-1,\\
				&\quad\quad\frac{\widehat{Q}_{Y(1)}(1-k/n)-Q_{Y(1)}(1-k/n)}{a_{1}(n/k)},\,\frac{\widehat{Q}_{Y(0)}(1-k/n)-Q_{Y(0)}(1-k/n)}{a_{0}(n/k)}\Biggr)\\
				&\quad\stackrel{d}\rightarrow (R_{1},R_{0},S_{1},S_{0},B_{1},B_{0}).
			\end{aligned}
		\end{equation} 
		
		Next, by Lemma 4.3.5 in \cite{2006evt}, for $\rho_{j}<0$ or $\rho_{j}=0$, $\gamma_{j}<0$, we have that \begin{equation*}
			\begin{aligned}
				&\lim\limits_{t\to\infty,x=x(t)\to\infty}\frac{\frac{U_{j}(tx)-U_{j}(t)}{a_{j}(t)}\frac{\gamma_{j}}{x^{\gamma_{j}}-1}-1}{A_{j}(t)}\\
			\end{aligned}
		\end{equation*}
		is a finite constant which is only dependent on $\gamma_{j}$ and $\rho_{j}$.
	
	Then, by the assumption that $\sqrt{k}A_{j}(n/k)\to 0$ and \eqref{eq:q_gamma_t}, we have that \begin{equation}\label{eq:Uj and q}
		\begin{aligned}
			&\frac{\sqrt{k}}{q_{\gamma_{j}}(d_{n})}\suit{\frac{U_{j}(nd_{n}/k)-U_{j}(n/k)}{a_{j}(n/k)}-\frac{d_{n}^{\gamma_{j}}-1}{\gamma_{j}}}\\
			=&\sqrt{k}A_{j}(n/k)\frac{d_{n}^{\gamma_{j}}-1}{\gamma_{j}q_{\gamma_{j}}(d_{n})}\frac{\frac{U_{j}(nd_{n}/k)-U_{j}(n/k)}{a_{j}(n/k)}\frac{\gamma_{j}}{d_{n}^{\gamma_{j}}-1}-1}{A_{j}(n/k)}=o(1).\\
		\end{aligned}
	\end{equation}

	By Theorem \ref{MAIN-theorem:1} and Theorem 4.3.1 in \citet{2006evt}, we have that \begin{equation}\label{eq:4.3.1}
		\sup_{1\leq s\leq d_{n}}\Biggl|\frac{e^{(\widehat{\gamma}_{jM}-\gamma_{j})\log s}-1}{(\widehat{\gamma}_{jM}-\gamma_{j})\log s}\Biggr|\stackrel{P}\rightarrow 1.
	\end{equation}
	
	Write
	\begin{equation*}
		\begin{aligned}
			\widehat{Q}_{Y(j)}(1-p)-Q_{Y(j)}(1-p)&=\widehat{Q}_{Y(j)}(1-k/n)-Q_{Y(j)}(1-k/n)\\
			&\quad+\widehat{a}_{j}(n/k)\frac{d_{n}^{\widehat{\gamma}_{jM}}-1}{\widehat{\gamma}_{jM}}-(U_{j}(1/p)-U_{j}(n/k)),
		\end{aligned}
	\end{equation*}  and 
	\begin{equation*}
		\begin{aligned}
			\sqrt{k}\frac{\widehat{Q}_{Y(j)}(1-p)-Q_{Y(j)}(1-p)}{a_{j}(n/k)q_{\gamma_{j}}(d_{n})}&=\sqrt{k}\frac{\widehat{Q}_{Y(j)}(1-k/n)-Q_{Y(j)}(1-k/n)}{a_{j}(n/k)}\frac{1}{q_{\gamma_{j}}(d_{n})}\\
			&\quad+\frac{\widehat{a}_{j}(n/k)}{a_{j}(n/k)}\suit{\frac{\sqrt{k}}{q_{\gamma_{j}}(d_{n})}\suit{\frac{d_{n}^{\widehat{\gamma}_{jM}}-1}{\widehat{\gamma}_{jM}}-\frac{d_{n}^{\gamma_{j}}-1}{\gamma_{j}}}}\\
			&\quad+\sqrt{k}\suit{\frac{\widehat{a}_{j}(n/k)}{a_{j}(n/k)}-1}\frac{d_{n}^{\gamma_{j}}-1}{\gamma_{j}q_{\gamma_{j}}(d_{n})}\\
			&\quad-\frac{\sqrt{k}}{q_{\gamma_{j}}(d_{n})}\suit{\frac{U_{j}(nd_{n}/k)-U_{j}(n/k)}{a_{j}(n/k)}-\frac{d_{n}^{\gamma_{j}}-1}{\gamma_{j}}}.
		\end{aligned}
	\end{equation*}
	
	Hence, by Theorem \ref{MAIN-theorem:1}, \eqref{eq:q_gamma_t}, \eqref{eq:asym_six}, \eqref{eq:Uj and q}, \eqref{eq:4.3.1} and proof of II of Theorem 4.3.1 in \citet{2006evt}, we obtain that 	\begin{equation*}
		\begin{aligned}
			&\sqrt{k}\suit{\frac{\widehat{Q}_{Y(1)}(1-p)-Q_{Y(1)}(1-p)}{a_{1}(n/k)q_{\gamma_{1}}(d_{n})},\,\frac{\widehat{Q}_{Y(0)}(1-p)-Q_{Y(0)}(1-p)}{a_{0}(n/k)q_{\gamma_{0}}(d_{n})}}\\
			&\stackrel{d}\rightarrow (\gamma_{1-}^2B_{1}+R_{1}-\gamma_{1-}S_{1},\,\gamma_{0-}^2B_{0}+R_{0}-\gamma_{0-}S_{0}).
		\end{aligned}
	\end{equation*}
	Thus, Theorem \ref{MAIN-theorem:2} holds. %
\end{proof}
\bigskip\begin{proof}[\normalfont\textbf{Proof of Theorem \ref{MAIN-theorem:3}}]
	
	By Theorem \ref{MAIN-theorem:2} and Assumption (\ref{MAIN-assum:RA}), we obtain that
	\begin{equation*}
		\begin{aligned}
			&\dfrac{\sqrt{k}}{\max\{a_{1}(n/k)q_{\gamma_{1}}(d_{n}),a_{0}(n/k)q_{\gamma_{0}}(d_{n})\}}(\widehat{\text{QTE}}(1-p)-\text{QTE}(1-p))\\
			=&\sqrt{k}\frac{a_{1}(n/k)q_{\gamma_{1}}(d_{n})}{\max\{a_{1}(n/k)q_{\gamma_{1}}(d_{n}),a_{0}(n/k)q_{\gamma_{0}}(d_{n})\}}\frac{\widehat{Q}_{Y(1)}(1-p)-Q_{Y(1)}(1-p)}{a_{1}(n/k)q_{\gamma_{1}}(d_{n})}\\
			&-\sqrt{k}\frac{a_{0}(n/k)q_{\gamma_{0}}(d_{n})}{\max\{a_{1}(n/k)q_{\gamma_{1}}(d_{n}),a_{0}(n/k)q_{\gamma_{0}}(d_{n})\}}\frac{\widehat{Q}_{Y(0)}(1-p)-Q_{Y(0)}(1-p)}{a_{0}(n/k)q_{\gamma_{0}}(d_{n})}\\
			&\stackrel{d}\rightarrow\min\{1,\kappa\}\Gamma_{1}-\min\{1,1/\kappa\}\Gamma_{0}.
		\end{aligned}
	\end{equation*}
	Thus, Theorem \ref{MAIN-theorem:3} holds. %
\end{proof}
\bigskip\begin{proof}[\normalfont\textbf{Proof of Theorem \ref{MAIN-theorem:4}}]
	
	By Lemma 4.5.4 in \cite{2006evt}, we have that, for $j=0,1$ \begin{equation}\label{eq:final}
		\frac{\frac{U_{j}(\infty)-U_{j}(n/k)}{a_{j}(n/k)}+\frac{1}{\gamma_{j}}}{A_{j}(n/k)}=O(1).
	\end{equation} %
	Write \begin{equation*}
		\begin{aligned}
			\widehat{Q}_{Y(j)}(1)-Q_{Y(j)}(1)&=\widehat{Q}_{Y(j)}(1-k/n)-Q_{Y(j)}(1-k/n)\\
			&\quad-\widehat{a}_{j}(n/k)\suit{\frac{1}{\widehat{\gamma}_{jM}}-\frac{1}{\gamma_{j}}}\\
			&\quad-(\widehat{a}_{j}(n/k)-a_{j}(n/k))\frac{1}{\gamma_{j}}\\
			&\quad-\suit{U_{j}(\infty)-U_{j}(n/k)+a_{j}(n/k)\frac{1}{\gamma_{j}}}.
		\end{aligned}
	\end{equation*}				
	Then, by \eqref{eq:asym_six} and \eqref{eq:final}, we have that \begin{equation*}
		\begin{aligned}
			\sqrt{k}\gamma_{j}^2\frac{\widehat{Q}_{Y(j)}(1)-Q_{Y(j)}(1)}{a_{j}(n/k)}&=\gamma_{j}^2\sqrt{k}\frac{\widehat{Q}_{Y(j)}(1-k/n)-Q_{Y(j)}(1-k/n)}{a_{j}(n/k)}\\
			&\quad-\gamma_{j}^2\frac{\widehat{a}_{j}(n/k)}{a_{j}(n/k)}\sqrt{k}\suit{\frac{1}{\widehat{\gamma}_{jM}}-\frac{1}{\gamma_{j}}}\\
			&\quad-\gamma_{j}\sqrt{k}\suit{\frac{\widehat{a}_{j}(n/k)}{a_{j}(n/k)}-1}\\
			&\quad-\gamma_{j}^2\sqrt{k}A_{j}(n/k)\frac{\frac{U_{j}(\infty)-U_{j}(n/k)}{a_{j}(n/k)}+\frac{1}{\gamma_{j}}}{A_{j}(n/k)}\\
			&\quad\stackrel{d}\rightarrow \gamma_{j}^2B_{j}+R_{j}-\gamma_{j}S_{j}.
		\end{aligned}
	\end{equation*}
	
	Hence, we obtain that
	\begin{equation*}
		\begin{aligned}
			&\sqrt{k}\suit{\gamma_{1}^2\frac{\widehat{Q}_{Y(1)}(1)-Q_{Y(1)}(1)}{a_{1}(n/k)},\,\gamma_{0}^2\frac{\widehat{Q}_{Y(0)}(1)-Q_{Y(0)}(1)}{a_{0}(n/k)}}\\
			&\stackrel{d}\rightarrow (\gamma_{1}^2B_{1}+R_{1}-\gamma_{1}S_{1},\,\gamma_{0}^2B_{0}+R_{0}-\gamma_{0}S_{0})
		\end{aligned}
	\end{equation*}

	\noindent Thus, Theorem \ref{MAIN-theorem:4} holds.
	
\end{proof}

The proof of Theorem \ref{MAIN-theorem:5} is similar to that of Theorem \ref{MAIN-theorem:3}, so we omit it. 
\clearpage
\section{Details of variance estimation}\label{varestimate}

In this section, we propose the estimator of the asymptotic variance of $\widehat{\gamma}_{jM}(j=0,1)$ and  $\widehat{\text{QTE}}(1-p)$. Specifically, we estimate $q_{j}(n/k)$  by $\widehat{q}_{j}(n/k)=M_{nj}^{(1)}(1-\widehat{\gamma}_{j-})$, and $\widetilde{\Sigma}$ by \begin{equation*}\label{sigmaest}
	\widehat{\Sigma}:=\begin{pmatrix}
		\widehat{G}_{1}&0&\widehat{H}_{1}&0&\widehat{I}_{1}&0\\
		0&\widehat{G}_{0}&0&\widehat{H}_{0}&0&\widehat{I}_{0}\\
		\widehat{H}_{1}&0&\widehat{I}_{1}&0&\widehat{J}_{1}&0\\
		0&\widehat{H}_{0}&0&\widehat{I}_{0}&0&\widehat{J}_{0}\\
		\widehat{I}_{1}&0&\widehat{J}_{1}&0&\widehat{K}_{1}&0\\
		0&\widehat{I}_{0}&0&\widehat{J}_{0}&0&\widehat{K}_{0}
	\end{pmatrix},
\end{equation*}
where 
\begin{equation*}
	\begin{aligned}
		\widehat{G}_{1}&=\frac{1}{k}\sum_{i=1}^{n}\frac{D_{i}}{\widehat{\Pi}(\boldsymbol{X}_{i})^2}\mathcal{I}\{Y_{i}>\widehat{Q}_{Y(1)}(1-k/n)\}\\
		\widehat{G}_{0}&=\frac{1}{k}\sum_{i=1}^{n}\frac{1-D_{i}}{(1-\widehat{\Pi}(\boldsymbol{X}_{i}))^2}\mathcal{I}\{Y_{i}>\widehat{Q}_{Y(0)}(1-k/n)\}\\
		\widehat{H}_{1}&=\frac{1}{k\widehat{q}_{1}(n/k)}\sum_{i=1}^{n}(\log(Y_{i})-\log(\widehat{Q}_{Y(1)}(1-k/n)))\frac{D_{i}}{\widehat{\Pi}(\boldsymbol{X}_{i})^2}\mathcal{I}\{Y_{i}>\widehat{Q}_{Y(1)}(1-k/n)\}\\    	  \widehat{H}_{0}&=\frac{1}{k\widehat{q}_{0}(n/k)}\sum_{i=1}^{n}(\log(Y_{i})-\log(\widehat{Q}_{Y(0)}(1-k/n)))\frac{1-D_{i}}{(1-\widehat{\Pi}(\boldsymbol{X}_{i}))^2}\mathcal{I}\{Y_{i}>\widehat{Q}_{Y(0)}(1-k/n)\}\\
		\widehat{I}_{1}&=\frac{1}{k\widehat{q}^2_{1}(n/k)}\sum_{i=1}^{n}(\log(Y_{i})-\log(\widehat{Q}_{Y(1)}(1-k/n)))^2\frac{D_{i}}{\widehat{\Pi}(\boldsymbol{X}_{i})^2}\mathcal{I}\{Y_{i}>\widehat{Q}_{Y(1)}(1-k/n)\}\\	
		\widehat{I}_{0}&=\frac{1}{k\widehat{q}^2_{0}(n/k)}\sum_{i=1}^{n}(\log(Y_{i})-\log(\widehat{Q}_{Y(0)}(1-k/n)))^2\frac{1-D_{i}}{(1-\widehat{\Pi}(\boldsymbol{X}_{i}))^2}\mathcal{I}\{Y_{i}>\widehat{Q}_{Y(0)}(1-k/n)\}\\
		\widehat{J}_{1}&=\frac{1}{k\widehat{q}^3_{1}(n/k)}\sum_{i=1}^{n}(\log(Y_{i})-\log(\widehat{Q}_{Y(1)}(1-k/n)))^3\frac{D_{i}}{\widehat{\Pi}(\boldsymbol{X}_{i})^2}\mathcal{I}\{Y_{i}>\widehat{Q}_{Y(1)}(1-k/n)\}\\	
		\widehat{J}_{0}&=\frac{1}{k\widehat{q}^3_{0}(n/k)}\sum_{i=1}^{n}(\log(Y_{i})-\log(\widehat{Q}_{Y(0)}(1-k/n)))^3\frac{1-D_{i}}{(1-\widehat{\Pi}(\boldsymbol{X}_{i}))^2}\mathcal{I}\{Y_{i}>\widehat{Q}_{Y(0)}(1-k/n)\}\\
		\widehat{K}_{1}&=\frac{1}{k\widehat{q}^4_{1}(n/k)}\sum_{i=1}^{n}(\log(Y_{i})-\log(\widehat{Q}_{Y(1)}(1-k/n)))^4\frac{D_{i}}{\widehat{\Pi}(\boldsymbol{X}_{i})^2}\mathcal{I}\{Y_{i}>\widehat{Q}_{Y(1)}(1-k/n)\}\\	
		\widehat{K}_{0}&=\frac{1}{k\widehat{q}^4_{0}(n/k)}\sum_{i=1}^{n}(\log(Y_{i})-\log(\widehat{Q}_{Y(0)}(1-k/n)))^4\frac{1-D_{i}}{(1-\widehat{\Pi}(\boldsymbol{X}_{i}))^2}\mathcal{I}\{Y_{i}>\widehat{Q}_{Y(0)}(1-k/n)\}.\\	
	\end{aligned}
\end{equation*}
In addition, by Theorems \ref{MAIN-theorem:1} and \ref{MAIN-theorem:2}, we obtain that the covariance matrix of $(\Gamma_{1},\Gamma_{0})$ is represented by 	$\Sigma_{\Gamma}:=	B_{\Gamma}C_{2}C\widetilde{\Sigma}C^{T}C_{2}^{T}B_{\Gamma}^{T}, $ where \begin{equation*}
	B_{\Gamma}:=
	\begin{pmatrix}
		\gamma_{1-}^2&0&1&0&-\gamma_{1-}&0\\
		0&\gamma_{0-}^2&0&1&0&-\gamma_{0-}\\
	\end{pmatrix},
	\quad  C_{2}:=\begin{pmatrix}
		I_{2}&\textbf{0}_{2\times 4}\\
		C_{21}&C_{22}\\
	\end{pmatrix},\\
	C_{21}=\begin{pmatrix}
		0&0\\
		0&0\\
		\gamma_{1+}&0\\
		0&\gamma_{0+}\\
	\end{pmatrix},
\end{equation*}
and 
\begin{equation*}
	\resizebox{0.98\linewidth}{!}{$\displaystyle
		C_{22}=\\
		\begin{pmatrix}
			\gamma_{1+}-2(1-2\gamma_{1-})(1-\gamma_{1-})^2&\frac{(1-2\gamma_{1-})^2(1-\gamma_{1-})^2}{2}&0&0\\
			0&0&\gamma_{0+}-2(1-2\gamma_{0-})(1-\gamma_{0-})^2&\frac{(1-2\gamma_{0-})^2(1-\gamma_{0-})^2}{2}\\
			(1-\gamma_{1-})(3-4\gamma_{1-})&-\frac{(1-2\gamma_{1-})^2(1-\gamma_{1-})}{2}&0&0\\
			0&0&(1-\gamma_{0-})(3-4\gamma_{0-})&-\frac{(1-2\gamma_{0-})^2(1-\gamma_{0-})}{2}\\
		\end{pmatrix},
		$}
\end{equation*}
and $I_{2}$ represents $2\times 2$ unit matrix, and $\textbf{0}_{2\times 4}$ represents $2\times 4$ zero matrix.

Hence, in order to estimate $\Sigma_{\Gamma}$, we estimate $C$ by \begin{equation*}
	\widehat{C}:=\begin{pmatrix}
		1&0&0&0&0&0\\
		0&1&0&0&0&0\\
		-1&0&1&0&0&0\\
		-\frac{2}{1-\widehat{\gamma}_{1-}}&0&0&0&1&0\\
		0&-1&0&1&0&0\\
		0&-\frac{2}{1-\widehat{\gamma}_{0-}}&0&0&0&1
	\end{pmatrix}
\end{equation*}and $C_{2}$ by \begin{equation*}
	\widehat{C}_{2}:=\begin{pmatrix}
		I_{2}&\textbf{0}_{2\times 4}\\
		\widehat{C}_{21}&\widehat{C}_{22}\\
	\end{pmatrix},
	\quad \text{where}\,\,\widehat{C}_{21}=\begin{pmatrix}
		0&0\\
		0&0\\
		M_{n1}^{(1)}&0\\
		0&	M_{n0}^{(1)}\\
	\end{pmatrix},
\end{equation*}
and \begin{equation*}
	\resizebox{0.98\linewidth}{!}{$\displaystyle
		\widehat{C}_{22}=\\
		\begin{pmatrix}
			M_{n1}^{(1)}-2(1-2\widehat{\gamma}_{1-})(1-\widehat{\gamma}_{1-})^2&\frac{(1-2\widehat{\gamma}_{1-})^2(1-\widehat{\gamma}_{1-})^2}{2}&0&0\\
			0&0&M_{n0}^{(1)}-2(1-2\widehat{\gamma}_{0-})(1-\widehat{\gamma}_{0-})^2&\frac{(1-2\widehat{\gamma}_{0-})^2(1-\widehat{\gamma}_{0-})^2}{2}\\
			(1-\widehat{\gamma}_{1-})(3-4\widehat{\gamma}_{1-})&-\frac{(1-2\widehat{\gamma}_{1-})^2(1-\widehat{\gamma}_{1-})}{2}&0&0\\
			0&0&(1-\widehat{\gamma}_{0-})(3-4\widehat{\gamma}_{0-})&-\frac{(1-2\widehat{\gamma}_{0-})^2(1-\widehat{\gamma}_{0-})}{2}\\
		\end{pmatrix}.
		$}
\end{equation*}
Then we estimate the covariance matrix of $(\Gamma_{1},\Gamma_{0})$ by \begin{equation*}
	\widehat{\Sigma}_{\Gamma}:=	\widehat{B}_{\Gamma}\widehat{C}_{2}\widehat{C}\widehat{\Sigma}\widehat{C}^{T}\widehat{C}_{2}^{T}\widehat{B}_{\Gamma}^{T}, \widehat{B}_{\Gamma}:=
	\begin{pmatrix}
		\widehat{\gamma}_{1-}^2&0&1&0&-\widehat{\gamma}_{1-}&0\\
		0&\widehat{\gamma}_{0-}^2&0&1&0&-\widehat{\gamma}_{0-}
	\end{pmatrix}.
\end{equation*}
Therefore, we obtain the estimator of the asymptotic variance  of $\widehat{\textnormal{QTE}}(1-p)$ as follows:
\begin{equation*}
	\widehat{\sigma}^2:=\widehat{v}_{\kappa}^{T}\widehat{\Sigma}_{\Gamma}\widehat{v}_{\kappa},
\end{equation*}
where $$ \widehat{v}_{\kappa}:=\begin{pmatrix}
	\min\{1,\widehat{\kappa}\}\\
	-\min\{1,1/\widehat{\kappa}\}\\
\end{pmatrix}$$ with $\widehat{\kappa}=\frac{\widehat{a}_{1}(n/k)q_{\widehat{\gamma}_{1M}}(d_{n})}{\widehat{a}_{0}(n/k)q_{\widehat{\gamma}_{0M}}(d_{n})}$ and $\widehat{a}_{j}(n/k)=\widehat{q}_{j}(n/k)\widehat{Q}_{Y(j)}(1-k/n)$.
\section{Proof of Theorems \ref{MAIN-theorem:6} and \ref{MAIN-theorem:7}}
In this section, we show the proof of Theorem \ref{MAIN-theorem:6}. Since the proof of Theorem \ref{MAIN-theorem:7} is similar to that of Theorem \ref{MAIN-theorem:6}, we omit it for brevity.

Recall that $	\widehat{\sigma}^2:=\widehat{v}_{\kappa}^{T}\widehat{\Sigma}_{\Gamma}\widehat{v}_{\kappa}$,  where $$ \widehat{v}_{\kappa}:=\begin{pmatrix}
	\min\{1,\widehat{\kappa}\}\\
	-\min\{1,1/\widehat{\kappa}\}\\
\end{pmatrix}$$ with $\widehat{\kappa}=\frac{\widehat{a}_{1}(n/k)q_{\widehat{\gamma}_{1M}}(d_{n})}{\widehat{a}_{0}(n/k)q_{\widehat{\gamma}_{0M}}(d_{n})}$ and $\widehat{a}_{j}(n/k)=\widehat{q}_{j}(n/k)\widehat{Q}_{Y(j)}(1-k/n)$, where $\widehat{B}_{\Gamma}$ is defined in Section \ref{varestimate}. 

Firstly, by the proof in Theorem \ref{MAIN-theorem:2}, we obtain that $$\widehat{\gamma}_{jM}\stackrel{P}\rightarrow\gamma_{j},\quad\widehat{a}_{j}(n/k)/a_{j}(n/k)=1+o_{p}(1),\quad j=0,1.$$ Then, we have $\widehat{\kappa}=\frac{a_{1}(n/k)q_{\widehat{\gamma}_{1M}}(d_{n})}{a_{0}(n/k)q_{\widehat{\gamma}_{0M}}(d_{n})}(1+o_{p}(1))$. 

Secondly, by the proof of Corollary 4.3.2 in \citet{2006evt}, we can obtain that $$\frac{q_{\widehat{\gamma}_{jM}}(d_{n})}{q_{\gamma_{j}}(d_{n})}=1+o_{p}(1).$$ Then, for $\kappa\in(0,\infty)$, we have that $$\frac{\widehat{\kappa}}{\kappa}=(1+o_{p}(1))\frac{a_{1}(n/k)q_{\gamma_{1}}(d_{n})}{a_{0}(n/k)q_{\gamma_{0}}(d_{n})\kappa}=1+o_{p}(1).$$
For $\kappa=0$, we have that $$\widehat{\kappa}=\frac{a_{1}(n/k)q_{\gamma_{1}}(d_{n})}{a_{0}(n/k)q_{\gamma_{0}}(d_{n})}(1+o_{p}(1))=o_{p}(1).$$
For $\kappa=\infty$, we have that $$\widehat{\kappa}^{-1}=\frac{a_{0}(n/k)q_{\gamma_{0}}(d_{n})}{a_{1}(n/k)q_{\gamma_{1}}(d_{n})}(1+o_{p}(1))=o_{p}(1).$$
Hence, we have that $\widehat{v}_{\kappa}\stackrel{P}\rightarrow v_{\kappa}.$ 

To prove Theorems \ref{MAIN-theorem:6} and \ref{MAIN-theorem:7}, we just need to prove that $$\widehat{\Sigma}\stackrel{P}\rightarrow \widetilde{\Sigma},$$ and then it suffices to prove that all the elements in $\widehat{\Sigma}$ are consistent to the corresponding ones in $\widetilde{\Sigma}$. %

Next, we only show the proof for $j=1$, as the proof for $j=0$ is similar. By the proof of Theorem 4 in \citet{Deuber}, we obtain that $$\widehat{G}_{1}\stackrel{P}\rightarrow \widetilde{G}_{1}\quad$$

By the proof in Theorem \ref{MAIN-theorem:2}, we obtain that $$\frac{\widehat{q}_{1}(n/k)}{q_{01}(n/k)}=\frac{M_{n1}^{(1)}(1-\widehat{\gamma}_{1-})}{q_{1}(n/k)}(1+o(1))=1+o_{p}(1).$$
Hence, we just need to prove the consistency of $\widehat{H}_{1},\widehat{I}_{1},\widehat{J}_{1},\widehat{K}_{1}$ to $\widetilde{H}_{1},\widetilde{I}_{1},\widetilde{J}_{1},\widetilde{K}_{1}$ replacing $\widehat{q}_{1}$ by $q_{01}$.

Similar to the proof in \eqref{eq:LLN2.2}, we have that for any nonnegative integer $p,q,r$, and sufficiently small $\epsilon>0$, \begin{equation}\label{keypqr}
	\begin{aligned}
		&\frac{1}{k}\sum_{i=1}^{n}\suit{\frac{\suit{\frac{k}{n}Z_{i}(1)}^{\gamma_{1-}}-1}{\gamma_{1-}}}^{p}\Bigg|\Psi^{q}_{\gamma_{1-},\rho'_{1}}\suit{\frac{k}{n}Z_{i}(1)}\Bigg|\times\suit{\frac{k}{n}Z_{i}(1)}^{r(\gamma_{1-}+\rho'_{1}+\epsilon)}\\
		&\quad\times\frac{D_{i}}{\Pi(\boldsymbol{X}_{i})^2}\mathcal{I}\suit{Z_{i}(1)>\frac{n}{k}}\\
		\leq &\frac{1}{ck}\sum_{i=1}^{n}\suit{\frac{\suit{\frac{k}{n}Z_{i}(1)}^{\gamma_{1-}}-1}{\gamma_{1-}}}^{p}\Bigg|\Psi^{q}_{\gamma_{1-},\rho'_{1}}\suit{\frac{k}{n}Z_{i}(1)}\Bigg|\times\suit{\frac{k}{n}Z_{i}(1)}^{r(\gamma_{1-}+\rho'_{1}+\epsilon)}\\
		&\quad\times\frac{D_{i}}{\Pi(\boldsymbol{X}_{i})}\mathcal{I}\suit{Z_{i}(1)>\frac{n}{k}}\\
		&=O_{p}(1),\\
	\end{aligned}
\end{equation} 

Now, we prove that for $j=0,1$,$$(i)\widehat{H}_{j}\stackrel{P}\rightarrow \widetilde{H}_{j}, \quad(ii)\widehat{I}_{j}\stackrel{P}\rightarrow \widetilde{I}_{j},\quad (iii)\widehat{J}_{j}\stackrel{P}\rightarrow \widetilde{J}_{j},\quad (iv)\widehat{K}_{j}\stackrel{P}\rightarrow \widetilde{K}_{j}.$$
For $(i)$, we have that $$\widehat{H}_{1}=\widehat{H}_{n1}+\widehat{H}_{n2}+\widehat{H}_{n3}+\widehat{H}_{n4},$$
where \begin{equation*}
	\begin{aligned}
		&\widehat{H}_{n1}=\frac{1}{kq_{01}(n/k)}\sum_{i=1}^{n}(\log(Y_{i})-\log(Q_{Y(1)}(1-k/n)))\frac{D_{i}}{\Pi(\boldsymbol{X}_{i})^2}\mathcal{I}\{Y_{i}>Q_{Y(1)}(1-k/n)\},\\	
		&\widehat{H}_{n2}=\frac{1}{kq_{01}(n/k)}\sum_{i=1}^{n}(\log(Q_{Y(1)}(1-k/n))-\log(\widehat{Q}_{Y(1)}(1-k/n)))\\
		&\quad\times\frac{D_{i}}{\Pi(\boldsymbol{X}_{i})^2}\mathcal{I}\{Y_{i}>Q_{Y(1)}(1-k/n)\}\\				
		&\widehat{H}_{n3}=\frac{1}{kq_{01}(n/k)}\sum_{i=1}^{n}(\log(Y_{i})-\log(\widehat{Q}_{Y(1)}(1-k/n)))\\
		&\quad\times\frac{D_{i}}{\widehat{\Pi}(\boldsymbol{X}_{i})^2}\suit{\mathcal{I}\{Y_{i}>\widehat{Q}_{Y(1)}(1-k/n)\}-\mathcal{I}\{Y_{i}>Q_{Y(1)}(1-k/n)\}},	\\			&\widehat{H}_{n4}=\frac{1}{kq_{01}(n/k)}\sum_{i=1}^{n}(\log(Y_{i})-\log(\widehat{Q}_{Y(1)}(1-k/n)))D_{i}\mathcal{I}\{Y_{i}>Q_{Y(1)}(1-k/n)\}\\
		&\quad\times\suit{\frac{1}{\widehat{\Pi}(\boldsymbol{X}_{i})^2}-\frac{1}{\Pi(\boldsymbol{X}_{i})^2}}.
	\end{aligned}
\end{equation*}
For $\widehat{H}_{n1}$, we have that $$\widehat{H}_{n1}=\frac{1}{kq_{01}(n/k)}\sum_{i=1}^{n}(\log(U_{1}(Z_{i}(1)))-\log(U_{1}(n/k)))\frac{D_{i}}{\Pi(\boldsymbol{X}_{i})^2}\mathcal{I}\{Z_{i}(1)>n/k\}.$$
By \eqref{secondorderinequality}, we obtain that for any sufficiently small $\epsilon>0$, there exists sufficiently large $n$, such that 
\begin{equation*}
	\begin{aligned}
		\widehat{H}_{n1}&\leq \frac{1}{k}\sum_{i=1}^{n}\Bigg(\frac{\suit{\frac{k}{n}Z_{i}(1)}^{\gamma_{1-}}-1}{\gamma_{1-}}+\Bigg|B_{01}\suit{\frac{n}{k}}\Bigg|\Bigg|\Psi_{\gamma_{1-},\rho'_{1}}\suit{\frac{k}{n}Z_{i}(1)}\Bigg|\\
		&+\epsilon\Bigg|B_{01}\suit{\frac{n}{k}}\Bigg|\suit{\frac{k}{n}Z_{i}(1)}^{\gamma_{1-}+\rho'_{1}+\epsilon}\Bigg)\times\frac{D_{i}}{\Pi(\boldsymbol{X}_{i})^2}\mathcal{I}\suit{Z_{i}(1)>\frac{n}{k}}\\
	\end{aligned}
\end{equation*}
\begin{equation*}
	\begin{aligned}
		\widehat{H}_{n1}&\geq \frac{1}{k}\sum_{i=1}^{n}\Bigg(\frac{\suit{\frac{k}{n}Z_{i}(1)}^{\gamma_{1-}}-1}{\gamma_{1-}}-\Bigg|B_{01}\suit{\frac{n}{k}}\Bigg|\Bigg|\Psi_{\gamma_{1-},\rho'_{1}}\suit{\frac{k}{n}Z_{i}(1)}\Bigg|\\
		&-\epsilon\Bigg|B_{01}\suit{\frac{n}{k}}\Bigg|\suit{\frac{k}{n}Z_{i}(1)}^{\gamma_{1-}+\rho'_{1}+\epsilon}\Bigg)\times\frac{D_{i}}{\Pi(\boldsymbol{X}_{i})^2}\mathcal{I}\suit{Z_{i}(1)>\frac{n}{k}}.\\
	\end{aligned}
\end{equation*}
Similar to the case in \eqref{eq:LLN2.2}, we have that \begin{equation*}
	\begin{aligned}
		\widehat{H}_{n1}&= \frac{1}{k}\sum_{i=1}^{n}\Bigg(\frac{\suit{\frac{k}{n}Z_{i}(1)}^{\gamma_{1-}}-1}{\gamma_{1-}}\Bigg)\times\frac{D_{i}}{\Pi(\boldsymbol{X}_{i})^2}\mathcal{I}\suit{Z_{i}(1)>\frac{n}{k}}+o_{p}(1)\\
	\end{aligned}
\end{equation*}
by $B_{01}(n/k)\to 0$.  Finally, analogous to the case in \eqref{eq:LLN2.2}, we have that $$\widehat{H}_{n1}\stackrel{P}\rightarrow \widetilde{H}_{1}$$ by law of large numbers.

For $\widehat{H}_{n2}$, by Lemma \ref{lemma:zhang} and \eqref{eq:LLN1}, we have that \begin{equation*}
	\begin{aligned}
		|\widehat{H}_{n2}|&\leq \frac{1}{ck}\sum_{i=1}^{n}\Bigg|\frac{(\log(Q_{Y(1)}(1-k/n))-\log(\widehat{Q}_{Y(1)}(1-k/n)))}{q_{01}(n/k)}\Bigg|\\
		&\quad\times\frac{D_{i}}{\Pi(\boldsymbol{X}_{i})}\mathcal{I}\{Y_{i}>Q_{Y(1)}(1-k/n)\}\\
		&=O_{p}(k^{-1/2})=o_{p}(1).
	\end{aligned}
\end{equation*}

For $\widehat{H}_{n3}$, by Lemma G.4 in \citet{Deuber}, we obtain that \begin{equation*}
	\begin{aligned}
		|\widehat{H}_{n3}|&\leq \frac{1}{k|q_{01}(n/k)|}\sup_{\boldsymbol{x}\in\mathcal{X}}\Bigg|\frac{1}{\widehat{\Pi}(\boldsymbol{x})}\Bigg|\sum_{i=1}^{n}\big|\suit{\log(Q_{Y(1)}(1-k/n))-\log(\widehat{Q}_{Y(1)}(1-k/n))}\big|\\
		&\quad\times\frac{D_{i}}{\widehat{\Pi}(\boldsymbol{X}_{i})}\Bigg|\suit{\mathcal{I}\{Y_{i}>\widehat{Q}_{Y(1)}(1-k/n)\}-\mathcal{I}\{Y_{i}>Q_{Y(1)}(1-k/n)\}}\Bigg|=o_{p}(1).
	\end{aligned}
\end{equation*}

For $\widehat{H}_{n4}$, by the proofs in $\widehat{H}_{n1}$-$\widehat{H}_{n2}$ and Assumption (d1), we obtain that  \begin{equation*}
	\begin{aligned}
		|\widehat{H}_{n4}|&\leq \frac{1}{k|q_{01}(n/k)|}\sum_{i=1}^{n}|\log(Y_{i})-\log(\widehat{Q}_{Y(1)}(1-k/n))|\\
		&\quad\times\frac{D_{i}}{\Pi(\boldsymbol{X}_{i})^2}\Bigg|\suit{\frac{\Pi(\boldsymbol{X}_{i})^2}{\widehat{\Pi}(\boldsymbol{X}_{i})^2}-1}\Bigg|\mathcal{I}\{Y_{i}>Q_{Y(1)}(1-k/n)\}\\
		&\leq \sup_{\boldsymbol{x}\in\mathcal{X}}\Bigg|\frac{\Pi(\boldsymbol{x})^2}{\widehat{\Pi}(\boldsymbol{x})^2}-1\Bigg|(\widehat{H}_{n1}+|\widehat{H}_{n2}|)\\
		&=o_{p}(1).
	\end{aligned}
\end{equation*}

For $(ii)$, we have that $$\widehat{I}_{1}=\widehat{I}_{n1}+\widehat{I}_{n2}+\widehat{I}_{n3}+\widehat{I}_{n4}+\widehat{I}_{n5},$$
where 
\begin{equation*}
	\begin{aligned}
		&\widehat{I}_{n1}=\frac{1}{kq^2_{01}(n/k)}\sum_{i=1}^{n}(\log(Y_{i})-\log(Q_{Y(1)}(1-k/n)))^2\frac{D_{i}}{\Pi(\boldsymbol{X}_{i})^2}\mathcal{I}\{Y_{i}>Q_{Y(1)}(1-k/n)\},\\	
		&\widehat{I}_{n2}=\frac{1}{kq^2_{01}(n/k)}\sum_{i=1}^{n}(\log(Q_{Y(1)}(1-k/n))-\log(\widehat{Q}_{Y(1)}(1-k/n)))^2\\
		&\quad\times\frac{D_{i}}{\Pi(\boldsymbol{X}_{i})^2}\mathcal{I}\{Y_{i}>Q_{Y(1)}(1-k/n)\}\\	
		&\widehat{I}_{n3}=\frac{2}{kq^2_{01}(n/k)}\sum_{i=1}^{n}(\log(Q_{Y(1)}(1-k/n))-\log(\widehat{Q}_{Y(1)}(1-k/n)))\\
		&\quad\times(\log(Y_{i})-\log(Q_{Y(1)}(1-k/n)))\\
		&\quad\times\frac{D_{i}}{\Pi(\boldsymbol{X}_{i})^2}\mathcal{I}\{Y_{i}>Q_{Y(1)}(1-k/n)\}\\				
		&\widehat{I}_{n4}=\frac{1}{kq^2_{01}(n/k)}\sum_{i=1}^{n}(\log(Y_{i})-\log(\widehat{Q}_{Y(1)}(1-k/n)))^2\\
		&\quad\times\frac{D_{i}}{\widehat{\Pi}(\boldsymbol{X}_{i})^2}\suit{\mathcal{I}\{Y_{i}>\widehat{Q}_{Y(1)}(1-k/n)\}-\mathcal{I}\{Y_{i}>Q_{Y(1)}(1-k/n)\}},	\\			&\widehat{I}_{n5}=\frac{1}{kq^2_{01}(n/k)}\sum_{i=1}^{n}(\log(Y_{i})-\log(\widehat{Q}_{Y(1)}(1-k/n)))^2D_{i}\mathcal{I}\{Y_{i}>Q_{Y(1)}(1-k/n)\}\\
		&\quad\times\suit{\frac{1}{\widehat{\Pi}(\boldsymbol{X}_{i})^2}-\frac{1}{\Pi(\boldsymbol{X}_{i})^2}}.
	\end{aligned}
\end{equation*}

For $\widehat{I}_{n1}$, we have that $$\widehat{I}_{n1}=\frac{1}{kq_{01}^2(n/k)}\sum_{i=1}^{n}(\log(U_{1}(Z_{i}(1)))-\log(U_{1}(n/k)))^2\frac{D_{i}}{\Pi(\boldsymbol{X}_{i})^2}\mathcal{I}\{Z_{i}(1)>n/k\}.$$

Define $$L_{ni}=\frac{\log(U_{1}(Z_{i}(1)))-\log(U_{1}(n/k))}{q_{01}(n/k)},$$$$ R_{ni}=\Bigg|B_{01}\suit{\frac{n}{k}}\Bigg|\suit{\Bigg|\Psi_{\gamma_{1-},\rho'_{1}}\suit{\frac{k}{n}Z_{i}(1)}\Bigg|+\epsilon\suit{\frac{k}{n}Z_{i}(1)}^{\gamma_{1-}+\rho'_{1}+\epsilon}},$$ and $h_{ni}=\int_{1}^{\frac{k}{n}Z_{i}(1)}s^{\gamma_{1-}-1}ds$, where $\epsilon>0$ is a sufficiently small constant. Then,
by \eqref{secondorderinequality}, we obtain that for any sufficiently small $\epsilon>0$, for all sufficiently large $n$, such that $|L_{ni}-h_{ni}|\leq R_{ni}$ on $\mathcal{I}\{Z_{i}(1)>n/k\}$. Hence, for $m\geq 2$, we have that $$|L^{m}_{ni}-h^{m}_{ni}|\leq m R_{ni}(h_{ni}+R_{ni})^{m-1}$$on the event $\{Z_{i}(1)>n/k\}$. 
Therefore, by the assumption that $B_{01}(n/k)\to 0$, we have that for sufficiently small $\epsilon$, $$\Bigg|\frac{1}{k}\sum_{i=1}^{n}L^{m}_{ni}\frac{D_{i}}{\Pi(\boldsymbol{X}_{i})^2}\mathcal{I}\{Z_{i}(1)>n/k\}-\frac{1}{k}\sum_{i=1}^{n}h^{m}_{ni}\frac{D_{i}}{\Pi(\boldsymbol{X}_{i})^2}\mathcal{I}\{Z_{i}(1)>n/k\}\Bigg|=o_{p}(1),$$ by $$\frac{1}{k}\sum_{i=1}^{n}\frac{D_{i}}{\Pi(\boldsymbol{X}_{i})^2}\mathcal{I}\{Z_{i}(1)>n/k\}=O_{p}(1)$$ after tedious calculation on the basis of \eqref{keypqr}.
Thus, by the condition that $B_{01}(n/k)\to 0$ and \eqref{keypqr}, we obtain that 	\begin{equation*}
	\begin{aligned}
		\widehat{I}_{n1}&= \frac{1}{k}\sum_{i=1}^{n}\Bigg(\frac{\suit{\frac{k}{n}Z_{i}(1)}^{\gamma_{1-}}-1}{\gamma_{1-}}\Bigg)^2\times\frac{D_{i}}{\Pi(\boldsymbol{X}_{i})^2}\mathcal{I}\suit{Z_{i}(1)>\frac{n}{k}}+o_{p}(1).\\
	\end{aligned}
\end{equation*}
Hence, we obtain that $$\widehat{I}_{n1}\stackrel{P}\rightarrow \widetilde{I}_{1}$$ by law of large numbers, which is analogous to the proof in \eqref{eq:LLN2.2}.

For $\widehat{I}_{n2}$, by Lemma \ref{lemma:zhang} and \eqref{eq:LLN1}, we have that \begin{equation*}
	\begin{aligned}
		|\widehat{I}_{n2}|&\leq \frac{1}{ck}\sum_{i=1}^{n}\frac{(\log(Q_{Y(1)}(1-k/n))-\log(\widehat{Q}_{Y(1)}(1-k/n)))^2}{q^2_{01}(n/k)}\\
		&\quad\times\frac{D_{i}}{\Pi(\boldsymbol{X}_{i})}\mathcal{I}\{Y_{i}>Q_{Y(1)}(1-k/n)\}\\
		&=o_{p}(1).
	\end{aligned}
\end{equation*}

For $\widehat{I}_{n3}$, by Lemma \ref{lemma:zhang} and the proof in $G_{n2}^{(2)}$, we have that \begin{equation*}
	\begin{aligned}
		|\widehat{I}_{n3}|&\leq \frac{2}{ck}\sum_{i=1}^{n}\frac{(\log(Y_{i})-\log(Q_{Y(1)}(1-k/n)))}{q_{01}(n/k)}\frac{D_{i}}{\Pi(\boldsymbol{X}_{i})}\mathcal{I}\{Y_{i}>Q_{Y(1)}(1-k/n)\}\\
		&\quad\times O_{p}(k^{-1/2})=O_{p}(k^{-1/2})=o_{p}(1).
	\end{aligned}
\end{equation*}

For $\widehat{I}_{n4}$, by Lemma G.4 in \citet{Deuber}, we obtain that \begin{equation*}
	\begin{aligned}
		|\widehat{I}_{n4}|&\leq \frac{1}{k|q^2_{01}(n/k)|}\sup_{\boldsymbol{x}\in\mathcal{X}}\Bigg|\frac{1}{\widehat{\Pi}(\boldsymbol{x})}\Bigg|\sum_{i=1}^{n}\big|\log(Q_{Y(1)}(1-k/n))-\log(\widehat{Q}_{Y(1)}(1-k/n))\big|^2\\
		&\quad\times\frac{D_{i}}{\widehat{\Pi}(\boldsymbol{X}_{i})}\Bigg|\suit{\mathcal{I}\{Y_{i}>\widehat{Q}_{Y(1)}(1-k/n)\}-\mathcal{I}\{Y_{i}>Q_{Y(1)}(1-k/n)\}}\Bigg|=o_{p}(1).
	\end{aligned}
\end{equation*}

For $\widehat{I}_{n5}$, by the proof in $\widehat{I}_{n1}$-$\widehat{I}_{n3}$ and Assumption (d1), we obtain that  \begin{equation*}
	\begin{aligned}
		|\widehat{I}_{n5}|&\leq \frac{1}{k|q^2_{01}(n/k)|}\Bigg|\sum_{i=1}^{n}(\log(Y_{i})-\log(\widehat{Q}_{Y(1)}(1-k/n)))^2\\
		&\quad\times\frac{D_{i}}{\Pi(\boldsymbol{X}_{i})^2}\suit{\frac{\Pi(\boldsymbol{X}_{i})^2}{\widehat{\Pi}(\boldsymbol{X}_{i})^2}-1}\mathcal{I}\{Y_{i}>Q_{Y(1)}(1-k/n)\}\Bigg|\\
		&\leq \sup_{\boldsymbol{x}\in\mathcal{X}}\Bigg|\frac{\Pi(\boldsymbol{x})^2}{\widehat{\Pi}(\boldsymbol{x})^2}-1\Bigg|(\widehat{I}_{n1}+\widehat{I}_{n2}+|\widehat{I}_{n3}|)\\
		&=o_{p}(1).
	\end{aligned}
\end{equation*}

For $(iii)$, we have that $$\widehat{J}_{1}=\widehat{J}_{n1}+\widehat{J}_{n2}+\widehat{J}_{n3}+\widehat{J}_{n4}+\widehat{J}_{n5}+\widehat{J}_{n6},$$
where \begin{equation*}
	\begin{aligned}
		&\widehat{J}_{n1}=\frac{1}{kq_{01}^3(n/k)}\sum_{i=1}^{n}(\log(Y_{i})-\log(Q_{Y(1)}(1-k/n)))^3\frac{D_{i}}{\Pi(\boldsymbol{X}_{i})^2}\mathcal{I}\{Y_{i}>Q_{Y(1)}(1-k/n)\},\\	
		&\widehat{J}_{n2}=\frac{1}{kq_{01}^3(n/k)}\sum_{i=1}^{n}(\log(Q_{Y(1)}(1-k/n))-\log(\widehat{Q}_{Y(1)}(1-k/n)))^3\\
		&\quad\times\frac{D_{i}}{\Pi(\boldsymbol{X}_{i})^2}\mathcal{I}\{Y_{i}>Q_{Y(1)}(1-k/n)\}\\				&\widehat{J}_{n3}=\frac{3}{kq_{01}^3(n/k)}\sum_{i=1}^{n}(\log(Y_{i})-\log(Q_{Y(1)}(1-k/n)))^2\\
		&\quad\times(\log(Q_{Y(1)}(1-k/n))-\log(\widehat{Q}_{Y(1)}(1-k/n)))\times\frac{D_{i}}{\Pi(\boldsymbol{X}_{i})^2}\mathcal{I}\{Y_{i}>Q_{Y(1)}(1-k/n)\},\\
		&\widehat{J}_{n4}=\frac{3}{kq_{01}^3(n/k)}\sum_{i=1}^{n}(\log(Y_{i})-\log(Q_{Y(1)}(1-k/n)))\\
		&\quad\times(\log(Q_{Y(1)}(1-k/n))-\log(\widehat{Q}_{Y(1)}(1-k/n)))^2\times\frac{D_{i}}{\Pi(\boldsymbol{X}_{i})^2}\mathcal{I}\{Y_{i}>Q_{Y(1)}(1-k/n)\},\\
		&\widehat{J}_{n5}=\frac{1}{kq_{01}^3(n/k)}\sum_{i=1}^{n}(\log(Y_{i})-\log(\widehat{Q}_{Y(1)}(1-k/n)))^3\\
		&\quad\times\frac{D_{i}}{\widehat{\Pi}(\boldsymbol{X}_{i})^2}\suit{\mathcal{I}\{Y_{i}>\widehat{Q}_{Y(1)}(1-k/n)\}-\mathcal{I}\{Y_{i}>Q_{Y(1)}(1-k/n)\}},	\\			&\widehat{J}_{n6}=\frac{1}{kq_{01}^3(n/k)}\sum_{i=1}^{n}(\log(Y_{i})-\log(\widehat{Q}_{Y(1)}(1-k/n)))^3D_{i}\mathcal{I}\{Y_{i}>Q_{Y(1)}(1-k/n)\}\\
		&\quad\times\suit{\frac{1}{\widehat{\Pi}(\boldsymbol{X}_{i})^2}-\frac{1}{\Pi(\boldsymbol{X}_{i})^2}}.
	\end{aligned}
\end{equation*}
For $\widehat{J}_{n1}$, we have that $$\widehat{J}_{n1}=\frac{1}{kq_{01}^3(n/k)}\sum_{i=1}^{n}(\log(U_{1}(Z_{i}(1)))-\log(U_{1}(n/k)))^3\frac{D_{i}}{\Pi(\boldsymbol{X}_{i})^2}\mathcal{I}\{Z_{i}(1)>n/k\}.$$

Similar to the proof in $\widehat{I}_{n1}$, by the condition that $B_{01}(n/k)\to 0$ and \eqref{keypqr}, we have that 	\begin{equation*}
	\begin{aligned}
		\widehat{J}_{n1}&= \frac{1}{k}\sum_{i=1}^{n}\Bigg(\frac{\suit{\frac{k}{n}Z_{i}(1)}^{\gamma_{1-}}-1}{\gamma_{1-}}\Bigg)^3\times\frac{D_{i}}{\Pi(\boldsymbol{X}_{i})^2}\mathcal{I}\suit{Z_{i}(1)>\frac{n}{k}}+o_{p}(1).\\
	\end{aligned}
\end{equation*}
Analogous to the proof in \eqref{eq:LLN2.2}, we have that $$\widehat{J}_{n1}\stackrel{P}\rightarrow \widetilde{J}_{1}$$ by law of large numbers.

For $\widehat{J}_{n2}$, by Lemma \ref{lemma:zhang} and \eqref{eq:LLN1}, we have that $|\widehat{J}_{n2}|\leq\frac{1}{c}\times O_p(k^{-3/2})=o_{p}(1).$ 

For $\widehat{J}_{n3}$, by Lemma \ref{lemma:zhang} and the proof in $G_{n2}^{(2)}$, we have that \begin{equation*}
	\begin{aligned}
		|\widehat{J}_{n3}|&\leq \frac{3}{ck}\sum_{i=1}^{n}\frac{(\log(Y_{i})-\log(Q_{Y(1)}(1-k/n)))^2}{q^2_{01}(n/k)}\frac{D_{i}}{\Pi(\boldsymbol{X}_{i})}\mathcal{I}\{Y_{i}>Q_{Y(1)}(1-k/n)\}\\
		&\quad\times O_{p}(k^{-1/2})=O_{p}(k^{-1/2})=o_{p}(1).
	\end{aligned}
\end{equation*}

For $\widehat{J}_{n4}$, by Lemma \ref{lemma:zhang} and the derivation in $M_{n1}^{(1)}$, we have that \begin{equation*}
	\begin{aligned}
		|\widehat{J}_{n4}|&\leq \frac{3}{ck}\sum_{i=1}^{n}\frac{(\log(Y_{i})-\log(Q_{Y(1)}(1-k/n)))}{|q_{01}(n/k)|}\frac{D_{i}}{\Pi(\boldsymbol{X}_{i})}\mathcal{I}\{Y_{i}>Q_{Y(1)}(1-k/n)\}\times O_{p}(k^{-1})\\
		&=o_{p}(1).
	\end{aligned}
\end{equation*}

For $\widehat{J}_{n5}$, by Lemma G.4 in \citet{Deuber}, we obtain that \begin{equation*}
	\begin{aligned}
		|\widehat{J}_{n5}|&\leq \frac{1}{k|q^3_{01}(n/k)|}\sup_{\boldsymbol{x}\in\mathcal{X}}\Bigg|\frac{1}{\widehat{\Pi}(\boldsymbol{x})}\Bigg|\sum_{i=1}^{n}\big|\log(Q_{Y(1)}(1-k/n))-\log(\widehat{Q}_{Y(1)}(1-k/n))\big|^3\\
		&\quad\times\frac{D_{i}}{\widehat{\Pi}(\boldsymbol{X}_{i})}\Bigg|\suit{\mathcal{I}\{Y_{i}>\widehat{Q}_{Y(1)}(1-k/n)\}-\mathcal{I}\{Y_{i}>Q_{Y(1)}(1-k/n)\}}\Bigg|=o_{p}(1).
	\end{aligned}
\end{equation*}

For $\widehat{J}_{n6}$, by the proofs in $\widehat{J}_{n1}$-$\widehat{J}_{n4}$ and Assumption (d1), we obtain that  \begin{equation*}
	\begin{aligned}
		|\widehat{J}_{n6}|&\leq \frac{1}{k|q^3_{01}(n/k)|}\Bigg|\sum_{i=1}^{n}(\log(Y_{i})-\log(\widehat{Q}_{Y(1)}(1-k/n)))^3\\
		&\quad\times\frac{D_{i}}{\Pi(\boldsymbol{X}_{i})^2}\suit{\frac{\Pi(\boldsymbol{X}_{i})^2}{\widehat{\Pi}(\boldsymbol{X}_{i})^2}-1}\mathcal{I}\{Y_{i}>Q_{Y(1)}(1-k/n)\}\Bigg|\\
		&\leq \sup_{\boldsymbol{x}\in\mathcal{X}}\Bigg|\frac{\Pi(\boldsymbol{x})^2}{\widehat{\Pi}(\boldsymbol{x})^2}-1\Bigg|(\widehat{J}_{n1}+|\widehat{J}_{n2}|+|\widehat{J}_{n3}|+\widehat{J}_{n4})\\
		&=o_{p}(1).
	\end{aligned}
\end{equation*}

For $(iv)$, we have that $$\widehat{K}_{1}=\widehat{K}_{n1}+\widehat{K}_{n2}+\widehat{K}_{n3}+\widehat{K}_{n4}+\widehat{K}_{n5}+\widehat{K}_{n6}+\widehat{K}_{n7},$$
where 
\begin{equation*}
	\begin{aligned}
		&\widehat{K}_{n1}=\frac{1}{kq_{01}^4(n/k)}\sum_{i=1}^{n}(\log(Y_{i})-\log(Q_{Y(1)}(1-k/n)))^4\frac{D_{i}}{\Pi(\boldsymbol{X}_{i})^2}\mathcal{I}\{Y_{i}>Q_{Y(1)}(1-k/n)\},\\	
		&\widehat{K}_{n2}=\frac{1}{kq_{01}^4(n/k)}\sum_{i=1}^{n}(\log(Q_{Y(1)}(1-k/n))-\log(\widehat{Q}_{Y(1)}(1-k/n)))^4\\
		&\quad\times\frac{D_{i}}{\Pi(\boldsymbol{X}_{i})^2}\mathcal{I}\{Y_{i}>Q_{Y(1)}(1-k/n)\}\\				&\widehat{K}_{n3}=\frac{4}{kq_{01}^4(n/k)}\sum_{i=1}^{n}(\log(Y_{i})-\log(Q_{Y(1)}(1-k/n)))^3\\
		&\quad\times(\log(Q_{Y(1)}(1-k/n))-\log(\widehat{Q}_{Y(1)}(1-k/n)))\times\frac{D_{i}}{\Pi(\boldsymbol{X}_{i})^2}\mathcal{I}\{Y_{i}>Q_{Y(1)}(1-k/n)\},\\
		&\widehat{K}_{n4}=\frac{6}{kq_{01}^4(n/k)}\sum_{i=1}^{n}(\log(Y_{i})-\log(Q_{Y(1)}(1-k/n)))^2\\
		&\quad\times(\log(Q_{Y(1)}(1-k/n))-\log(\widehat{Q}_{Y(1)}(1-k/n)))^2\times\frac{D_{i}}{\Pi(\boldsymbol{X}_{i})^2}\mathcal{I}\{Y_{i}>Q_{Y(1)}(1-k/n)\},\\
		&\widehat{K}_{n5}=\frac{4}{kq_{01}^4(n/k)}\sum_{i=1}^{n}(\log(Y_{i})-\log(Q_{Y(1)}(1-k/n)))\\
		&\quad\times(\log(Q_{Y(1)}(1-k/n))-\log(\widehat{Q}_{Y(1)}(1-k/n)))^3\times\frac{D_{i}}{\Pi(\boldsymbol{X}_{i})^2}\mathcal{I}\{Y_{i}>Q_{Y(1)}(1-k/n)\},\\
		&\widehat{K}_{n6}=\frac{1}{kq_{01}^4(n/k)}\sum_{i=1}^{n}(\log(Y_{i})-\log(\widehat{Q}_{Y(1)}(1-k/n)))^4\\
		&\quad\times\frac{D_{i}}{\widehat{\Pi}(\boldsymbol{X}_{i})^2}\suit{\mathcal{I}\{Y_{i}>\widehat{Q}_{Y(1)}(1-k/n)\}-\mathcal{I}\{Y_{i}>Q_{Y(1)}(1-k/n)\}},	\\			&\widehat{K}_{n7}=\frac{1}{kq_{01}^4(n/k)}\sum_{i=1}^{n}(\log(Y_{i})-\log(\widehat{Q}_{Y(1)}(1-k/n)))^4D_{i}\\
		&\quad\times\mathcal{I}\{Y_{i}>Q_{Y(1)}(1-k/n)\}\suit{\frac{1}{\widehat{\Pi}(\boldsymbol{X}_{i})^2}-\frac{1}{\Pi(\boldsymbol{X}_{i})^2}}.
	\end{aligned}
\end{equation*}

For $\widehat{K}_{n1}$, we have that $$\widehat{K}_{n1}=\frac{1}{kq_{01}^4(n/k)}\sum_{i=1}^{n}(\log(U_{1}(Z_{i}(1)))-\log(U_{1}(n/k)))^4\frac{D_{i}}{\Pi(\boldsymbol{X}_{i})^2}\mathcal{I}\{Z_{i}(1)>n/k\}.$$
Similar to the proof in $\widehat{I}_{n1}$, by the condition that $B_{01}(n/k)\to 0$ and \eqref{keypqr}, we have that 	\begin{equation*}
	\begin{aligned}
		\widehat{K}_{n1}&= \frac{1}{k}\sum_{i=1}^{n}\Bigg(\frac{\suit{\frac{k}{n}Z_{i}(1)}^{\gamma_{1-}}-1}{\gamma_{1-}}\Bigg)^4\times\frac{D_{i}}{\Pi(\boldsymbol{X}_{i})^2}\mathcal{I}\suit{Z_{i}(1)>\frac{n}{k}}+o_{p}(1).\\
	\end{aligned}
\end{equation*}
Then, we can obtain that $$\widehat{K}_{n1}\stackrel{P}\rightarrow \widetilde{K}_{1}.$$%

For $\widehat{K}_{n2}$, by Lemma \ref{lemma:zhang} and \eqref{eq:LLN1}, we have that $|\widehat{K}_{n2}|\leq\frac{1}{c}\times O_p(k^{-2})=o_{p}(1).$

For $\widehat{K}_{n3}$, by Lemma \ref{lemma:zhang} and the derivation in $\widehat{J}_{n1}$, we have that \begin{equation*}
	\begin{aligned}
		|\widehat{K}_{n3}|&\leq \frac{4}{ck}\sum_{i=1}^{n}\frac{(\log(Y_{i})-\log(Q_{Y(1)}(1-k/n)))^3}{q^3_{01}(n/k)}\frac{D_{i}}{\Pi(\boldsymbol{X}_{i})}\mathcal{I}\{Y_{i}>Q_{Y(1)}(1-k/n)\}\\
		&\quad\times O_{p}(k^{-1/2})=o_{p}(1).
	\end{aligned}
\end{equation*}

For $\widehat{K}_{n4}$, by Lemma \ref{lemma:zhang} and the derivation in $G_{n2}^{(2)}$, we have that \begin{equation*}
	\begin{aligned}
		|\widehat{K}_{n4}|&\leq \frac{6}{ck}\sum_{i=1}^{n}\frac{(\log(Y_{i})-\log(Q_{Y(1)}(1-k/n)))^2}{q^2_{01}(n/k)}\frac{D_{i}}{\Pi(\boldsymbol{X}_{i})}\mathcal{I}\{Y_{i}>Q_{Y(1)}(1-k/n)\}\\
		&\quad\times O_{p}(k^{-1})=o_{p}(1).
	\end{aligned}
\end{equation*}

For $\widehat{K}_{n5}$, by Lemma \ref{lemma:zhang} and the derivation in $M_{n1}^{(1)}$, we have that \begin{equation*}
	\begin{aligned}
		|\widehat{K}_{n5}|&\leq \frac{4}{ck}\sum_{i=1}^{n}\frac{(\log(Y_{i})-\log(Q_{Y(1)}(1-k/n)))}{q_{01}(n/k)}\frac{D_{i}}{\Pi(\boldsymbol{X}_{i})}\mathcal{I}\{Y_{i}>Q_{Y(1)}(1-k/n)\}\\
		&\quad\times O_{p}(k^{-3/2})=o_{p}(1).
	\end{aligned}
\end{equation*}

For $\widehat{K}_{n6}$, by Lemma G.4 in \citet{Deuber}, we have that \begin{equation*}
	\begin{aligned}
		|\widehat{K}_{n6}|&\leq \frac{1}{k|q^4_{01}(n/k)|}\sup_{\boldsymbol{x}\in\mathcal{X}}\Bigg|\frac{1}{\widehat{\Pi}(\boldsymbol{x})}\Bigg|\sum_{i=1}^{n}\big|\log(Q_{Y(1)}(1-k/n))-\log(\widehat{Q}_{Y(1)}(1-k/n))\big|^4\\
		&\quad\times\frac{D_{i}}{\widehat{\Pi}(\boldsymbol{X}_{i})}\Bigg|\suit{\mathcal{I}\{Y_{i}>\widehat{Q}_{Y(1)}(1-k/n)\}-\mathcal{I}\{Y_{i}>Q_{Y(1)}(1-k/n)\}}\Bigg|=o_{p}(1).
	\end{aligned}
\end{equation*}

For $\widehat{K}_{n7}$, by the proofs in $\widehat{K}_{n1}$-$\widehat{K}_{n5}$ and Assumption (d1), we obtain that  \begin{equation*}
	\begin{aligned}
		|\widehat{K}_{n7}|&\leq \frac{1}{k|q^4_{01}(n/k)|}\Bigg|\sum_{i=1}^{n}(\log(Y_{i})-\log(\widehat{Q}_{Y(1)}(1-k/n)))^4\\
		&\quad\times\frac{D_{i}}{\Pi(\boldsymbol{X}_{i})^2}\suit{\frac{\Pi(\boldsymbol{X}_{i})^2}{\widehat{\Pi}(\boldsymbol{X}_{i})^2}-1}\mathcal{I}\{Y_{i}>Q_{Y(1)}(1-k/n)\}\Bigg|\\
		&\leq \sup_{\boldsymbol{x}\in\mathcal{X}}\Bigg|\frac{\Pi(\boldsymbol{x})^2}{\widehat{\Pi}(\boldsymbol{x})^2}-1\Bigg|(\widehat{K}_{n1}+\widehat{K}_{n2}+|\widehat{K}_{n3}|+\widehat{K}_{n4}+|\widehat{K}_{n5}|)\\
		&=o_{p}(1).
	\end{aligned}
\end{equation*}

Therefore, Theorems \ref{MAIN-theorem:6} and \ref{MAIN-theorem:7} hold.

\section{Additional figures}\label{additional}

\begin{figure}
	
	\centering{
		
		\includegraphics[width=1\textwidth,height=3in]{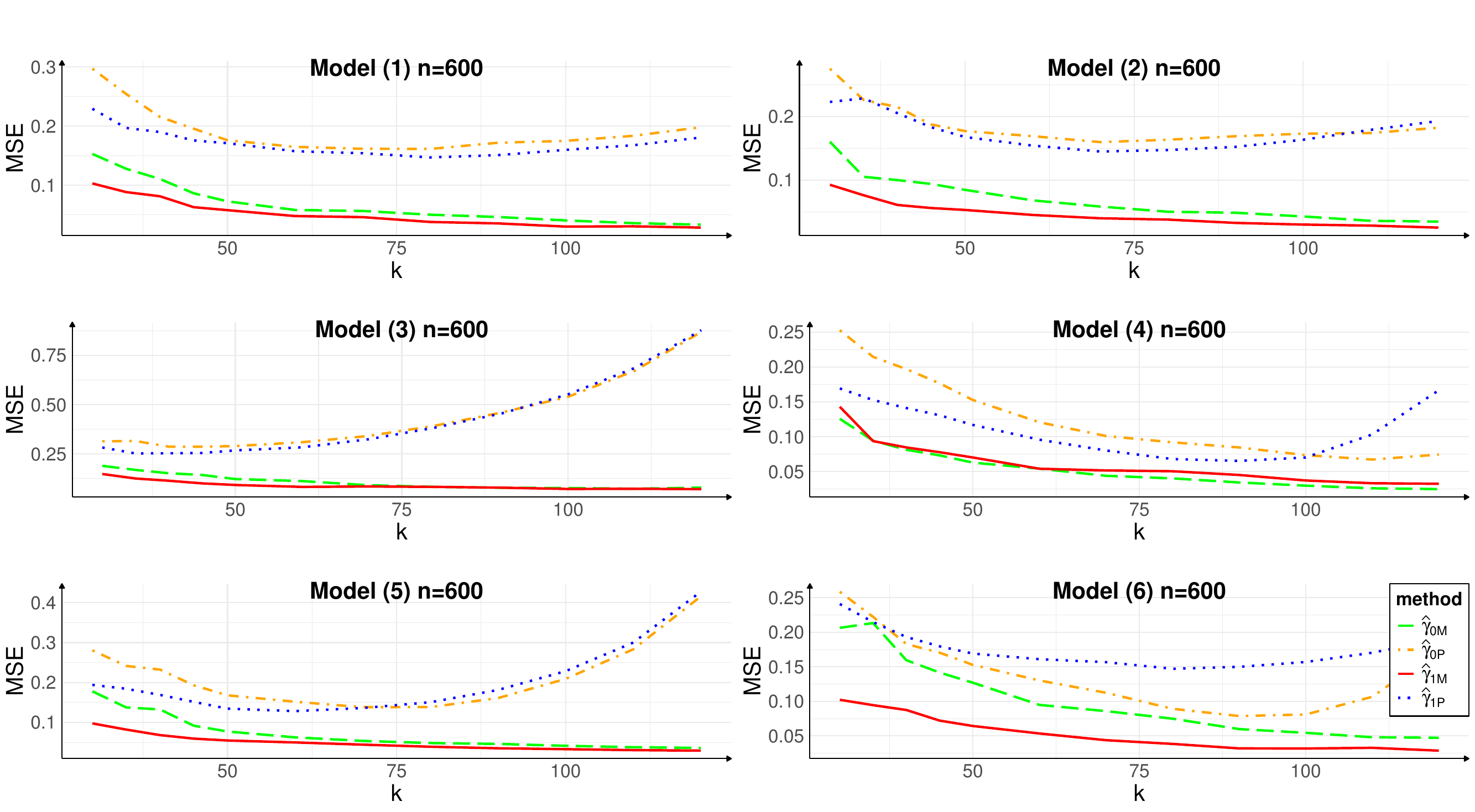}\\
		
	}
	
	\caption{The plots of MSEs of different estimators of $\gamma_{1}$ and $\gamma_{0}$ with $n=600$ in Models (1)-(6). The red solid, blue dotted, green longdash and orange dotdash lines represent the MSEs of $\widehat{\gamma}_{1M}$, $\widehat{\gamma}_{1P}$, $\widehat{\gamma}_{0M}$ and $\widehat{\gamma}_{0P}$, respectively.}
	\label{fig:subfigures n=600gamma}
\end{figure}

\begin{figure}
	
	\centering{
		
		\includegraphics[width=1\textwidth,height=3in]{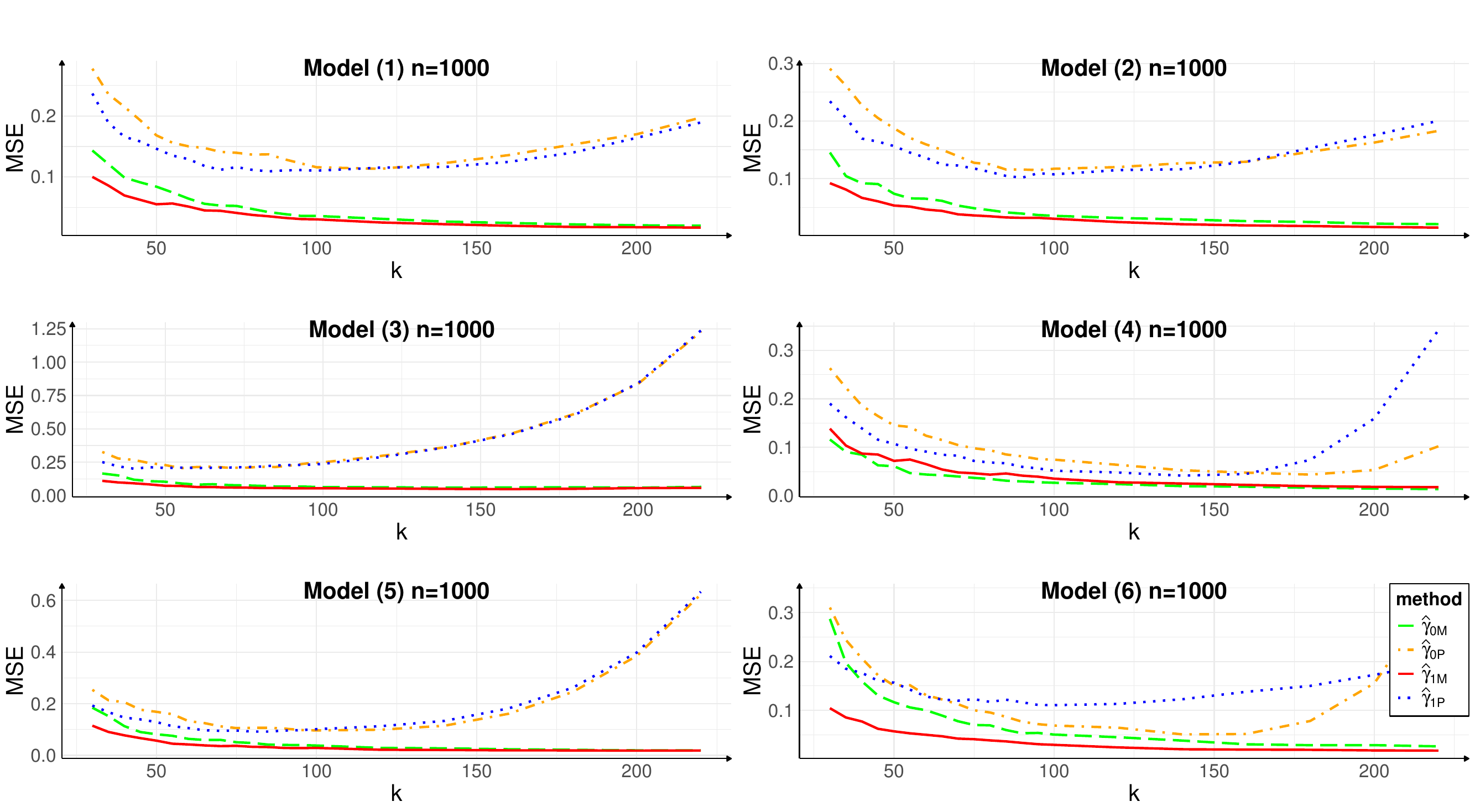}\\
		
	}
	
	\caption{The plots of MSEs of different estimators of $\gamma_{1}$ and $\gamma_{0}$ with $n=1000$ in Models (1)-(6). The red solid, blue dotted, green longdash and orange dotdash lines represent the MSEs of $\widehat{\gamma}_{1M}$, $\widehat{\gamma}_{1P}$, $\widehat{\gamma}_{0M}$ and $\widehat{\gamma}_{0P}$, respectively.}
	\label{fig:subfigures n=1000gamma}
\end{figure}

\begin{figure}
	
	\centering{
		
		\includegraphics[width=1\textwidth]{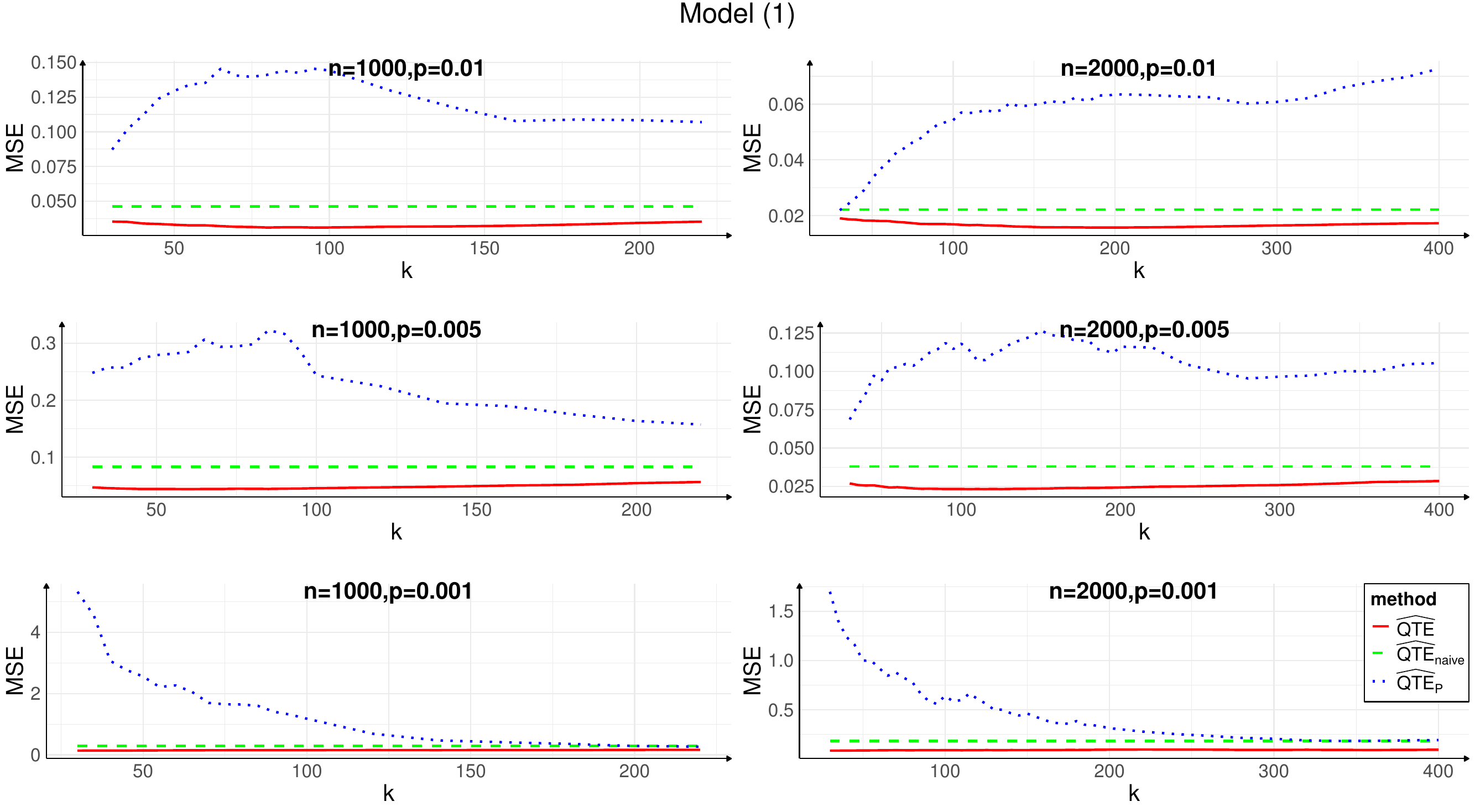}\\
		
	}
	
	\caption{The plots of MSEs of three estimators of $\text{QTE}(1-p)$ in Model (1). The red solid, blue dotted, green dashed lines represent MSEs of $\widehat{\text{QTE}}(1-p)/\text{QTE}(1-p)$, $\widehat{\text{QTE}}_{P}(1-p)/\text{QTE}(1-p)$ and $\widehat{\text{QTE}}_{\text{naive}}(1-p)/\text{QTE}(1-p)$, respectively.}
	\label{fig:subfigures model1}
	
\end{figure}

\begin{figure}
	
	\centering{
		
		\includegraphics[width=1\textwidth]{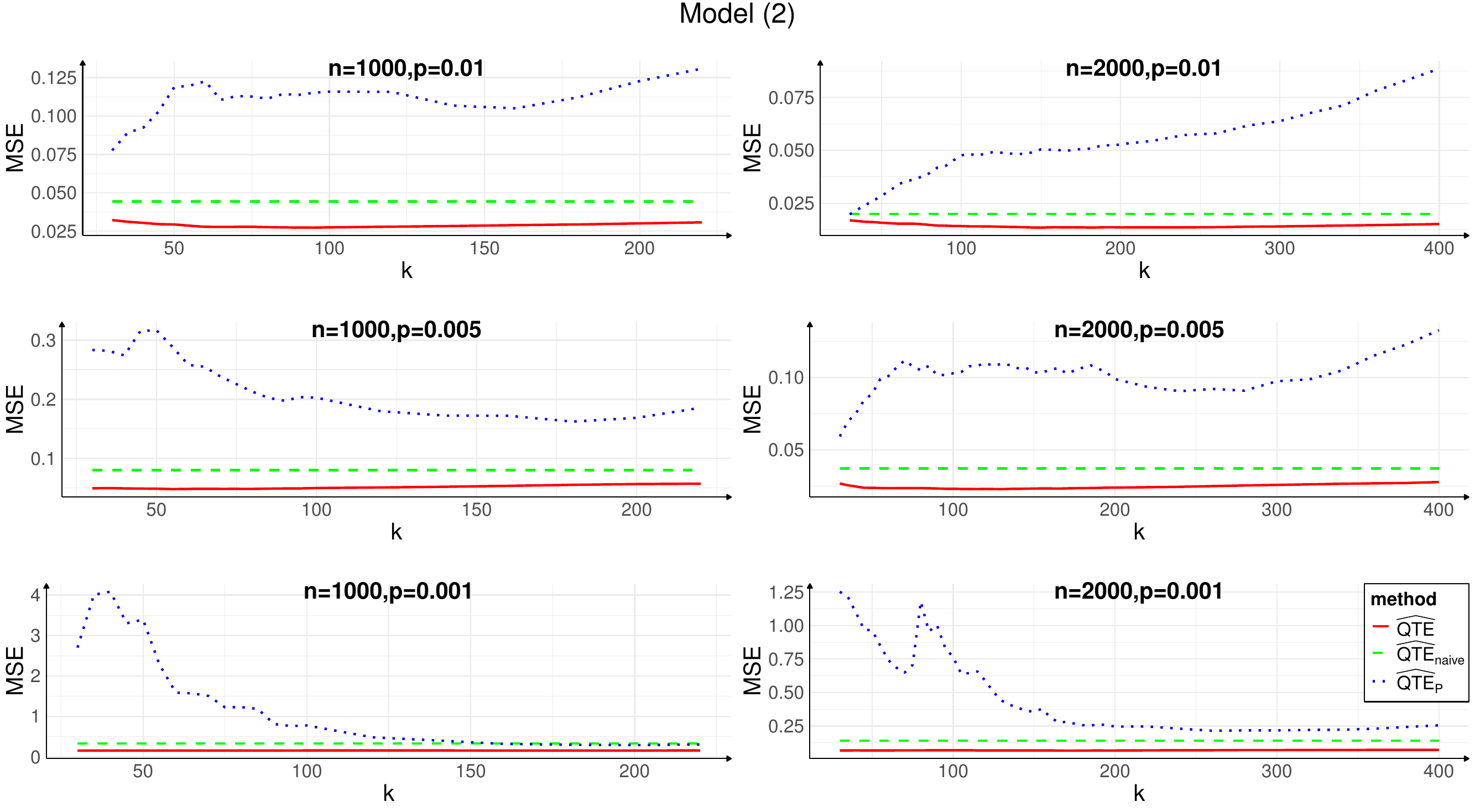}\\
		
	}
	
	\caption{The plots of MSEs of three estimators of $\text{QTE}(1-p)$ in Model (2). The red solid, blue dotted, green dashed lines represent MSEs of $\widehat{\text{QTE}}(1-p)/\text{QTE}(1-p)$, $\widehat{\text{QTE}}_{P}(1-p)/\text{QTE}(1-p)$ and $\widehat{\text{QTE}}_{\text{naive}}(1-p)/\text{QTE}(1-p)$, respectively.}
	\label{fig:subfigures model2}
	
\end{figure}

\begin{figure}
	
	\centering{
		
		\includegraphics[width=1\textwidth]{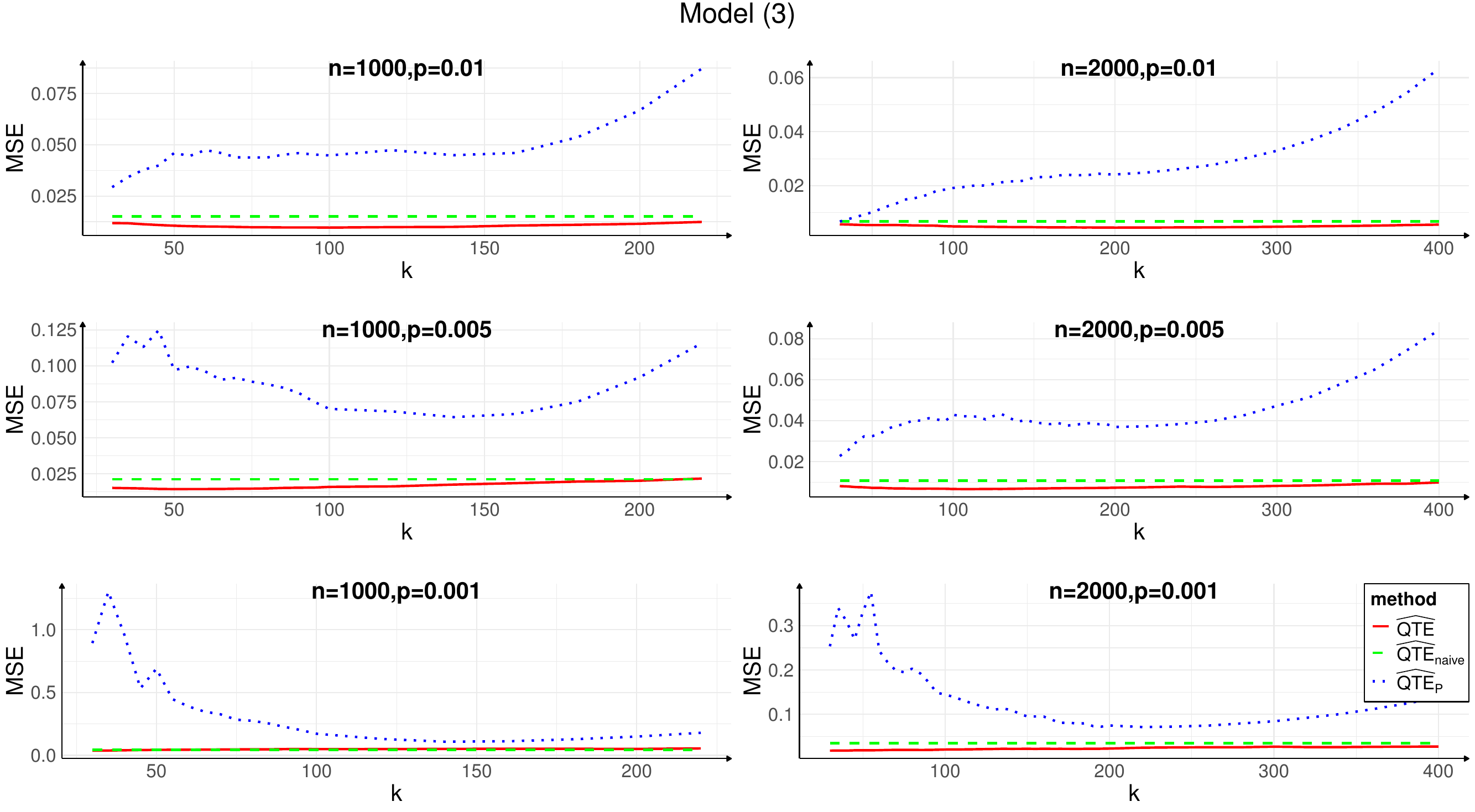}\\
		
	}
	
	\caption{The plots of MSEs of three estimators of $\text{QTE}(1-p)$ in Model (3). The red solid, blue dotted, green dashed lines represent $\text{MSE-qte}$ for $\widehat{\text{QTE}}(1-p)$, $\widehat{\text{QTE}}_{P}(1-p)$ and $\widehat{\text{QTE}}_{\text{naive}}(1-p)$, respectively.}
	\label{fig:subfigures model3}
	
\end{figure}

\begin{figure}
	
	\centering{
		
		\includegraphics[width=1\textwidth]{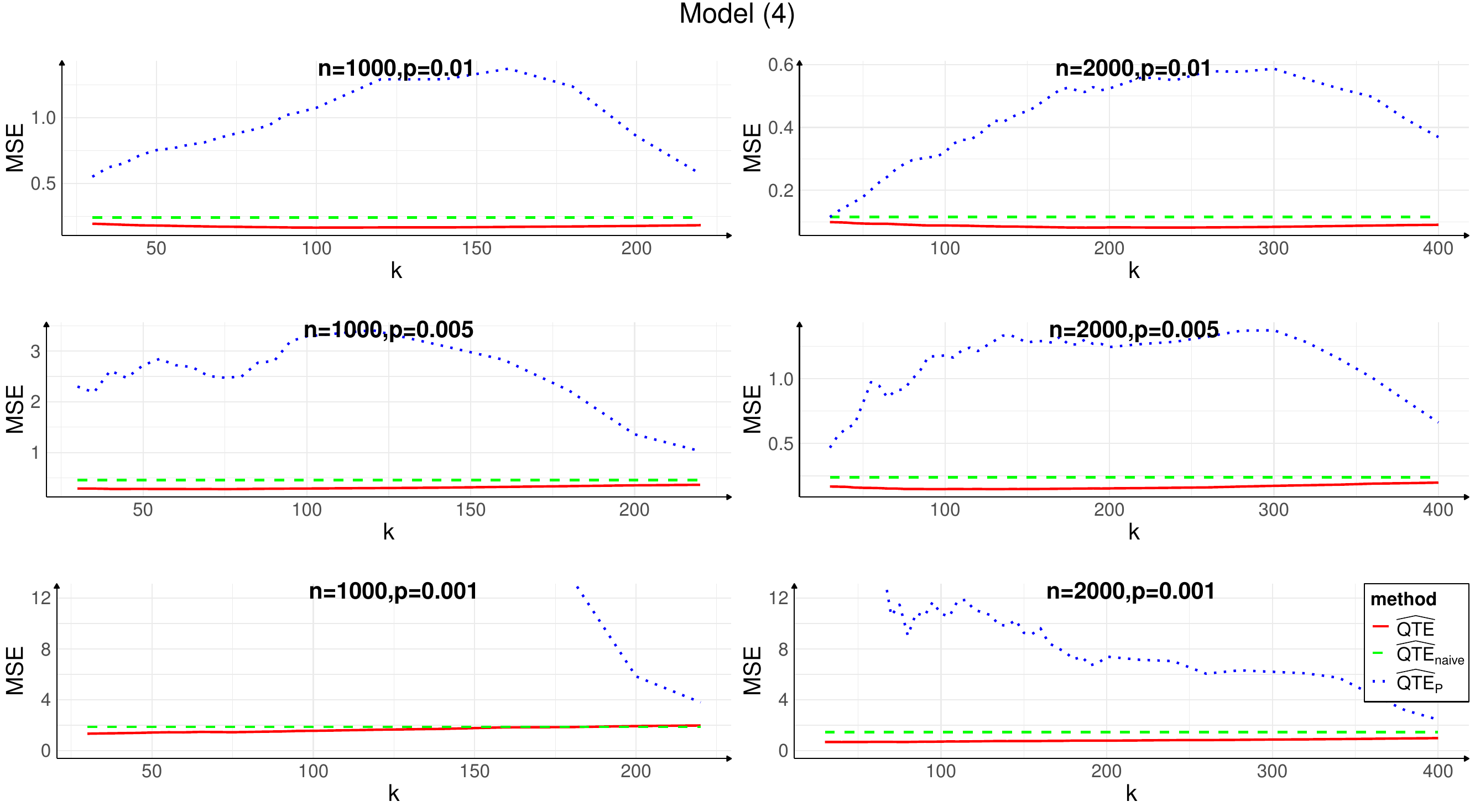}\\
		
	}
	
	\caption{The plots of MSEs of three estimators of $\text{QTE}(1-p)$ in Model (4). The red solid, blue dotted, green dashed lines represent MSEs of $\widehat{\text{QTE}}(1-p)$, $\widehat{\text{QTE}}_{P}(1-p)$ and $\widehat{\text{QTE}}_{\text{naive}}(1-p)$, respectively.}
	\label{fig:subfigures model4}
	
\end{figure}

\begin{figure}
	
	\centering{
		
		\includegraphics[width=1\textwidth]{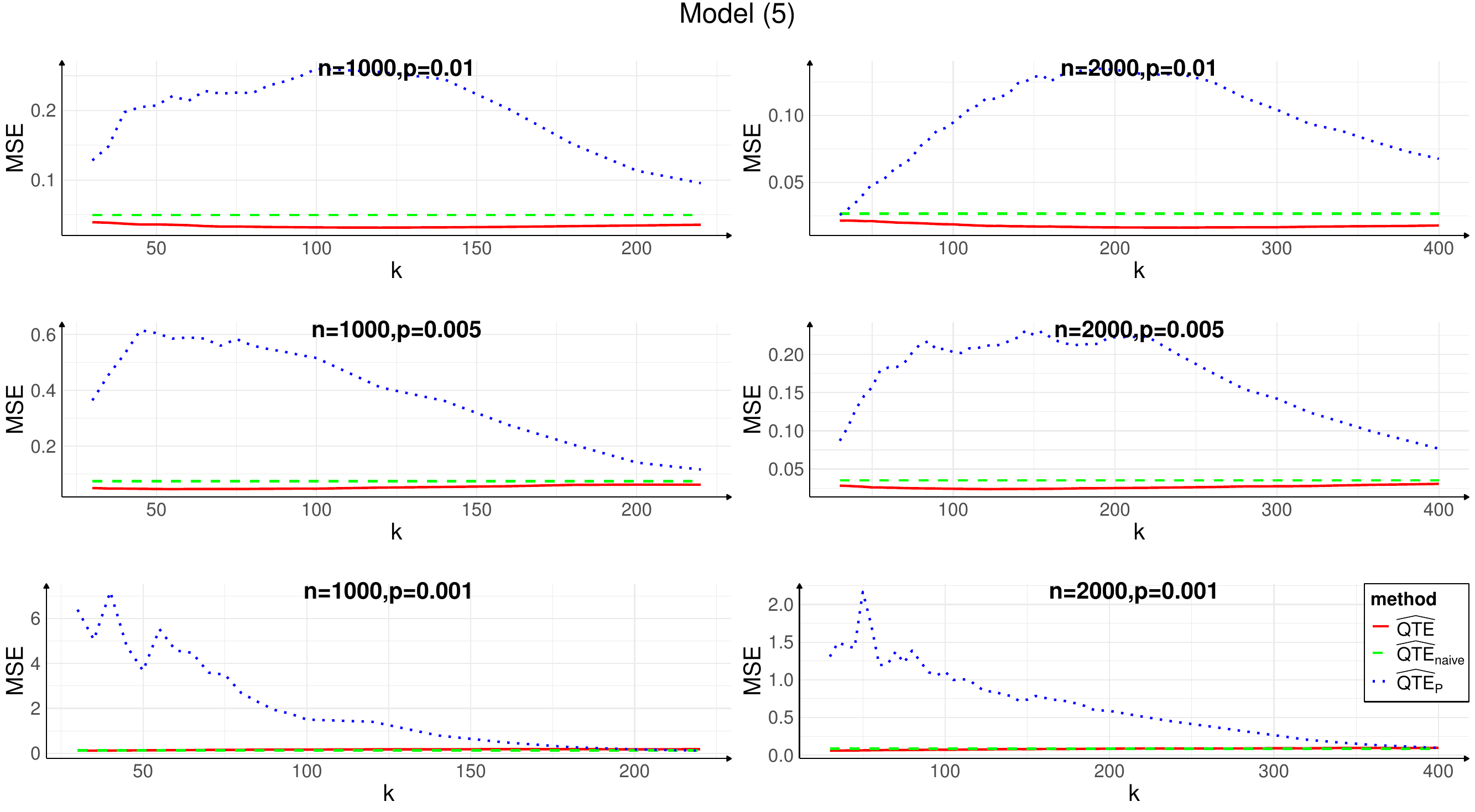}\\
		
	}
	
	\caption{The plots of MSEs of three estimators of $\text{QTE}(1-p)$ in Model (5). The red solid, blue dotted, green dashed lines represent MSEs of $\widehat{\text{QTE}}(1-p)$, $\widehat{\text{QTE}}_{P}(1-p)$ and $\widehat{\text{QTE}}_{\text{naive}}(1-p)$, respectively.}
	\label{fig:subfigures model5}
	
\end{figure}

\begin{figure}
	
	\centering{
		
		\includegraphics[width=1\textwidth]{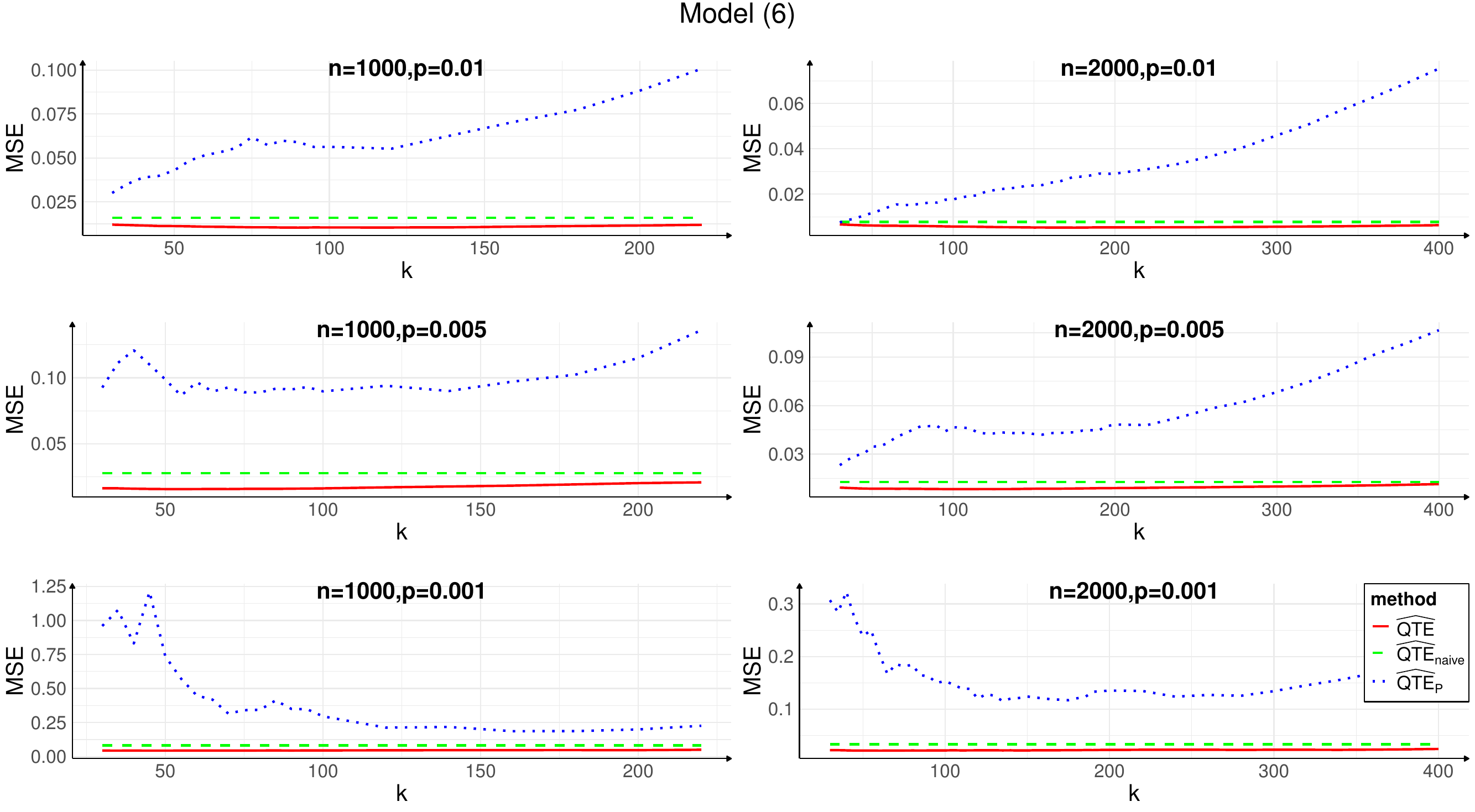}\\
		
	}
	
	\caption{The plots of MSEs of three estimators of $\text{QTE}(1-p)$ in Model (6). The red solid, blue dotted, green dashed lines represent $\text{MSE-qte}$ of $\widehat{\text{QTE}}(1-p)$, $\widehat{\text{QTE}}_{P}(1-p)$ and $\widehat{\text{QTE}}_{\text{naive}}(1-p)$, respectively.}
	\label{fig:subfigures model6}
	
\end{figure}

Figures~\ref{fig:subfigures n=600gamma}-\ref{fig:subfigures n=1000gamma} show the simulation results for the estimation of $\gamma_{1}$ and $\gamma_{0}$ with sample size $n=600,1000$ in Models (1)-(6), respectively. Figures~\ref{fig:subfigures model1}-\ref{fig:subfigures model6} represent the MSEs of different methods for estimating $\text{QTE}(1-p)$ with sample size $n=1000,2000$, and $p=0.01,0.005,0.001$ in Models (1)-(6).

\begin{figure}[!htbp]
	\includegraphics[width=1\textwidth,height=8cm]{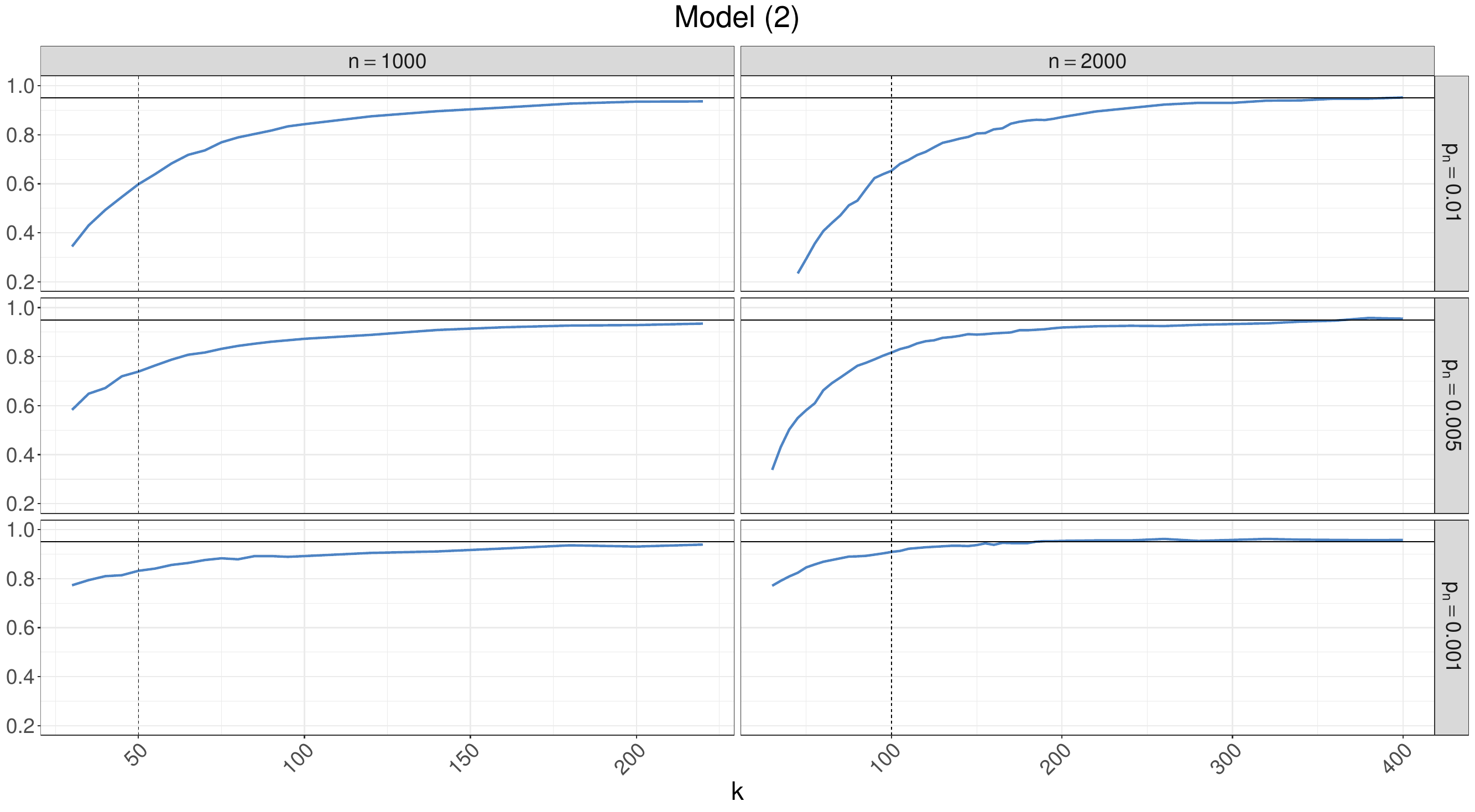}
	\caption{Plots of empirical coverage of CIs for $\widehat{\text{QTE}}(1-p)$ under Model (2). The vertical dashed line indicates that $k=0.05n$.} 
	\label{fig:subfigures model2CI}
\end{figure}

\begin{figure}[!htbp]
	\includegraphics[width=1\textwidth,height=8cm]{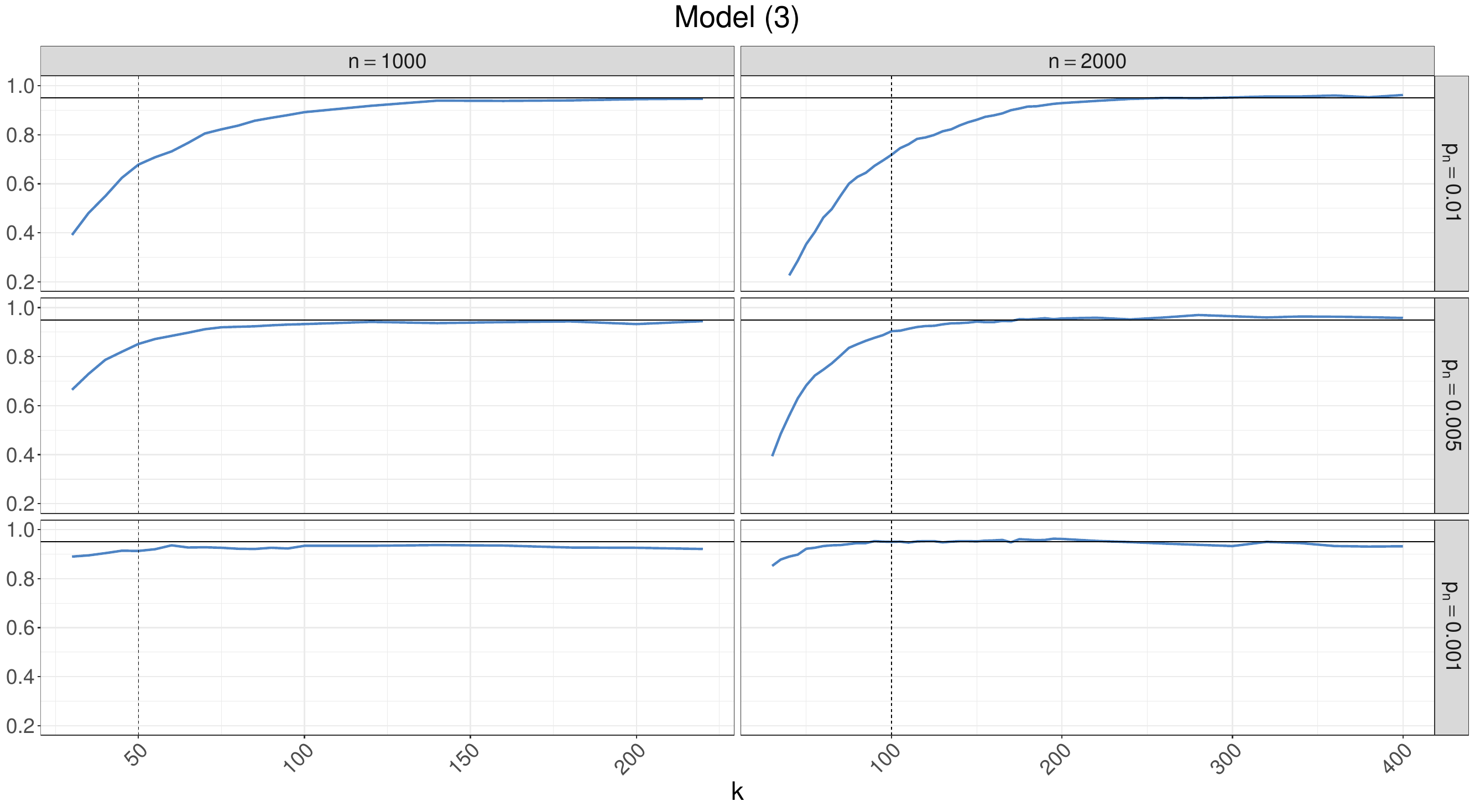}
	\caption{Plots of empirical coverage of CIs for $\widehat{\text{QTE}}(1-p)$ under Model (3). The vertical dashed line indicates that $k=0.05n$.} 
	\label{fig:subfigures model3CI}
\end{figure}

\begin{figure}[!htbp]
	\includegraphics[width=1\textwidth,height=8cm]{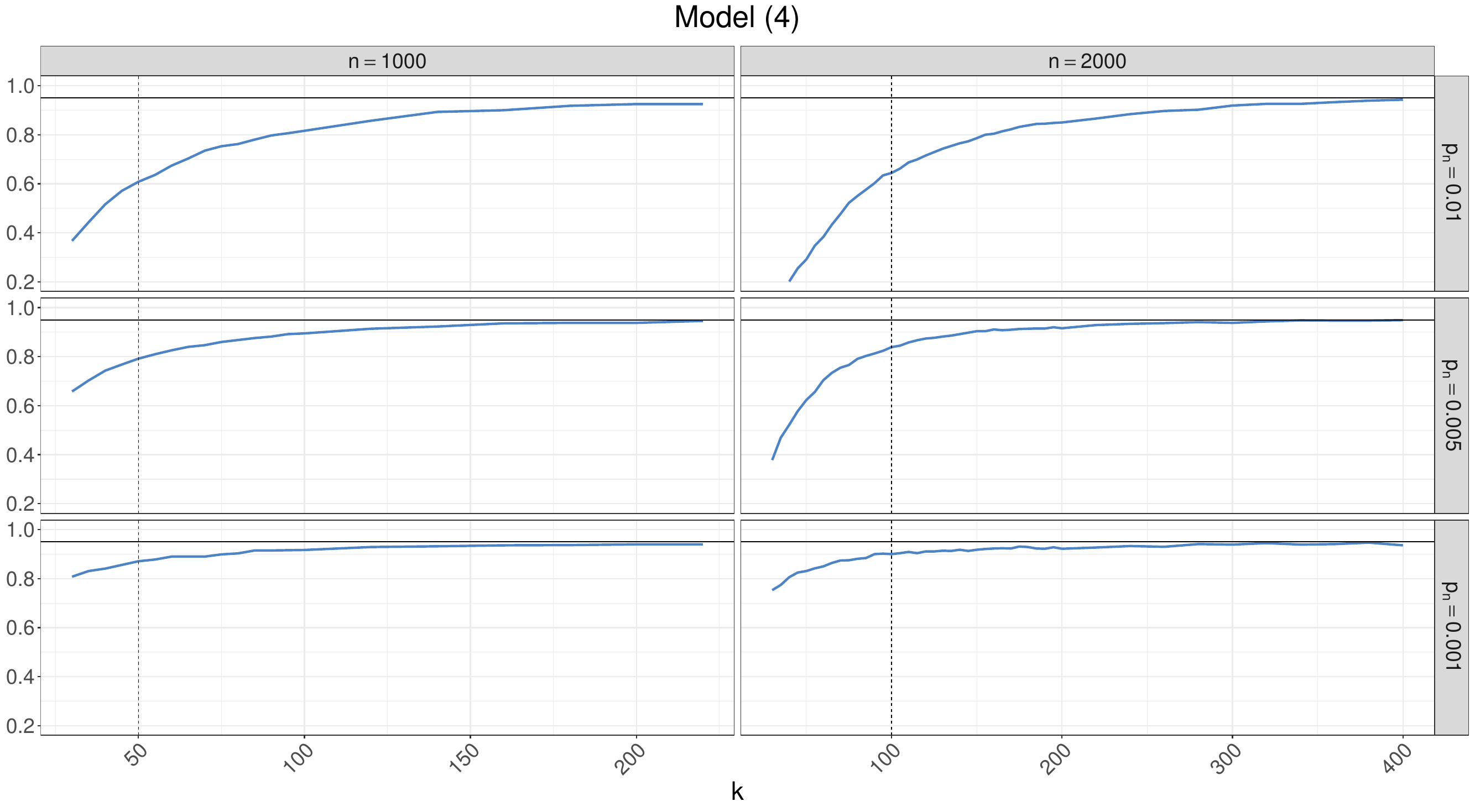}
	\caption{Plots of empirical coverage of CIs for $\widehat{\text{QTE}}(1-p)$ under Model (4). The vertical dashed line indicates that $k=0.05n$.} 
	\label{fig:subfigures model4CI}
\end{figure}

\begin{figure}[!htbp]
	\includegraphics[width=1\textwidth,height=8cm]{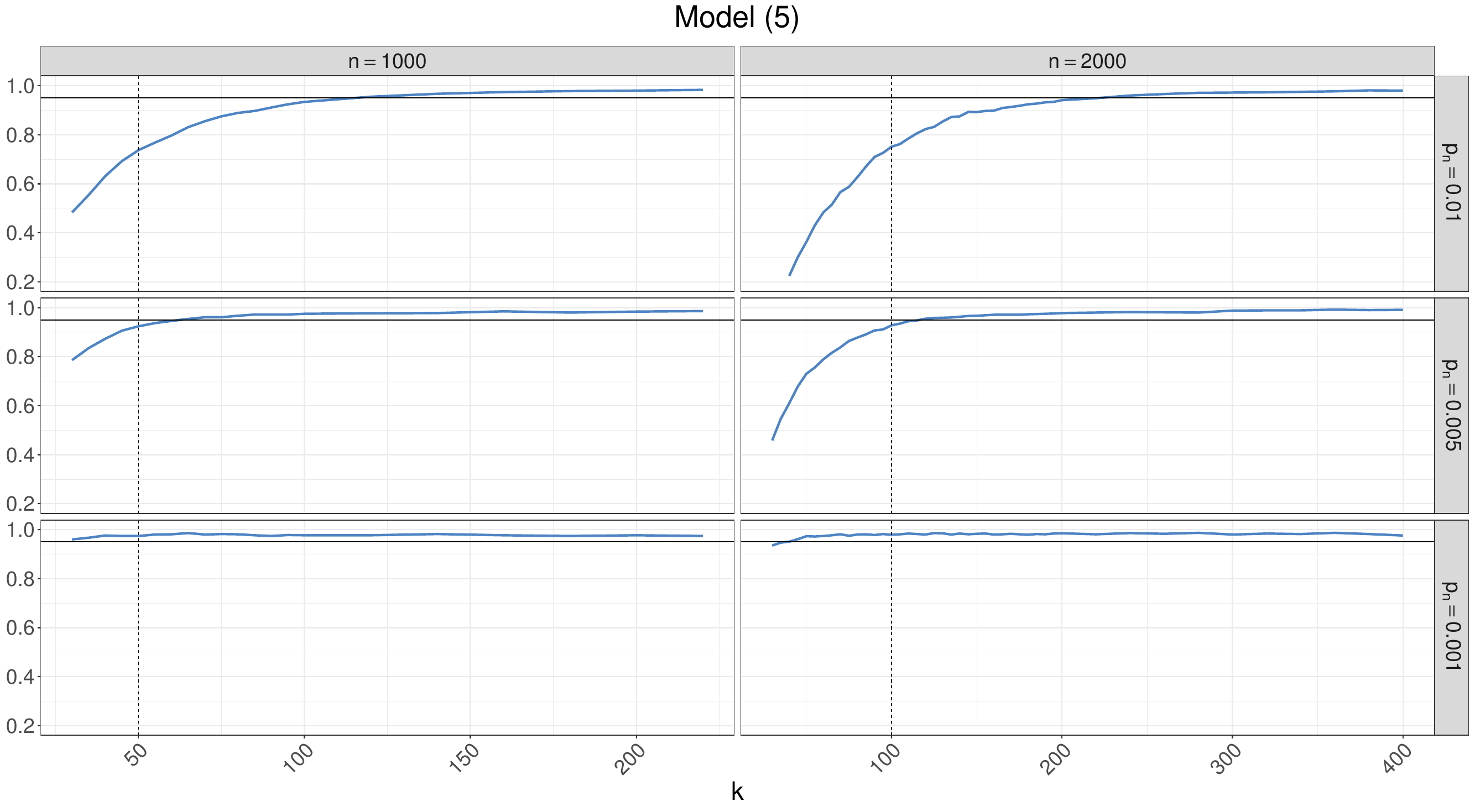}
	\caption{Plots of empirical coverage of CIs for $\widehat{\text{QTE}}(1-p)$ under Model (5). The vertical dashed line indicates that $k=0.05n$.} 
	\label{fig:subfigures model5CI}
\end{figure}

\begin{figure}[!htbp]
	\includegraphics[width=1\textwidth,height=8cm]{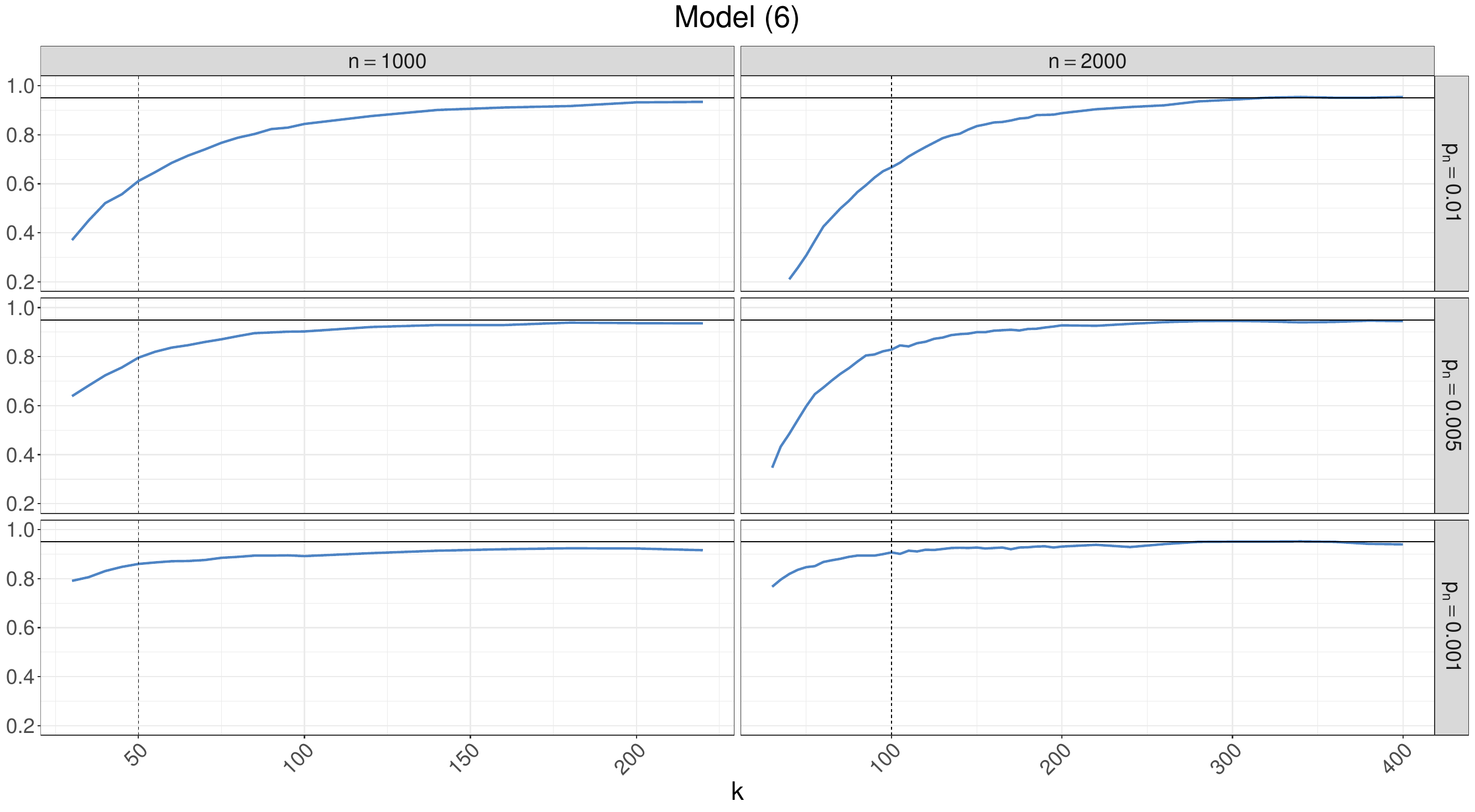}
	\caption{Plots of empirical coverage of CIs for $\widehat{\text{QTE}}(1-p)$ under Model (6). The vertical dashed line indicates that $k=0.05n$.} 
	\label{fig:subfigures model6CI}
\end{figure}

\begin{figure}[!htbp]
	\includegraphics[width=1\textwidth,height=8cm]{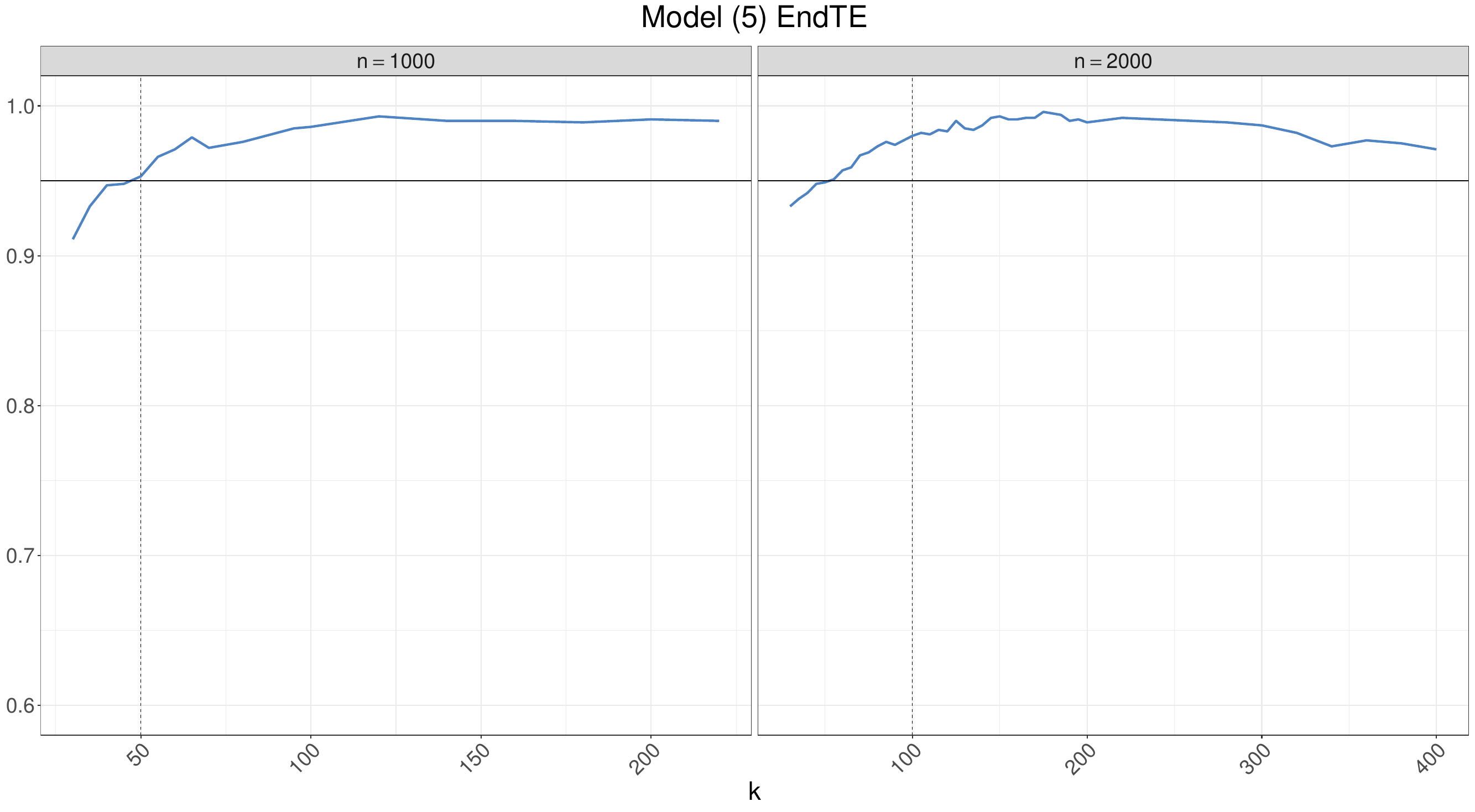}
	\caption{Plots of empirical coverage of CIs for $\widehat{\text{EndTE}}$ under Model (5). The vertical dashed line indicates that $k=0.05n$.} 
	\label{fig:subfigures CImodel5end}
\end{figure}

Figures~\ref{fig:subfigures model2CI}-\ref{fig:subfigures model6CI} and \ref{fig:subfigures CImodel5end} show the empirical coverage probabilities of CIs for $\widehat{\text{QTE}}(1-p)$ across different values of $k$ under Models (2)-(6), and $\widehat{\text{EndTE}}$ under Model (5) with $n=1000,2000$.


\begin{figure}[htbp]
	\centering
	\includegraphics[width=1\textwidth,height=3in]{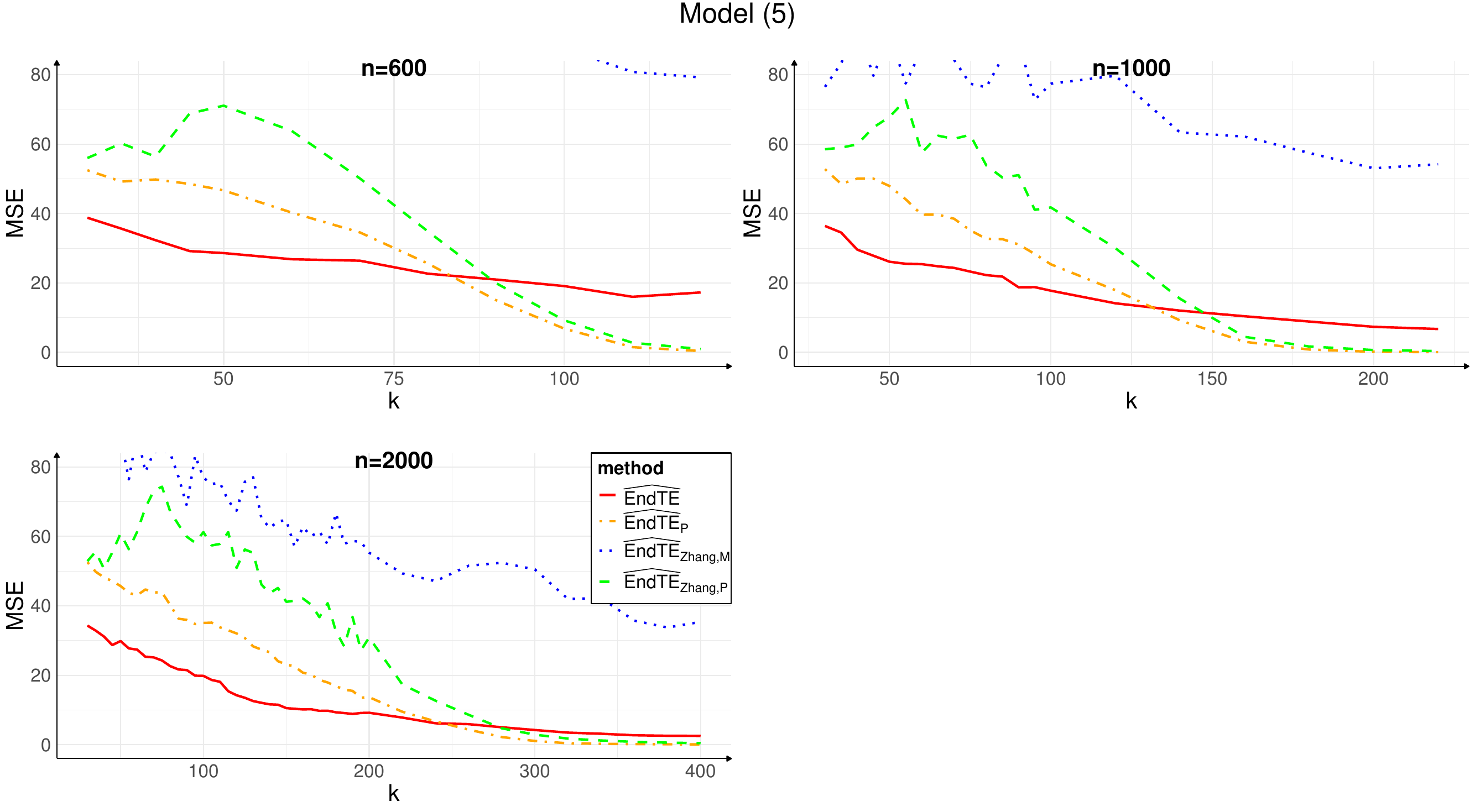}\\
	\caption{The plots of MSEs of four estimators of EndTE in Model (5). The red solid, orange dotdashed, blue dotted, green dashed lines represent MSEs of $\widehat{\text{EndTE}}$, $\widehat{\text{EndTE}}_{P}$, $\widehat{\text{EndTE}}_{\text{Zhang},M}$, $\widehat{\text{EndTE}}_{\text{Zhang},P}$, respectively.}
	\label{fig:subfigures endte}
\end{figure}

\end{document}